\documentclass[reqno, 11pt]{amsart}

\usepackage[T1]{fontenc}
\usepackage[utf8]{inputenc}
\usepackage[bookmarks]{hyperref}
\hypersetup{colorlinks=true,citecolor=blue,linkcolor=blue,filecolor=blue,urlcolor=blue}
\usepackage{amsmath,amssymb,amsthm}
\usepackage{dsfont}
\usepackage{fullpage}
\usepackage{multirow}
\usepackage{caption}
\usepackage{mathtools}

\usepackage{makecell}
\usepackage{siunitx}
\usepackage[foot]{amsaddr}
\makeatletter
\newcommand{\affmark}[1]{\textsuperscript{\normalfont #1}}
\newcommand{\emailmark}[1]{\textsuperscript{\normalfont\@fnsymbol{#1}}}
\newcommand{\authormarks}[2]{\textsuperscript{\normalfont #1,\@fnsymbol{#2}}}
\makeatother

\newcommand{\emailhref}[1]{\href{mailto:#1}{\nolinkurl{#1}}}
\usepackage{mathdots}
\usepackage{cleveref}
\usepackage{float} \usepackage{amssymb}
\crefformat{enumi}{(#2#1#3)}
\crefmultiformat{enumi}{(#2#1#3)}{ and~(#2#1#3)}{, (#2#1#3)}{ and~(#2#1#3)}
\crefrangeformat{enumi}{(#3#1#4)-(#5#2#6)}
\usepackage{graphicx}
\usepackage[section]{placeins} 

\usepackage{enumerate}
\usepackage{mathtools}

\usepackage{booktabs}

\allowdisplaybreaks[4]
\hypersetup{bookmarksdepth=3}

\numberwithin{equation}{section}

\newtheorem{theorem}{Theorem}[section]
\newtheorem{lemma}[theorem]{Lemma}
\newtheorem{proposition}[theorem]{Proposition}
\newtheorem{corollary}[theorem]{Corollary}

\theoremstyle{definition}
\newtheorem{definition}[theorem]{Definition}

\AddToHook{env/lemma/begin}{\crefalias{theorem}{lemma}}
\AddToHook{env/proposition/begin}{\crefalias{theorem}{proposition}}
\AddToHook{env/corollary/begin}{\crefalias{theorem}{corollary}}
\AddToHook{env/definition/begin}{\crefalias{theorem}{definition}}

\usepackage{tikz}
\usepackage{pgfplots}
 \pgfplotsset{compat=1.18}
\usepackage{xcolor}
\usepackage{comment}

\definecolor{dgreen}{HTML}{006600}
\definecolor{lgreen}{HTML}{B3FFB3}
\definecolor{ccapFG}{HTML}{1F77B4}
\definecolor{ccapEB}{HTML}{E69F00}
\definecolor{ccapCov}{HTML}{C0679D}
\definecolor{ccapEA}{HTML}{009E73}
\newcommand{\legendswatch}[1]{\textcolor{#1}{\rule[-0.1ex]{1.6em}{1.4ex}}}
\newcommand{\legendhatch}{\raisebox{-0.1ex}{\tikz{\clip (0,0) rectangle (1.6em,1.4ex); \foreach \x in {-0.2,0.2,...,1.6} {\draw[line width=0.4pt] (\x em,0) -- ++(1.4ex,1.4ex);} \draw[line width=1.2pt] (0,0) rectangle (1.6em,1.4ex);}}}
\newcommand{\legendframe}{{\setlength{\fboxsep}{0pt}\setlength{\fboxrule}{0.8pt}\raisebox{-0.1ex}{\fbox{\rule{0pt}{1.4ex}\hspace{1.6em}}}}}

\usepackage{caption}
\usepackage{subcaption}
\usepackage{bbm}

\DeclareMathOperator{\spec}{spec}
\DeclareMathOperator{\MAD}{MAD}

\newcommand{\btheta}{\bm{\theta}}

\newcommand{\cA}{\mathcal{A}}
\newcommand{\cB}{\mathcal{B}}

\newcommand{\cD}{\mathcal{D}}

\newcommand{\cH}{\mathcal{H}}

\newcommand{\cL}{\mathcal{L}}
\newcommand{\cM}{\mathcal{M}}
\newcommand{\cN}{\mathcal{N}}

\newcommand{\cR}{\mathcal{R}}

\newcommand{\cT}{\mathcal{T}}
\newcommand{\cU}{\mathcal{U}}

\newcommand{\cW}{\mathcal{W}}

\newcommand{\bR}{\mathbb{R}}

\newcommand{\bN}{\mathbb{N}}

\newcommand{\one}{\mathds{1}}
\newcommand{\eps}{\varepsilon}

\DeclareMathOperator{\tr}{tr}
\DeclareMathOperator{\diag}{diag}

\DeclareMathOperator{\id}{id}

\DeclareMathOperator{\supp}{supp}

\DeclareMathOperator{\spn}{span}
\DeclareMathOperator{\op}{op}
\DeclareMathOperator{\conv}{conv}

\DeclareMathOperator{\Sym}{Sym}

\DeclareMathOperator{\ADG}{ADG}
\DeclareMathOperator{\DEG}{DEG}
\newcommand{\PPTp}{\mathrm{PPT}^{\prime}}

\newcommand{\HaarO}{\mathrm{d}\mu(O)}
\newcommand{\TwirlO}[1]{\mathcal{T}_{O(d)}\left[#1\right]}

\usepackage{ytableau}
\usepackage{physics}
\usepackage{bm}
\newcommand{\be}{\begin{equation}}
\newcommand{\ee}{\end{equation}}

\usepackage[backend=biber,sorting=none,style=numeric-comp,giveninits=true,doi=false,isbn=false,url=false,maxbibnames=20,maxcitenames=2]{biblatex}
\renewbibmacro{in:}{}
\newbibmacro{string+doi}[1]{\iffieldundef{doi}{#1}{\href{https://dx.doi.org/\thefield{doi}}{#1}}}
\DeclareFieldFormat{title}{\usebibmacro{string+doi}{\mkbibemph{#1}}}
\DeclareFieldFormat[article]{title}{\usebibmacro{string+doi}{\mkbibquote{#1}}}
\DeclareFieldFormat[incollection]{title}{\usebibmacro{string+doi}{\mkbibquote{#1}}}                   
\DeclareFieldFormat[inproceedings]{title}{\usebibmacro{string+doi}{\mkbibquote{#1}}}  

\newcommand{\I}{\mathbb{I}}
\newcommand{\C}{\mathbb{C}}

\newcommand{\bea}{\begin{eqnarray}}
\newcommand{\eea}{\end{eqnarray}}
\newcommand{\beas}{\begin{eqnarray*}}
\newcommand{\eeas}{\end{eqnarray*}}

\usepackage{bm}
\numberwithin{equation}{section}

\begin{document}
\title[Capacities of orthogonally covariant quantum channels]
{On the capacities of\\ orthogonally covariant quantum channels}

\date{December 15, 2026}

\author[S. Bhalerao]{Sujeet Bhalerao\authormarks{1}{1}}
\address{\affmark{1}Department of Mathematics, University of Illinois Urbana-Champaign, Urbana, IL 61801, USA}
\email{\emailmark{1}\emailhref{sgb4@illinois.edu}}

\author[M. Bhatia]{Mayank Bhatia\authormarks{1,2}{2}}
\address{\affmark{2}Department of Computer Science, University of Illinois Urbana-Champaign, Urbana, IL 61801, USA}
\email{\emailmark{2}\emailhref{mayankb3@illinois.edu}}

\author[F. Leditzky]{Felix Leditzky\authormarks{1,3}{3}}
\address{\affmark{3}Illinois Quantum Information Science and Technology Center (IQUIST), University of Illinois Urbana-Champaign, Urbana, IL 61801, USA}
\email{\emailmark{3}\emailhref{leditzky@illinois.edu}}

\begin{abstract}
We study the information-theoretic properties of quantum channels covariant under the orthogonal group $O(d)$, which we call Brauer channels.
They form a two-parameter family that contains the qudit depolarizing channel and the generalized Werner-Holevo channels as one-parameter subfamilies.
We derive closed-form expressions for the maximum output $\alpha$-norm, the minimum output Renyi entropy and the Holevo information of every Brauer channel, and we determine when the maximally entangled input violates multiplicativity of the maximum output $\alpha$-norm for two copies of the generalized Werner-Holevo channel.
We also prove that the minimum output Renyi $2$-entropy is additive for two copies of every Brauer channel.
In addition, we establish additivity of the minimum output entropy, and thus a single-letter formula for the classical capacity of, a subset of Brauer channels.
Using orthogonal covariance, we reduce several upper bounds on the classical and quantum capacities to low-dimensional optimization problems and compare them across the family.
For the quantum capacity, we derive an explicit formula for the coherent information of weighted qudit repetition codes sent through many copies of a Brauer channel.
For certain nondepolarizing Brauer channels, these codes have rates exceeding the best single-copy coherent information we find numerically, which gives numerical evidence of superadditivity of coherent information.
For the qutrit depolarizing channel, a fixed fourteen-qutrit permutation-invariant input gives a positive rate at noise levels where the numerically optimized single-copy coherent information vanishes.
Finally, building on recent work of Zhu and Wang and of Hirche, we identify a two-parameter region of qutrit Brauer channels that are neither PPT nor antidegradable but have zero quantum and private capacity.
\end{abstract}

\maketitle
\tableofcontents

\section{Introduction}
Determining how much information a quantum channel can reliably transmit is a fundamental problem in quantum information theory, but one that remains unsolved for many channels of interest. The quantum capacity $Q(\cN)$ and classical capacity $C(\cN)$ can be expressed as entropic formulas (see \cite{schumacher1996entanglement,schumacher1996quantum,barnum1998information,barnum2000capacities,lloyd1997capacity,shor2002quantum,devetak2005private} and \cite{HolevoCCap, SchWes}, respectively), but both formulas involve a regularization over an unbounded number of channel copies which makes them intractable to evaluate. For the quantum capacity, this regularization is necessary because the coherent information can be superadditive: entangled inputs across multiple channel copies can achieve higher communication rates than is possible with product inputs, as demonstrated in examples going back to~\cite{divincenzo1998capacity,smith2006degenerate}. The analogous question for the classical capacity is if the minimum output entropy (or equivalently the Holevo information) is additive. Hastings~\cite{hastings2009superadditivity} proved that additivity fails in general, implying that the regularization in the classical capacity formula is necessary.
Recently, significant progress has been made on this problem.
Additivity of the minimum output Renyi $\alpha$-entropy is now known to fail for every $\alpha\geq0$ \cite{leung2026counterexamples}, and explicit non-random channels violating additivity have been constructed for $\alpha>1$ \cite{derksen2025constructive} and for the von Neumann entropy \cite{shou2026constructive,zhen2026deterministic}.
Moreover, the two-copy gap can be made arbitrarily large, both for the minimum output entropies \cite{shou2026constructive} and for the Holevo information \cite{wang2026unbounded}.

Channels with symmetry provide a natural setting in which capacity and additivity problems become more tractable. The depolarizing channel, covariant under the unitary group $U(d)$, is the most studied example: its classical capacity is known to be additive~\cite{king2003maximal} and its quantum capacity, while not known exactly, has been bounded from below and above using a variety of techniques. Less well understood is the family of channels covariant under the real orthogonal group $O(d)$. This family forms a two-parameter set that includes both the depolarizing channel and the generalized Werner-Holevo channels as one-parameter subfamilies, the latter containing the channel of Werner and Holevo used as a counterexample for additivity of the minimum output $\alpha$-entropy for $\alpha\gtrsim 4.79$~\cite{werner2002counterexample}.
The representation theory of the orthogonal group acting on $(\C^d)^{\otimes 2}$ is governed by the Brauer algebra rather than the symmetric group, and produces a three-block decomposition of the Choi matrix instead of the two-block decomposition implied by unitary covariance. A two-parameter subfamily of these channels was recently studied by Roofeh and Karimipour~\cite{roofehkarimipour-wh}, who computed the Holevo information, entanglement-assisted classical capacity, and semidefinite programming bounds on the classical and quantum capacity of these channels.

In the present paper, we substantially extend the analysis of quantum channel capacities in \cite{roofehkarimipour-wh} in various ways.
We include \emph{all} $O(d)$-covariant quantum channels, henceforth called \emph{Brauer channels}, in our discussion.
Furthermore, we analyze the maximum output $\alpha$-norms and minimum output Renyi entropies of Brauer channels, proving several additivity results.
We also carry out a more extensive analysis of upper bounds on the quantum and classical capacities of Brauer channels.
Our guiding principle in all of these results is to use the symmetries of these channels, effected through their $O(d)$-covariance, to simplify the analysis of the various information quantities and capacity bounds.

\subsection{Main results}

We study the family of \emph{Brauer channels}, defined as the set of quantum channels $\Phi$ acting on $d$-dimensional systems satisfying
\begin{align}
    \Phi(O\cdot O^T) = O\Phi(\cdot)O^T\quad \text{for all $O\in O(d)$.}
\end{align}
Using the representation theory of the real orthogonal group $O(d)$, such orthogonally covariant channels can be written as \cite{mendl2009unital, dierckx-fannes-vandenplas,hashagen2018realrandomized,Nechita_2025}
\begin{align}
    \Phi = p \id{} + q \top + r \Delta,
    \label{eq:brauer-channels}
\end{align}
where $\top=(\cdot)^T$ is the transposition map and $\Delta=\tr(\cdot) \frac{1}{d}\one$ is the completely depolarizing map.
The trace-preserving condition of a quantum channel eliminates one parameter in \eqref{eq:brauer-channels}, leaving a 2-parameter family of channels.

We first determine the simplex consisting of all CPTP channels of the form \eqref{eq:brauer-channels} and show that the two-parameter family studied in \cite{roofehkarimipour-wh} is a proper subfamily of this simplex of orthogonally covariant channels, as shown in \Cref{fig:brauer-to-rk-comparison}.

Our first result is a formula for the maximum output Schatten
$\alpha$-norm of every Brauer channel for $1<\alpha<\infty$ and a characterization of the corresponding maximizing
pure inputs. We also describe when the maximally entangled input gives a violation of multiplicativity of the maximum output $\alpha$-norm for two copies of the generalized Werner-Holevo channels. The same
output-spectrum analysis also gives the minimum output von Neumann
entropy and the Holevo information of every Brauer channel in closed
form.

Our second result concerns multiplicativity of the output $2$-norm. We prove that every Brauer channel
satisfies
$\nu_2(\Phi^{\otimes 2})=\nu_2(\Phi)^2,$
or equivalently that the minimum output Renyi $2$-entropy is additive for two
copies of a Brauer channel.
We also prove that the minimum output entropy is strongly additive, i.e., additive for tensor products with arbitrary channels, for a region of Brauer channels that are neither depolarizing nor entanglement-breaking (\Cref{thm:brauer-moe-strong}).
Thus the classical capacity of these channels is equal to their Holevo information (\Cref{cor:brauer-ccap-additive}).

Third, we use orthogonal covariance to reduce several capacity bounds
to low-dimensional optimization problems. For the quantum capacity,
these include the Rains information and the distillable entanglement bound. For the classical capacity, we study upper bounds obtained
from approximately entanglement-breaking channels and approximately
covariant channels.

We then derive an explicit coherent-information formula for
weighted qudit repetition-code inputs through $n$ copies of an
arbitrary Brauer channel. For certain nondepolarizing Brauer channels,
our numerical optimization over the repetition-code weights gives a multi-copy coherent information per channel use strictly larger than the best single-copy coherent information found numerically, and finds weighted repetition codes with a threshold beyond the best numerical single-copy threshold, providing numerical evidence of superadditivity. On the
depolarizing channel, the same code family can exceed
$I_c(\Phi,\one/d)$, but it does not exceed the numerically optimized
single-copy value for the small dimensions and blocklengths considered.
We also evaluate the coherent information of a fixed fourteen-qutrit permutation-invariant input (see \cite{bhalerao2025permutation, agarwal2026enhanced,ahmed2026depolarizing} for permutation-invariant codes), which gives positive rates beyond the numerically optimized single-copy coherent information threshold for the qutrit depolarizing channel.

\begin{figure}[t]
    \centering
    \includegraphics[width=0.70\linewidth,height=0.65\textheight,keepaspectratio]{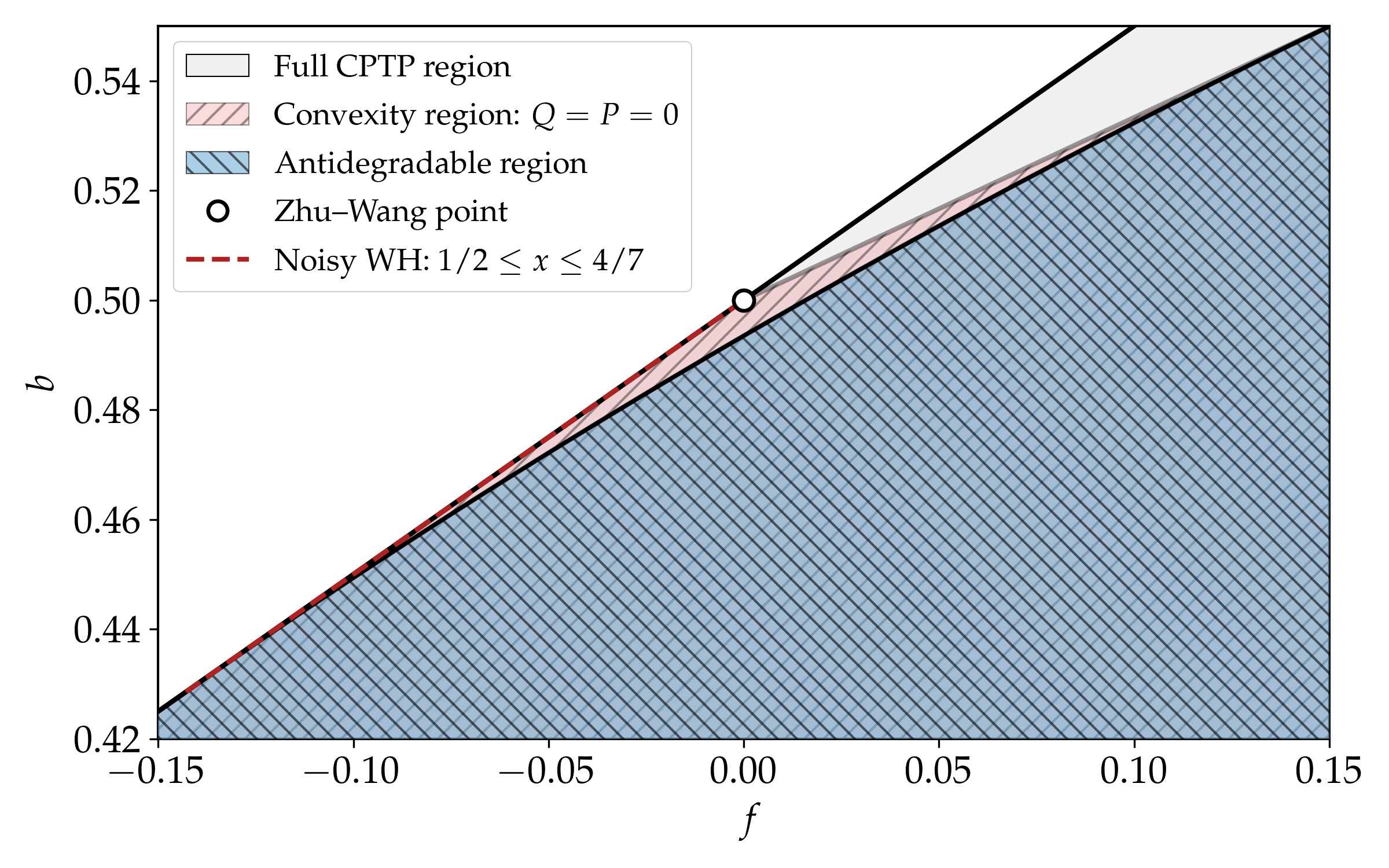}
    \caption{The region $\cR_3$ of \Cref{thm:convex-zero-capacity-brauer-region} for qutrit Brauer channels. Its part outside the antidegradable region consists of channels that are neither PPT nor antidegradable but have zero quantum and private capacity. The red dashed line marks the segment $1/2\leq x\leq4/7$ of the noisy Werner-Holevo family \eqref{eq:noisy-wh}, which has zero quantum and private capacity \cite[Theorem~5.1]{hirche2026quantum}.}
\label{fig:zero-q-p-brauer}
\end{figure}

Finally, we apply recent results on channels with zero quantum capacity to Brauer channels.
Zhu and Wang~\cite{zhu2026quantum} showed that a specific qutrit Brauer channel is neither PPT nor antidegradable but has zero quantum and private capacity, which resolved a longstanding open problem~\cite{smith-smolin-incapacity}.
Their criterion is that the channel is dominated by its complementary channel in the complete relative-entropy order, and Hirche~\cite{hirche2026quantum} showed that the set of channels satisfying this criterion is closed under convex mixtures.
Combining these results, we show in \Cref{thm:convex-zero-capacity-brauer-region} that every channel in the convex hull of the antidegradable qutrit Brauer channels and the channel of Zhu and Wang has zero quantum and private capacity.
This gives a two-parameter region of such channels, shown in \Cref{fig:zero-q-p-brauer}, which contains the zero-capacity Brauer channels identified in~\cite{hirche2026quantum}.

\subsection{Outline of the paper}
In \Cref{sec: prelim} we fix notation and review quantum and classical capacities and output-norm additivity. In \Cref{sec:cptp-brauer} we describe the parametrizations of Brauer channels, their CPTP region, and their antidegradability. In \Cref{sec:output-p-norm_-p-entropy} we compute the maximum output $\alpha$-norms and study violations of multiplicativity of these maximum output $\alpha$-norms for Brauer channels. We also prove two-copy multiplicativity of the maximum output $2$-norm for any Brauer channel, and the strong additivity of the minimum output entropy for a region of Brauer channels, which establishes a single-letter formula for their classical capacity.

In \Cref{sec:classical-cap-ub} we obtain the Holevo information of Brauer channels and compare upper bounds on the classical capacity, including the SDP-based bound and the entanglement-assisted classical capacity. In \Cref{sec:qcap-lb} we study lower bounds on the quantum capacity of Brauer channels from single-copy optimization, weighted repetition codes, and a fixed permutation-invariant input. We compare upper bounds based on the Rains information and distillable entanglement in \Cref{sec:q-cap-ub}. Finally, \Cref{sec:zero-capacity} identifies Brauer channels with zero quantum and private capacity beyond the antidegradable region.

The appendices give equivalent parametrizations and the proof of the CPTP conditions (\Cref{app: brauer-parametrizations}), and the SDP-to-LP reduction for the SDP-based bound on the classical capacity (\Cref{sec:C_beta-LP}).

\section{Preliminaries}\label{sec: prelim}

We work with finite-dimensional Hilbert spaces denoted by $\cH$, using labels $A$, $B$, $R$, $E$, etc.~for subsystems. We write $\cL(\cH)$ for the algebra of linear operators on $\cH$ and $\cD(\cH)$ for the set of density operators (positive semidefinite operators with unit trace). The identity operator on $\cH_A$ is written $\one_A$. A state $\rho \in \cD(\cH)$ of rank one is called pure and can be written as $\ketbra{\psi}$ for a unit vector $\ket{\psi} \in \cH$. We use $\psi$ and $\ketbra{\psi}$ interchangeably when the state is pure. All logarithms are taken to base $2$. A quantum channel $\cN \colon \cL(\cH_A) \to \cL(\cH_B)$ (or $\cN \colon A \to B$) is a linear map that is completely positive and trace-preserving (CPTP). 
The identity channel on a system $A$ is denoted $\id_A$, and the partial trace and partial transpose on a bipartite system $AB$ are denoted $\tr_A=\tr\otimes \id_B$ and $(\cdot)^{T_A}=\top \otimes \id_B$, respectively, where $\top=(\cdot)^T$ is the transposition map. 
For a Hilbert space $\cH$ with $d=\dim\cH$ fix an orthonormal basis $(|i\rangle)_{i=1}^d$.
We define the unnormalized and normalized
maximally entangled vectors on $\cH\otimes\cH$ by
\begin{align}
  |\psi_d^+\rangle
  \coloneqq 
  \sum_{i=1}^d |ii\rangle,
  \qquad
  |\phi_d^+\rangle
  \coloneqq 
  \frac{1}{\sqrt d}|\psi_d^+\rangle,
  \label{eq:MES}
\end{align}
where we used the shorthand notation $|ii\rangle\equiv|i\rangle\otimes|i\rangle$.
We often skip the subscript $d$ in this notation.
The Choi operator and normalized Choi state of a channel
$\mathcal N\colon A\to B$ are defined as
\begin{align}
  J (\mathcal N)
  \coloneqq 
  (\id_A\otimes\mathcal N)
  \bigl(
    |\psi_d^+\rangle\langle\psi_d^+|
  \bigr),
  \qquad
  \omega(\mathcal{N})
  \coloneqq 
  \frac{1}{d}J(\mathcal N).
\end{align}
The flip (or swap) operator $F$ can be defined relative to the same basis as in \eqref{eq:MES} as
\begin{align}
  F
  \coloneqq 
  \sum_{i,j=1}^d
  |i\rangle\langle j|
  \otimes
  |j\rangle\langle i|.
  \label{eq:swap-operator}
\end{align}
It is related to the maximally entangled vector via $F = (\psi^+)^{T_B}$. 
The von Neumann entropy of a state $\rho$ is $S(\rho) = -\tr(\rho \log \rho)$. For $\alpha > 0$ with $\alpha \neq 1$, the Renyi entropy of order $\alpha$ is $S_\alpha(\rho) = \frac{1}{1-\alpha} \log \tr(\rho^\alpha).
  \label{eq:renyi-entropy}$
In the limit $\alpha \to 1$, the Renyi entropy converges to the von Neumann entropy. For $1 \le \alpha < \infty$, the Schatten $\alpha$-norm of an operator $A$ is $\|A\|_\alpha = (\tr |A|^\alpha)^{1/\alpha}$, and the operator norm $\|A\|_\infty = \lim_{\alpha\to\infty}\|A\|_\alpha$ is equal to the largest singular value of $A$.

In our analysis we consider the following two groups: the unitary group $U(d)=\lbrace U\in\cL(\mathbb{C}^d):U^\dagger U=\one\rbrace$ and the real orthogonal group $O(d) = \lbrace O\in\cL(\mathbb{R}^d):O^TO=\one\rbrace$, understood as a subgroup of the unitary group via $O(d) \cong \lbrace U\in U(d): U = \bar{U}\rbrace$, where $\bar{U}$ denotes the component-wise complex conjugate of $U$ with respect to the same basis chosen in \eqref{eq:MES} and \eqref{eq:swap-operator}.
Both groups are compact and thus possess a unique Haar measure, which we denote by $\mu(U)$ and $\mu(O)$, respectively.
Throughout this manuscript we consider integrals
\begin{align}
    \int_{U(d)} f(U) d\mu(U) \qquad \text{and} \qquad \int_{O(d)} f(O) d\mu(O)
    \label{eq:haar-integrals}
\end{align}
for suitable integrable functions $f$.
In particular, both $f_Z(X) = (X\otimes X) Z (X\otimes X)^\dagger$ and $g_{\cN}(X)=X^\dagger\cN(X\cdot X^\dagger)X$ are polynomial in the entries of $X$ and thus integrable.
We often abbreviate $dU\equiv d\mu(U)$ and $dO\equiv d\mu(O)$.
We denote by $T_{O}$ the twirling of a quantum channel with respect to the real orthogonal group,
\begin{align}
    T_{O}(\cN) = \int_{O(d)} O^T\cN(O\cdot O^T) O \,d\mu(O).
    \label{eq:O(d)-twirl}
\end{align}
Note that $T_{O}$ imposes $O(d)$-covariance by the left- and right-invariance of the Haar measure $\mu(O)$, that is, any $\cN'\equiv T_{O}(\cN)$ satisfies $\cN'(O\cdot O^T) = O\cN'(\cdot) O^T$ for all $O\in O(d)$ by construction.

\subsection{Quantum capacity}
\label{sec:quantum-capacity}

The quantum capacity $Q(\cN)$ of a channel $\cN \colon A \to B$ is the largest rate at which quantum information can be transmitted reliably through many independent uses of the channel. The quantum capacity theorem \cite{schumacher1996entanglement,schumacher1996quantum,barnum1998information,barnum2000capacities,lloyd1997capacity,shor2002quantum,devetak2005private} expresses it as a regularized formula:
\begin{align}
  Q(\cN) = \lim_{n \to \infty} \frac{1}{n} Q^{(1)}(\cN^{\otimes n}),
  \label{eq:quantum-capacity}
\end{align}
where $Q^{(1)}(\cN) = \max_{\rho \in \cD(\cH_A)} I_c(\cN, \rho)$ is the single-letter channel coherent information. The coherent information of a channel $\cN$ at input state $\rho$ is
$I_c(\cN, \rho) = S(\cN(\rho)) - S\left((\id_R \otimes \cN)(\ketbra{\psi})\right),$
where $\ket{\psi} \in \cH_R \otimes \cH_A$ is any purification of $\rho$ to a reference system $R$.
The coherent information is independent of the choice of purification. For a multipartite input state $\rho_n$, we say that $\rho_n$
demonstrates superadditivity of coherent information for $\mathcal N$
if
\begin{align}
  \frac{1}{n}
  I_c\!\left(
    \mathcal N^{\otimes n},
    \rho_n
  \right)
  >
  Q^{(1)}(\mathcal N).
\end{align}

\subsection{Classical capacity}
\label{sec:classical-capacity}

The classical capacity $C(\cN)$ of a channel $\cN \colon A \to B$ is the largest rate at which classical messages can be reliably communicated through the channel. The HSW theorem gives
\begin{align}
  C(\cN) = \lim_{n \to \infty} \frac{1}{n} \chi(\cN^{\otimes n}),
  \label{eq:classical-capacity}
\end{align}
where the Holevo information of $\cN$ is defined as
\begin{align}
  \chi(\cN) = \max_{(p_i, \rho_i)_i} \left[ S\left(\sum\nolimits_i p_i \cN(\rho_i)\right) - \sum\nolimits_i p_i S(\cN(\rho_i)) \right].
  \label{eq:holevo-information}
\end{align}
The maximization ranges over all ensembles $(p_i, \rho_i)_i$ of input states. For channels that are covariant with respect to a group acting irreducibly on the input, the maximally mixed state is an optimal average input and the Holevo information reduces to
$\chi(\cN) = S(\cN(\one_A/d_A)) - S_{\min}(\cN),$
where $d_A=\dim\cH_A$ and $S_{\min}(\cN) = \min_{\rho \in \cD(\cH_A)} S(\cN(\rho))$ is the minimum output entropy \cite{holevo2019quantum,leditzky2018approaches}.
Brauer channels act on $d$-dimensional input and output systems and are unital, so in this case $\cN(\one/d)=\one/d$ and
$\chi(\cN)=\log d-S_{\min}(\cN)$.

\subsection{Maximum output norms and additivity}
\label{sec:additivity}

For $1 \le \alpha < \infty$, the maximum output Schatten $\alpha$-norm of a channel $\cN$ is
\begin{align}
  \nu_\alpha(\cN) = \max_{\rho \in \cD(\cH)} \|\cN(\rho)\|_\alpha,
  \label{eq:max-output-p-norm}
\end{align}
and for $\alpha = \infty$ one sets $\nu_\infty(\cN) = \max_\rho \|\cN(\rho)\|_\infty$. For $1<\alpha<\infty$, the minimum output Renyi $\alpha$-entropy of $\cN$ is
\begin{align}
  S_{\alpha,\min}(\cN) = \min_{\rho \in \cD(\cH)} S_\alpha(\cN(\rho)) = \frac{\alpha}{1-\alpha} \log \nu_\alpha(\cN).
  \label{eq:min-output-renyi}
\end{align}
We say the maximum output $\alpha$-norm is multiplicative for a pair of channels $\cN, \cM$ if
\begin{align}
  \nu_\alpha(\cN \otimes \cM) = \nu_\alpha(\cN) \cdot \nu_\alpha(\cM).
  \label{eq:multiplicativity}
\end{align}
By \eqref{eq:min-output-renyi}, this is the same as additivity of the minimum output Renyi $\alpha$-entropy:
\begin{align}
  S_{\alpha,\min}(\cN \otimes \cM) = S_{\alpha,\min}(\cN) + S_{\alpha,\min}(\cM).
  \label{eq:renyi-additivity}
\end{align}
The inequality $\nu_\alpha(\cN \otimes \cM) \ge \nu_\alpha(\cN) \cdot \nu_\alpha(\cM)$ always holds by considering product inputs, so violations of multiplicativity correspond to the existence of entangled inputs that produce higher output norms than any product input.

Additivity of the minimum output entropy, additivity of the Holevo information, and additivity of the entanglement of formation were shown by Shor \cite{shor2004equivalence} to be equivalent in the sense that if any one holds for all channels (or all states, in the case of entanglement of formation), then all three hold. However, Hastings \cite{hastings2009superadditivity} proved that additivity of the minimum output von Neumann entropy fails in general. Thus the regularization in \eqref{eq:classical-capacity} cannot be removed in general. Before this, Werner and Holevo \cite{werner2002counterexample} had constructed an explicit counterexample to multiplicativity of $\nu_\alpha$ for $\alpha > 4.79$ using the channel $\cW^{(d,1)}$ at $d = 3$ (see~\Cref{subsec: gen-wh}).

In addition to these results, additivity of the Holevo information has been established for several families of channels, including entanglement-breaking channels \cite{shor2002additivity}, and additivity of the minimum output entropy and multiplicativity of the maximum output $\alpha$-norms have been established for unital qubit channels \cite{king2002additivity} and depolarizing channels \cite{king2003maximal}.
More recently, the classical capacity of the amplitude damping channel was shown to be equal to its single-copy Holevo information \cite{tang2026classical}, and the analogous result for the generalized amplitude damping channel was shown in \cite{fang2026classical}.
Determining which channels satisfy or violate these properties remains a problem of interest.

\section{Brauer channels}\label{sec:cptp-brauer}

In this section we parametrize the Brauer channels, determine their CPTP region, and compare it with the family studied in \cite{roofehkarimipour-wh}. We then characterize the antidegradable Brauer channels using the extendibility results of \cite{Solymos_2026}.

\subsection{Parametrizing Brauer channels}

We now derive various parametrizations of quantum channels covariant with respect to the orthogonal group $O(d)$.
Throughout this discussion we consider quantum channels acting on the linear operators on a $d$-dimensional Hilbert space with $d\geq 2$.
The defining property of a Brauer channel $\Phi$ is its covariance property with respect to the orthogonal group $O(d)$:
\begin{align}
    \Phi(O\cdot O^T) = O\Phi(\cdot) O^T \quad \text{for all $O\in O(d)$.}
    \label{eq:O(d)-covariance}
\end{align}
For the Choi operator $J(\Phi)$, the covariance property \eqref{eq:O(d)-covariance} translates into the invariance property
\begin{align}
    (O\otimes O) J(\Phi) (O^T\otimes O^T) = J(\Phi)\quad \text{for all $O\in O(d)$.}
\end{align}
The representation theory of the orthogonal group yields a decomposition of such invariant operators as \cite{mendl2009unital, dierckx-fannes-vandenplas,hashagen2018realrandomized,Nechita_2025}
\begin{align}
J(\Phi) = x\Pi_{\varnothing} + y\Pi_{+}+z\Pi_{-},
\label{eq:brauer-choi-state}
\end{align}
with the three orthogonal $(O \otimes O)$-invariant projectors
\begin{align}
\Pi_{\varnothing} &= \frac{1}{d} \op{\psi^+}{\psi^+}, & \Pi_{+}&=\frac{1}{2}(\one+F)-\Pi_{\varnothing}, & \Pi_{-}&=\frac{1}{2}(\one-F),
\label{eq:O-invariant-projectors}
\end{align}
satisfying $\Pi_{\varnothing} + \Pi_++\Pi_- = \one$.
Using $\tr J(\Phi)=d$, one of the parameters in \eqref{eq:brauer-choi-state} can be eliminated, showing that Brauer channels constitute a 2-parameter family of channels.

We use three different parametrizations for Brauer channels in this paper, which we now describe.
We first note that the orthogonal projectors in \eqref{eq:O-invariant-projectors} are the Choi operators of the following maps, which involve the transposition map $\top=(\cdot)^T$ and the completely depolarizing map $\Delta=\tr(\cdot)\frac{1}{d}\one$:
\begin{align}
    J^{-1}(\Pi_\varnothing) &= \frac{1}{d}\id{}, & J^{-1}(\Pi_+) &= \frac{1}{2}\left( d \Delta + \top\right)-\frac{1}{d}\id{}, & J^{-1}(\Pi_-) &= \frac{1}{2}\left(d\Delta - \top\right).
    \label{eq:maps-from-orthogonal-projectors}
\end{align}

\subsubsection*{$(x,y)$-parametrization}
Using \eqref{eq:maps-from-orthogonal-projectors}, the Choi operator decomposition \eqref{eq:brauer-choi-state} can be translated back into the channel decomposition
\begin{align}
    \begin{aligned}
    \Phi_{x,y} &= x \frac{1}{d}\id{} + y \left[\frac{1}{2}\left(d\Delta + \top\right) -\frac{1}{d}\id \right] + z\left[\frac{1}{2}\left(d\Delta - \top \right)\right]\\
    &= \frac{x-y}{d} \id{} + \frac{y-z}{2} \top + \frac{d(y+z)}{2} \Delta.
    \end{aligned}
    \label{eq:brauer-channel-ab}
\end{align}
Since $\tr J(\Phi)=d$ for a trace-preserving map, the parameter $z$ is determined by $x$ and $y$ via taking traces on both sides of \eqref{eq:brauer-choi-state}, giving the relation
\begin{align}
    x+\frac{(d-1)(d+2)}{2}\,y+\frac{d(d-1)}{2}\,z = d.
    \label{eq:xyz-trace}
\end{align}

\subsubsection*{$(p,q)$-parametrization}
This parametrization writes a Brauer channel as an affine combination of the trace-preserving maps $\id, \top, \Delta$:
\begin{align}
    \Phi_{p,q} = p \id{} + q \top + (1-p-q)\Delta.
    \label{eq:brauer-channel-pq}
\end{align}
The parameters $p$ and $q$ can be negative, so that \eqref{eq:brauer-channel-pq} is in general not a convex combination.
Throughout the paper we use the abbreviation
\begin{align}
    t\coloneqq \frac{1-p-q}{d},
    \label{eq:t-def}
\end{align}
so that $\Phi_{p,q}(X)=pX+qX^T+t\tr(X)\one$.
Comparing \eqref{eq:brauer-channel-pq} with \eqref{eq:brauer-channel-ab}, the parameters of the Choi operator in \eqref{eq:brauer-choi-state} are
\begin{align}
    x &= t+q+dp, & y &= t+q, & z &= t-q.
    \label{eq:xyz-pq}
\end{align}
Whenever the subscripts of $\Phi$ are not the letters $x,y$ or $f,b$ (see below), they refer to this parametrization, as in $\Phi_{r,s}$ for the channel with $p=r$ and $q=s$.
We also sometimes use the notation $\Phi_{p=r,q=s}$ to stress which parametrization is used.

\subsubsection*{$(f,b)$-parametrization}
The final parametrization is defined in terms of the following two $O(d)$-invariant scalars:
\begin{align}
    f &= \frac{1}{d}\tr\left[J(\Phi)F\right], & b&= \frac{1}{d^2}\tr\left[J(\Phi)\psi^+\right].
    \label{eq:invariant-scalars}
\end{align}
These are indeed invariant under $O(d)$-twirling, since both $\psi^+=|\psi^+\rangle\langle\psi^+|$ and $F$ are invariant under conjugation with $O\otimes O$. 
We denote a Brauer channel with parameters $f,b$ by $\Phi_{f,b}$.
Using the Choi operator decomposition \eqref{eq:brauer-choi-state}, we obtain the following relationship between the parameters $(x,y,z)$ and $(f,b)$:
\begin{align}
    f&= \frac{1}{d}x + \left[\frac{d+1}{2}-\frac{1}{d}\right]y - \frac{d-1}{2}z, &
    b&= \frac{1}{d}x.
\end{align}
Conversely,
\begin{align}
x &= db, & y &= \frac{d(1+f-2b)}{(d-1)(d+2)}, & z &= \frac{1-f}{d-1}.
\label{eq:xyz-fb}
\end{align}
For the parameters $(p,q)$ in \eqref{eq:brauer-channel-pq},
\begin{align}
\begin{aligned}
p &= \frac{d(d+1)b-f-1}{(d+2)(d-1)}, & 
f &= \frac{1}{d}(1+p(d-1)+q(d^2-1)),\\
q &= \frac{(d+1)f - db - 1}{(d+2)(d-1)},
 & b &= \frac{1}{d^2}(1+p(d^2-1)+q(d-1)).
 \end{aligned}
 \label{eq:pq-fb}
\end{align}
The following theorem characterizes the set of parameters $(f,b)$ (resp.~$(x,y)$) for which the Brauer channels $\Phi_{f,b}$ (resp.~$\Phi_{x,y}$) are CPTP. A proof is provided in \Cref{app: subsec-cptp-brauer}.
\begin{theorem}\label{thm:cptp-region-brauer}
    $\Phi_{f,b}$ is CPTP iff $b \geq 0$ and $2b-1 \leq f \leq 1$.
    Equivalently, $\Phi_{x,y}$ is CPTP iff $x\geq 0$ and $0\leq y\leq \frac{2(d-x)}{(d-1)(d+2)}$.
\end{theorem}
The second statement says that the three parameters $x,y,z$ in \eqref{eq:brauer-choi-state} are nonnegative, where $z$ is determined by \eqref{eq:xyz-trace}.
By \eqref{eq:xyz-pq}, the channel $\Phi_{p,q}$ is therefore CPTP iff
\begin{align}
    t\geq |q| \qquad\text{and}\qquad t+q+dp\geq 0.
    \label{eq:cptp-in-pq}
\end{align}

\subsubsection{Twirling arbitrary channels}
For an arbitrary quantum channel $\cN\colon \cL(\cH) \rightarrow \cL(\cH)$ with  $\cH \cong \C^d$ the twirled channel $T_O(\cN)$, with $T_O$ defined in \eqref{eq:O(d)-twirl}, satisfies the covariance property \eqref{eq:O(d)-covariance} and is thus a Brauer channel.
Since the two scalars $f,b$ in \eqref{eq:invariant-scalars} are $O\otimes O$-invariant, it follows that
\begin{align}
    \begin{aligned}
    T_O(\cN) = \Phi_{f,b} \quad \text{where}\quad f &= \frac{1}{d}\tr\left[J(\cN)F\right],\\ 
    b &= \frac{1}{d^2} \tr\left[J(\cN)\psi^+\right].
    \end{aligned}
\end{align}

\subsubsection{Reduction to Werner-Holevo and depolarizing channels}
\label{subsec: depol-wh-reduction}

The family of Brauer channels includes the qudit depolarizing channel $D_r=r\id{}+(1-r)\Delta$ and the generalized Werner-Holevo channel $W_s=s\top+(1-s)\Delta$.
This can be seen by setting $p$ resp.~$q$ in \eqref{eq:brauer-channel-pq} equal to zero to obtain Werner-Holevo and depolarizing channels, respectively. 
It then also follows from \eqref{eq:pq-fb} that we have $f=d(d+1)b-1$ for Werner-Holevo channels and $(d+1)f=db+1$ for depolarizing channels.

The depolarized Werner-Holevo channels studied by Michalakis~\cite{michalakis} are also Brauer channels. For $d\ge2$ and $\lambda\in[0,1]$, they are defined by
\begin{align}
H_\lambda(\rho)
&=\lambda\rho+(1-\lambda)\frac{\tr(\rho)I-\rho^T}{d-1}
=\Phi_{p=\lambda,q=-(1-\lambda)/(d-1)}(\rho).
\label{eq:depolarized-wh}
\end{align}
We use their two-copy output-norm multiplicativity in \Cref{subsec:two-copy-2-norm}.

\subsubsection{Comparison with two-parameter family in \cite{roofehkarimipour-wh}}

\textcite{roofehkarimipour-wh} restrict their analysis to the two-parameter family\footnote{We use superscripts to distinguish the two-parameter parametrization $\Phi^{u,v}$ from \cite{roofehkarimipour-wh} defined in \eqref{eq:roofehkarimipour-WH} from the notation used in our paper.}
\begin{align}
\Phi^{u,v}(\rho)=(1-u-v)\rho + u\,\Phi^{-}(\rho)+v\,\Phi^{+}(\rho),
\qquad u,v\ge 0,\quad u+v\le 1,
\label{eq:roofehkarimipour-WH}
\end{align}
where $\Phi^{-} = (d\Delta-\top)/(d-1)$ and $\Phi^+ = (d\Delta+\top)/(d+1)$ are the antisymmetric and symmetric Werner-Holevo channels, respectively.
Hence, \eqref{eq:roofehkarimipour-WH} only considers the convex hull of $\{\mathrm{id},\Phi^{-},\Phi^{+}\}$, or equivalently those Brauer channels
for which the identity coefficient $1-u-v$ is nonnegative.
The channel $\Phi^{u,v}$ is the Brauer channel $\Phi_{p,q}$ with
\begin{align}
p=1-u-v,\qquad q=v_d-u_d,\qquad\text{where}\quad
u_d\coloneqq \frac{u}{d-1},\quad v_d\coloneqq \frac{v}{d+1},
\end{align}
so that $t=u_d+v_d$ (see \Cref{app: brauer-parametrizations} for the relation to the parameters $(f,b)$).
If arbitrary real values of $u$ and $v$ are allowed in \eqref{eq:roofehkarimipour-WH}, then by \Cref{thm:cptp-region-brauer} the resulting map is CPTP if and only if
\begin{equation}\label{eq:cptp-region-xy}
u\ge 0,\qquad v\ge 0,\qquad
v\le \frac{d(d+1)}{(d-1)(d+2)}(1-u),
\end{equation}
which strictly contains the triangle $u+v\le 1$ because
$\frac{d(d+1)}{(d-1)(d+2)}>1$.

\begin{figure}[t]
    \centering
    \includegraphics[width=0.70\linewidth,height=0.65\textheight,keepaspectratio]{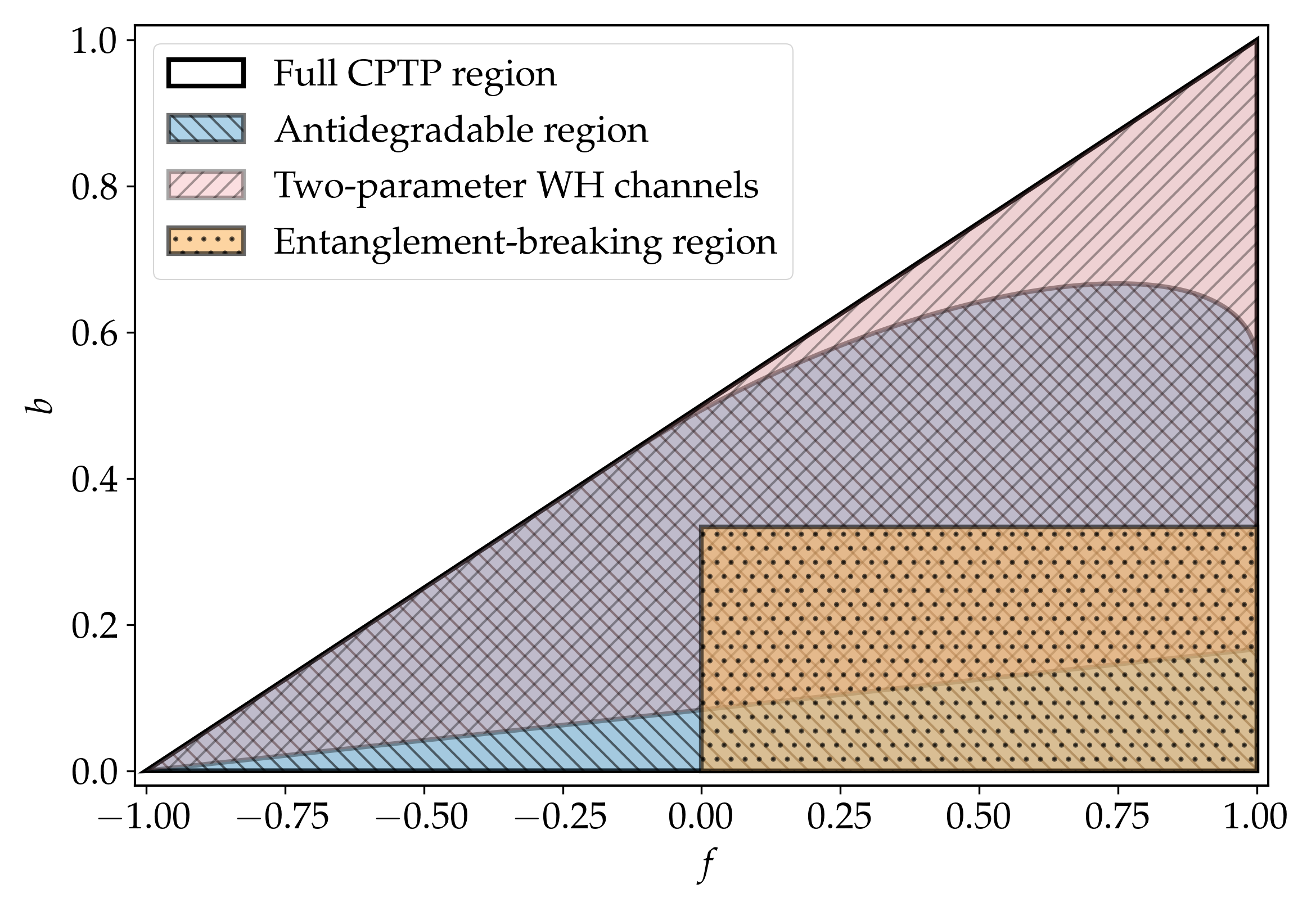}
    \caption{Comparison of the Roofeh-Karimipour (RK) two-parameter generalization of Werner-Holevo channels \cite{roofehkarimipour-wh} as a subfamily with the full $O(d)$-covariant CPTP region in $(f,b)$ coordinates, plotted for qutrits ($d=3$).
    The full region is the triangle $-1\le f\le 1$ and $0\le b\le (1+f)/2$.
    The restriction in \cite{roofehkarimipour-wh} is the additional inequality
    $b\ge (1+f)/(d(d+1))$.
    The rectangle $f\geq 0$, $b\leq 1/d$ is the region of entanglement-breaking Brauer channels \cite{keyl2002fundamentals}.}
\label{fig:brauer-to-rk-comparison}
\end{figure}

Thus the family in \cite{roofehkarimipour-wh} does not include the region
\begin{align}
0\leq u\leq 1,\qquad 1-u < v \le \frac{d(d+1)}{(d-1)(d+2)}(1-u),
\end{align}
namely orthogonally covariant channels that remain CPTP but have $1-u-v<0$ and therefore do not admit the above convex decomposition. In the $(f,b)$-parametrization, this distinction between the two sets of channels considered is shown in \Cref{fig:brauer-to-rk-comparison}.

\subsection{Antidegradability}\label{subsec:antidegradability}
A quantum channel $\Phi\colon A\to B$ with complementary channel $\Phi^c\colon A\to E$ is called \emph{antidegradable} if there exists a quantum channel $\mathcal{A}\colon E\to B$ such that $\Phi=\mathcal{A}\circ\Phi^c$. Antidegradable channels have zero quantum capacity by a data-processing argument. We characterize the antidegradable Brauer channels through their Choi states. A channel is antidegradable if and only if its normalized Choi state $\omega(\Phi)=J(\Phi)/d$ is two-extendible with respect to the output system~\cite{myhr2009spectrum}.

For a Brauer channel $\Phi_{f,b}$, the normalized Choi state $\omega(\Phi_{f,b})$ is a Brauer state with parameters $f=\tr(\omega(\Phi_{f,b})F)$ and $b=\tr(\omega(\Phi_{f,b})\phi^+)$. We can therefore directly apply the characterization of two-extendible Brauer states obtained in \cite{Solymos_2026}, which gives the antidegradable Brauer channels as follows.
For $d\geq 3$, the antidegradable region is the convex hull of $(1,0)$, $(-1,0)$, and the curve
\begin{align} 
    \left(
        1-\frac32\sin^2\delta,\,
        \frac{1}{6d}
        \left[
            \sqrt{2(d+2)}\cos\delta+\sqrt{d-1}\sin\delta
        \right]^2
    \right) \quad \text{for $\delta\in[0,2\pi)$.}
\end{align}

This region is plotted in \Cref{fig:brauer-to-rk-comparison} as a subregion of the full CPTP region of Brauer channels.
The figure also shows the entanglement-breaking Brauer channels, which are the channels $\Phi_{f,b}$ with $f\geq 0$ and $b\leq 1/d$ \cite{keyl2002fundamentals}.
Every entanglement-breaking channel is antidegradable, and hence this rectangle is contained in the antidegradable region.

\section{Maximum output $\alpha$-norm and minimum output Renyi entropy}\label{sec:output-p-norm_-p-entropy}
The Werner-Holevo channel was introduced in \cite{werner2002counterexample} as a counterexample to a conjecture on the multiplicativity of output $\alpha$-norms. It was shown that the maximally entangled state, when used as input to $2$ copies of a Werner-Holevo channel, has an output $\alpha$-norm greater than the square of the maximum output $\alpha$-norm of a single copy of the channel. In \Cref{subsec:brauer-lp-norm} we compute the maximum output $\alpha$-norm of every Brauer channel, in \Cref{subsec: gen-wh} we determine when the maximally entangled and GHZ inputs violate multiplicativity for the generalized Werner-Holevo channels, and in \Cref{subsec:two-copy-2-norm} we prove that the maximum output $2$-norm is multiplicative for two copies of every Brauer channel.
Finally, in \Cref{subsec:brauer-moe} we prove strong additivity of the minimum output entropy for a region of Brauer channels that are not entanglement-breaking.

\subsection{Explicit formulas for all Brauer channels}\label{subsec:brauer-lp-norm}

In this subsection we derive explicit formulas for the maximum output $\alpha$-norm of every Brauer channel and determine the pure input states that achieve it.

Throughout this subsection we consider a Brauer channel $\Phi=\Phi_{p,q}$ as in \eqref{eq:brauer-channel-pq}, with $t=(1-p-q)/d$ as in \eqref{eq:t-def}, and we fix a unit vector $|\psi\rangle\in\C^d$.
Then $\Phi(\psi)=tI+p|\psi\rangle\langle\psi|+q|\psi^*\rangle\langle\psi^*|,$
where $^*$ denotes entrywise complex conjugation.
To describe the spectrum of $\Phi(\psi)$, we consider the overlap $u\coloneqq |\langle\psi|\psi^*\rangle|\in[0,1].$
One then finds that $t$ is an eigenvalue of $\Phi(\psi)$ of multiplicity $d-2$, and that the remaining eigenvalues are
\begin{equation}\label{eq:lambda-pm-u-renyi}
\lambda_\pm(u)=t+\frac{p+q}{2}\pm \frac12\sqrt{(p-q)^2+4pqu^2}.
\end{equation}
Define, for $\alpha\ge 1$,
$F_\alpha(u)\coloneqq \tr\big(\Phi(\psi)^\alpha\big)=\lambda_+(u)^\alpha+\lambda_-(u)^\alpha+(d-2)t^\alpha.$ Since $t$ is constant, maximizing $F_\alpha(u)$ reduces to maximizing
$\lambda_+(u)^\alpha+\lambda_-(u)^\alpha$.
We note here that the sum $\lambda_+(u)+\lambda_-(u)=2t+p+q=:c$ is independent of $u$, whereas the gap
\begin{align}
\Xi(u)\coloneqq \lambda_+(u)-\lambda_-(u)=\sqrt{(p-q)^2+4pqu^2}
\end{align} does depend on $u$.

\begin{lemma}\label[lemma]{lem:sum-powers-increasing-gap}
Fix $c\ge 0$ and $\alpha\ge 1$. For $\delta\in[0,c]$, define
\begin{align}
g_\alpha(\delta)\coloneqq \Big(\frac{c+\delta}{2}\Big)^\alpha+\Big(\frac{c-\delta}{2}\Big)^\alpha.
\end{align}
Then $g_\alpha(\delta)$ is nondecreasing in $\delta$ for $\delta>0$.
\end{lemma}

\begin{proof}
Taking the derivative,
\begin{align}
g_\alpha'(\delta)=\frac{\alpha}{2}\Big[\Big(\frac{c+\delta}{2}\Big)^{\alpha-1}-\Big(\frac{c-\delta}{2}\Big)^{\alpha-1}\Big]\ge 0,
\end{align}
since $x\mapsto x^{\alpha-1}$ is nondecreasing for $\alpha\ge 1$.
\end{proof}

By \Cref{lem:sum-powers-increasing-gap}, for fixed sum $c$ the quantity
$\lambda_+(u)^\alpha+\lambda_-(u)^\alpha$ is maximized when $|\lambda_+(u)-\lambda_-(u)|=\Xi(u)$ is maximized.
Now view $\Xi$ as a function of $s=u^2\in[0,1]$ with \begin{align}\Xi(s)=\sqrt{(p-q)^2+4pqs}.\end{align} This function of $s$ is maximized at an endpoint:
$\Xi(u)$ is largest at $u=1$ in the regime $pq\ge 0$, and maximized at $u = 0$ when $pq<0$.
Thus the channel output has the following spectrum, depending on the value of $u =|\langle\psi|\psi^*\rangle|$:
\begin{subequations}
\label{eq:spec}
\begin{align}
u=1\colon \quad \spec(\Phi(\psi))&=\begin{cases}
\lambda_1\coloneqq t+p+q\\ \lambda_2\coloneqq t\ \text{with multiplicity }d-1\end{cases}\\
u=0\colon \quad \spec(\Phi(\psi))&=
\begin{cases}
\mu_1\coloneqq t+q\\
\mu_2\coloneqq t+p\\
\mu_3\coloneqq t\ \text{with multiplicity }d-2.
\end{cases}
\end{align}
\end{subequations}

We thus arrive at explicit formulas for the maximum output $\alpha$-norm of Brauer channels, which also yield explicit formulas for the minimum output $\alpha$-entropy via \eqref{eq:min-output-renyi}.
\begin{theorem}\label{thm:nu-p-brauer}
Let $\Phi_{p,q}$ be a Brauer channel as defined in \eqref{eq:brauer-channel-pq} and let $1 < \alpha<\infty$. Then
\begin{equation}\label{eq:nu-p-brauer}
\nu_\alpha(\Phi)^\alpha=
\begin{cases}
\lambda_1^\alpha+(d-1)\lambda_2^\alpha, & pq\ge 0,\\[3pt]
\mu_1^\alpha+\mu_2^\alpha+(d-2)\mu_3^\alpha, & pq<0.
\end{cases}
\end{equation}
Moreover, the maximizing inputs $|\psi\rangle$ may be taken with $u=|\langle\psi|\psi^*\rangle|=1$ when $pq\ge 0$ and with $u=0$ when $pq<0$.
\end{theorem}

\begin{proof}
By convexity of $\|\cdot\|_\alpha$ for $\alpha\ge 1$, it suffices to maximize over pure inputs.
For a pure input, \eqref{eq:lambda-pm-u-renyi} gives eigenvalues $\{\lambda_+(u),\lambda_-(u),t,\dots,t\}$,
hence $\tr(\Phi(\psi)^\alpha)=\lambda_+(u)^\alpha+\lambda_-(u)^\alpha+(d-2)t^\alpha$.
For fixed $c=\lambda_+(u)+\lambda_-(u)$, \Cref{lem:sum-powers-increasing-gap} shows that
$\lambda_+(u)^\alpha+\lambda_-(u)^\alpha$ is maximized by maximizing $\Xi(u)$.
The endpoint analysis of $\Xi(u)$ yields $u=1$ if $pq\ge 0$ and $u=0$ if $pq<0$.
Plugging in the corresponding spectrum depending on $u$ from \eqref{eq:spec} gives \eqref{eq:nu-p-brauer}.
\end{proof}

\subsection{Generalized Werner-Holevo channels}\label{subsec: gen-wh}
We now restrict to the generalized Werner-Holevo channels, which contain the original counterexample of Werner and Holevo, and compare the output $\alpha$-norm of the maximally entangled input through two copies with the single-copy maximum.

Fix $d\ge2$. Let $\{E_{ij}\}_{i,j=1}^d$ be the matrix units on $\C^d$, so $\tr(E_{ij})=\delta_{ij}$ and $E_{ij}^T=E_{ji}$. Let
\begin{align}
\Phi = \frac{1}{\sqrt d}\sum_{i=1}^d |ii\rangle \in \C^d\otimes\C^d,
\qquad
\rho_\Phi = |\Phi\rangle\langle\Phi| = \frac{1}{d}\sum_{i,j=1}^d E_{ij}\otimes E_{ij}.
\end{align}
We consider the one-parameter family of generalized Werner-Holevo channels
\begin{equation}
\label{eq:family-def}
\mathcal W_s^{(d)} = (1-s)\mathcal W^{(d,0)} + s\mathcal W^{(d,1)},
\qquad s\in[0,1],
\end{equation}
where
\begin{equation}
\label{eq:W01}
\mathcal W^{(d,1)}(X)=\frac{\tr(X)\I - X^T}{d-1},
\qquad
\mathcal W^{(d,0)}(X)=\frac{\tr(X)\I + X^T}{d+1}.
\end{equation}
For brevity write $\mathcal W_s=\mathcal W_s^{(d)}$. For all $X\in\mathcal B(\C^d)$ we can write
\begin{align}
\mathcal W_s(X) = c_I\tr(X)\I + c_TX^T,\end{align}
where $
c_I=\frac{d-1+2s}{d^2-1}$
and
$c_T=\frac{d-1-2s d}{d^2-1}$.
Moreover, $c_I+c_T=\dfrac{2(1-s)}{d+1}$. For any unit vector $\psi\in\C^d$,
\begin{equation}
\label{eq:onecopy-image}
\mathcal W_s(|\psi\rangle\langle\psi|) = c_I\I + c_T|\bar\psi\rangle\langle\bar\psi|,
\end{equation}
where the bar denotes entrywise complex conjugation in the computational basis. For any density operator $\rho$ and any $\alpha\in[1,\infty]$, by convexity of $\alpha$-norms we have
\begin{align}
\|\mathcal W_s(\rho)\|_\alpha \le \nu_\alpha^{(1)}(s),
\label{eq:onecopy-bound}
\end{align}
and for $1\leq \alpha<\infty$ the value of $\nu_\alpha^{(1)}(s)$ on a pure state is given by $\nu_\alpha^{(1)}(s) = \big((c_I+c_T)^\alpha + (d-1)c_I^\alpha\big)^{1/\alpha},
$
with equality for every pure input. For $\alpha=\infty$ the value is
\begin{align}
    \nu_\infty^{(1)}(s)=\max\{c_I+c_T,c_I\}.
\end{align}
Equivalently,
\begin{align}
    \nu_\infty^{(1)}(s)
    =
    \begin{cases}
        c_I+c_T, & 0\le s\le \dfrac{d-1}{2d},\\[0.8ex]
        c_I, & \dfrac{d-1}{2d}\le s\le 1.
    \end{cases}
\end{align} Let $Y_s=(\mathcal W_s\otimes\mathcal W_s)(\rho_\Phi)$. Then
\begin{equation}
\label{eq:twocopy-Y}
 Y_s = a\I\otimes\I + b\rho_\Phi ,
\qquad
\ a = c_I^2 + \frac{2}{d}c_I c_T,\quad b = c_T^2.
\end{equation}
Consequently the spectrum of $Y_s$ is $\{a+b,a,\ldots,a\}$ with multiplicities $1$ and $d^2-1$. Hence for $1\leq \alpha<\infty$,
\begin{equation}
\label{eq:twocopy-pnorm}
\|Y_s\|_\alpha = \big((a+b)^\alpha + (d^2-1)a^\alpha\big)^{1/\alpha}.
\end{equation}
For $\alpha=\infty$, the limiting norm is $\|Y_s\|_\infty=a+b$, since $b=c_T^2\geq0$.

For $s = 1$, $d = 3$, we have $c_I = \frac12$ and $c_T = -\frac12$, and so $ a= \frac14 - \frac16 = \frac{1}{12}, b = \frac14.$ Thus \begin{align} \|Y_s\|_\alpha = \frac{1}{3}\Big(1+2^{3-2\alpha}\Big)^{1/\alpha},\end{align} which recovers the expression in \cite{werner2002counterexample}. For fixed $d$ and $1\leq \alpha<\infty$, define
\begin{align}
D(s)\coloneqq \log\|(\mathcal W_s^{\otimes2})(\rho_\Phi)\|_\alpha-2\log\nu_\alpha^{(1)}(s)
= \frac{1}{\alpha}\log\frac{(a+b)^\alpha+(d^2-1)a^\alpha}{\big((c_I+c_T)^\alpha+(d-1)c_I^\alpha\big)^2}.\end{align}
If $D(s)>0$, the maximally entangled input witnesses a violation of multiplicativity of the maximum output $\alpha$-norm. For $d = 3$ and $\alpha = 5$, the unique sign-changing root in $[0,1]$ is $s_\star\approx 0.98775$. There is also a zero at $s=1/3$, where the channel is completely depolarizing. We have $D(s)>0$ for $s\in(s_\star,1]$ and $D(s)\le0$ otherwise. Thus, for these values of $d$ and $\alpha$, the maximally entangled input witnesses nonmultiplicativity only close to $s = 1$.

\subsubsection{GHZ states}

The same calculation can be carried out for the $n$-partite GHZ input
\begin{align}
|\mathrm{GHZ}_{d,n}\rangle=\frac{1}{\sqrt d}\sum_{i=1}^d |i\rangle^{\otimes n},
\qquad
\rho_{\mathrm{GHZ}}^{(n)}
=\frac1d\sum_{i,j=1}^d E_{ij}^{\otimes n}.
\end{align}
For the generalized Werner-Holevo channel
$\mathcal W_s(X)=c_I\tr(X)I+c_TX^T$, set
\begin{align}
Y_{s,n}\coloneqq \mathcal W_s^{\otimes n}(\rho_{\mathrm{GHZ}}^{(n)}).
\end{align}
Since $\mathcal W_s(E_{ii})=c_I I+c_T E_{ii}$ and
$\mathcal W_s(E_{ij})=c_T E_{ji}$ for $i\ne j$, we have
\begin{equation}\label{eq:ghz-wh-output}
Y_{s,n}
=\frac1d\sum_{i=1}^d (c_I I+c_TE_{ii})^{\otimes n}
+\frac{c_T^n}{d}\sum_{i\ne j}E_{ji}^{\otimes n}.
\end{equation}
Thus $Y_{s,n}$ is diagonal except on the $d$-dimensional subspace
$\mathrm{span}\{|i\rangle^{\otimes n}:1\le i\le d\}$.
For a string $\mathbf k\in\{1,\ldots,d\}^n$ of type $\mathbf m=(m_1,\ldots,m_d)$, the corresponding diagonal entry is
\begin{align}
D_{\mathbf m}
=\frac1d\sum_{i=1}^d (c_I+c_T)^{m_i}c_I^{n-m_i}.
\end{align}
Since $Y_{s,n}$ is diagonal outside this subspace, these entries are eigenvalues for all nonconstant strings, with the usual multinomial multiplicities.
On the constant-string subspace, the diagonal entries are all equal to
$D_{\mathrm{const}}=\frac1d\big((c_I+c_T)^n+(d-1)c_I^n\big)$ and every off-diagonal entry is $c_T^n/d$, so that the remaining eigenvalues are
\begin{align}
D_{\mathrm{const}}+\frac{d-1}{d}c_T^n
\quad\text{and}\quad
D_{\mathrm{const}}-\frac{1}{d}c_T^n
\end{align}
with multiplicities $1$ and $d-1$, respectively.
We therefore obtain, for $1\leq \alpha<\infty$,
\begin{equation}\label{eq:ghz-wh-pnorm}
\|Y_{s,n}\|_\alpha^\alpha
=
\left(D_{\mathrm{const}}+\frac{d-1}{d}c_T^n\right)^\alpha
+(d-1)\left(D_{\mathrm{const}}-\frac{1}{d}c_T^n\right)^\alpha
+\sum_{\substack{\mathbf m\in\mathbb Z_{\geq0}^d\\ \sum_i m_i=n\\ |\mathrm{supp}(\mathbf m)|\ge 2}}
\binom{n}{\mathbf m}D_{\mathbf m}^\alpha .
\end{equation}
Here the sum runs over all $\mathbf m=(m_1,\ldots,m_d)\in\mathbb Z_{\geq0}^d$ with $\sum_i m_i=n$, i.e., over the possible symbol counts of a string in $\{1,\ldots,d\}^n$, and $\binom{n}{\mathbf m}=n!/\prod_i m_i!$ denotes the multinomial coefficient.
As in the two-copy case, the GHZ input witnesses an $n$-copy violation of multiplicativity whenever
\begin{align}
\|Y_{s,n}\|_\alpha>\bigl(\nu_\alpha^{(1)}(s)\bigr)^n,
\end{align}
where $\nu_\alpha^{(1)}(s)$ is the one-copy value given immediately after
\eqref{eq:onecopy-bound}.
For $n=2$, this reduces to the two-copy test with the maximally entangled input discussed above.

We evaluated \eqref{eq:ghz-wh-pnorm} numerically, and checked it against a direct diagonalization of $Y_{s,n}$ for small $n$.
For $d=3$, \Cref{tab:ghz-violations} lists, for $n=2,3,4$, the smallest $\alpha$ for which the GHZ input witnesses a violation at $s=1$, and the values $s_\star$ such that a violation occurs for $s\in(s_\star,1]$.
For $n=2$ and $s=1$, violations occur for $\alpha>4.7823$, which is consistent with the counterexample of Werner and Holevo for $\alpha>4.79$ \cite{werner2002counterexample}.
For $n=3$ we found no violation for any $s\in[0,1]$, and for $n=4$ violations require larger values of $\alpha$ and occur in a smaller interval of $s$ than for $n=2$.
In the cases we considered, the GHZ input on more than two copies therefore does not give violations beyond those of the maximally entangled input on two copies.
For $n=2$ and $s=1$, the smallest $\alpha$ with a violation increases with the dimension, and equals $5.3134$ for $d=4$ and $5.7199$ for $d=5$.

\begin{table}[htbp]
\centering
\caption{Violations of multiplicativity of the maximum output $\alpha$-norm witnessed by the GHZ input $\rho_{\mathrm{GHZ}}^{(n)}$ for the qutrit generalized Werner-Holevo channels $\mathcal W_s^{(3)}$. The second column gives the smallest $\alpha$ for which $\|Y_{1,n}\|_\alpha>\nu_\alpha^{(1)}(1)^n$, and the remaining columns give $s_\star$ such that a violation occurs exactly for $s\in(s_\star,1]$. A dash means that no violation occurs for $s\in[0,1]$, and for $n=3$ none was found for $\alpha\leq 200$ at $s=1$.}
\label{tab:ghz-violations}
\begin{tabular}{@{}ccccc@{}}
\toprule
$n$ & smallest $\alpha$ at $s=1$ & $s_\star$, $\alpha=5$ & $s_\star$, $\alpha=10$ & $s_\star$, $\alpha=20$\\
\midrule
$2$ & $4.7823$ & $0.98775$ & $0.85442$ & $0.78650$\\
$3$ & - & - & - & -\\
$4$ & $9.6374$ & - & $0.99479$ & $0.92504$\\
\bottomrule
\end{tabular}
\end{table}

\subsection{Multiplicative maximum output $2$-norm}
\label{subsec:two-copy-2-norm}

In this subsection we show that the minimum output Renyi $2$-entropy for all Brauer channels is additive for two copies.
Let $H_d$ be the real vector space of $d \times d$ Hermitian matrices.
Let $H_{d,0} = \{X \in H_d : \tr(X) = 0\}$ be the subspace of traceless Hermitian matrices.

\subsubsection{Previous work}
\label{sec:2-moe-previous-work}

We first review some relevant previous results for additivity of minimum output Renyi $2$-entropy.
In \cite{fukuda-gour}, the authors study the minimum output entropy of general unital channels $\Phi\colon H_d \to H_d$.
To describe such channels, choose an orthonormal basis $M_1, \ldots, M_{d^2-1}$ of $H_{d,0}$.
The restriction of $\Phi$ to $H_{d,0}$ is represented by a real matrix $B_{\Phi}$ with matrix entries $(B_{\Phi})_{i,j} = \tr(M_i \Phi(M_j))$.
Define $A_{\Phi} \coloneqq  B_{\Phi}^T B_{\Phi}$.
Then the operator norm $\norm{A_{\Phi}}_{\infty}$ is the square of the largest singular value of $\Phi$ on $H_{d,0}.$
We will use the following form of Brauer channels:
\begin{align}\Phi_{p,q}(X) = pX + qX^T + \frac{1-p-q}{d}\tr(X) I_d.\end{align}
One can write $H_{d,0} = S \oplus K$ where $S = \{X \in H_{d,0}: X^T = X\}$ is the subspace of real symmetric traceless matrices and $K = \{X \in H_{d,0}: X^T = -X\}$ is the space of traceless purely imaginary skew-symmetric matrices. For $X \in H_{d,0}$, the output of a Brauer channel is $\Phi_{p,q}(X) = pX + qX^T.$
Hence, $\Phi_{p,q}(X) = (p + q)X$ on the subspace $S$, and $\Phi_{p,q}(X) = (p - q)X$ on $K$. Thus for an appropriate choice of basis for $H_{d,0}$ the matrix $B_{\Phi}$ is block diagonal and of the form
\begin{align}
B_\Phi &\cong \begin{pmatrix}
    (p+q) I_{\dim S} & 0\\
    0 & (p-q) I_{\dim K}
\end{pmatrix}.
\intertext{and thus }
A_{\Phi} &\cong \begin{pmatrix}
    (p+q)^2I_{\dim S} & 0\\
    0 & (p-q)^2 I_{\dim K}
\end{pmatrix}.
\end{align}
The authors in \cite{fukuda-gour} define a quantity $\gamma(\Phi)$ for unital trace-preserving maps $\Phi$, which we define for equal input and output dimensions as follows:
\begin{align}
\gamma(\Phi) =
\begin{cases}
   \frac{1}{d} + \left(1-\frac{1}{d}\right)\norm{A_{\Phi}}_{\infty} , & \text{if } \norm{A_{\Phi}}_{\infty} \leq 1\\
   \norm{A_{\Phi}}_{\infty} , & \text{if } \norm{A_{\Phi}}_{\infty} > 1
\end{cases}
\label{eq:gamma-quantity}
\end{align}
We define the norm 
\begin{align} 
	\norm{\Phi}_{1 \to 2} = \max_{\rho \geq 0, \tr \rho = 1} \norm{\Phi(\rho)}_2,
\end{align} 
where $\norm{\sigma}_2 \coloneqq \sqrt{\tr(\sigma^2)}$, so that $\norm{\Phi}_{1\to 2}=\nu_2(\Phi)$ for a channel $\Phi$.
One of the main results of \cite{fukuda-gour} is that, if $\gamma(\Phi) = \norm{\Phi}_{1 \to 2}^2$, then $\Phi$ has strongly multiplicative $(1\to 2)$-norm: For every completely positive map $\Omega$,
\begin{align} 
	\norm{\Phi \otimes \Omega}_{1 \to 2} = \norm{\Phi}_{1 \to 2} \norm{\Omega}_{1 \to 2}.
\end{align}
Equivalently,
$S_{2,\min}(\Phi \otimes \Omega) = S_{2,\min}(\Phi) + S_{2,\min}(\Omega).$
By \Cref{thm:nu-p-brauer} and the calculation in \Cref{subsec:brauer-lp-norm},
if $pq \geq 0$, then
\begin{align}
\norm{\Phi_{p,q}}_{1 \to 2}^2 = dt^2 + 2t(p+q) + (p+q)^2 = \frac{1}{d} + \left(1- \frac{1}{d}\right) (p+q)^2
\end{align}
where
$t=(1-p-q)/d$.
On the other hand, if $pq < 0$, then
\begin{align}
\norm{\Phi_{p,q}}_{1 \to 2}^2 = dt^2 + 2t(p+q) + p^2+q^2 = \frac{1}{d} + \left(1- \frac{1}{d}\right) (p + q)^2 - 2pq.
\end{align}
If $pq \geq 0$, $\norm{A_{\Phi}}_{\infty} = (p+q)^2.$ Thus \begin{align}\gamma(\Phi_{p,q}) = \frac{1}{d} + (1-\frac{1}{d}) (p+q)^2 = \norm{\Phi_{p,q}}^2_{1 \to 2}.\end{align} So the Fukuda-Gour criterion applies and we get \begin{align}S_{2,\min}(\Phi_{p,q} \otimes \Omega) = S_{2,\min}(\Phi_{p,q}) + S_{2,\min}(\Omega)\end{align} for each channel $\Omega.$

When $pq < 0$ and $d > 2$, the larger eigenvalue of $A_{\Phi}$ is $(p-q)^2$, so \begin{align}\gamma(\Phi_{p,q}) = \frac{1}{d} + \left(1-\frac{1}{d}\right)(p-q)^2.\end{align} But \begin{align}\norm{\Phi_{p,q}}_{1 \to 2}^2 = \gamma(\Phi_{p,q}) + 2pq \left(1-\frac{2}{d}\right) < \gamma(\Phi_{p,q}),\end{align} so the Fukuda-Gour criterion does not apply in this case.

For comparison, \cite[Theorem~2]{dierckx-fannes-vandenplas} gives a sufficient
criterion for strong additivity of the minimum output $2$-entropy. For Brauer
channels $\Phi_{p,q}$, this criterion becomes
\begin{align}
1+(d-1)\big((p+q)^2+2dpq\big)\ge0.
\end{align}
Within the CPTP region, this criterion covers a strict superset of the same-sign region $pq\ge0$. For $d>2$, it still does not cover the entire Brauer CPTP region.

\begin{figure}[t]
    \centering
    \includegraphics[width=0.75\linewidth,height=0.65\textheight,keepaspectratio]{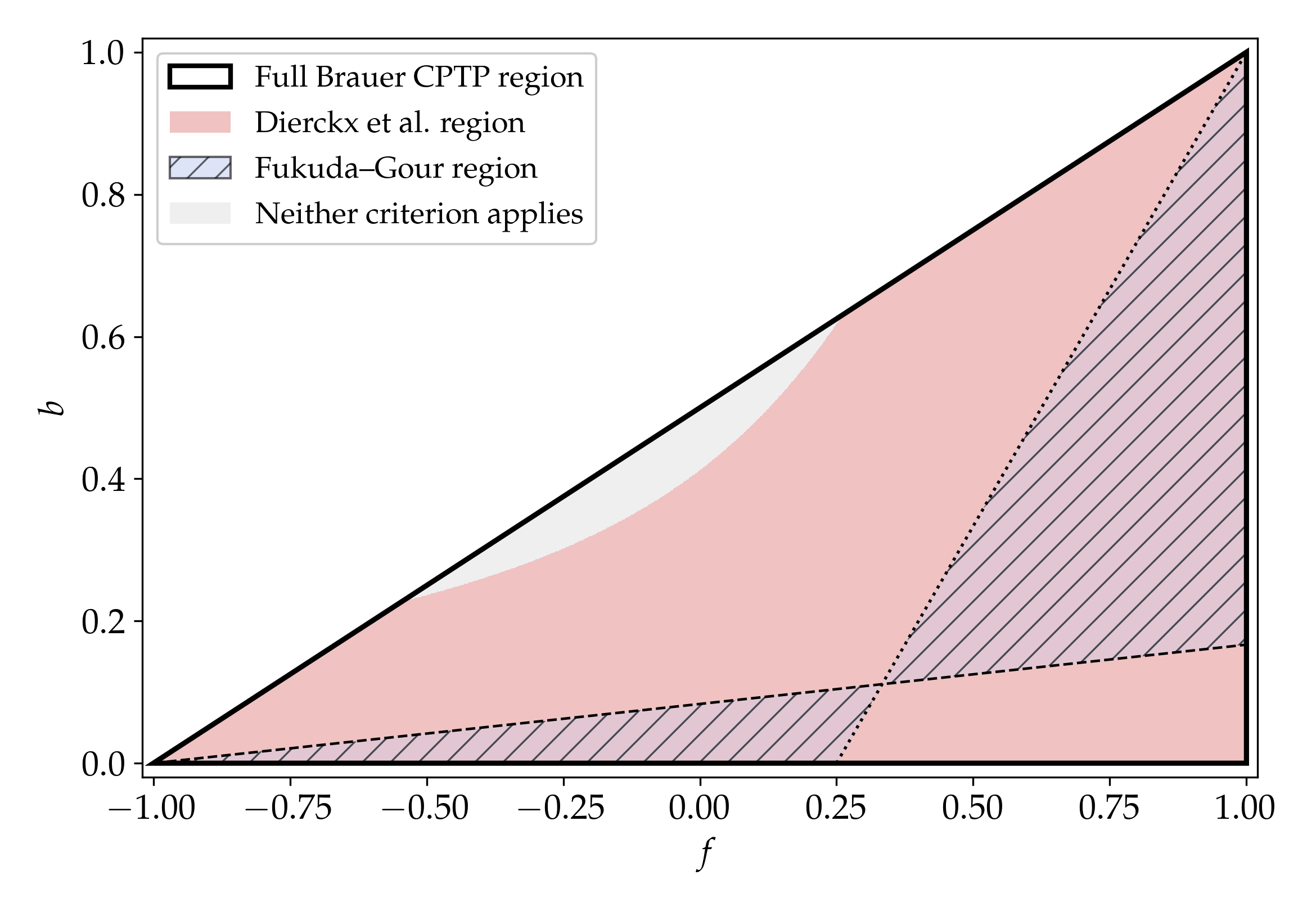}
    \caption{Regions of multiplicativity of the maximum output $2$-norm for qutrit Brauer channels from \cite{fukuda-gour} and \cite{dierckx-fannes-vandenplas}. The black triangle is the full CPTP region of Brauer channels, and in the grey region multiplicativity of the output $2$-norm does not follow from these criteria.}
\label{fig:re2-regions-compare}
\end{figure}

Michalakis~\cite[Theorem~4]{michalakis} proved that the depolarized Werner-Holevo channels in \eqref{eq:depolarized-wh} satisfy
\begin{align}
\nu_2(H_\lambda\otimes H_\lambda)=\nu_2(H_\lambda)^2.
\end{align}
Thus their minimum output $2$-entropy is additive for two identical copies.

\subsubsection{New additivity results}
We now prove that the minimum output $2$-entropy is additive for two copies of every Brauer channel. The argument is similar in spirit to those in \cite{fukuda2005extending}, where one starts with a pair of channels for which one has a multiplicativity result and extends this to a new pair of channels.

We use the parametrization $\Phi_{p,q}=p\id+q\top+(1-p-q)\Delta$ from \eqref{eq:brauer-channel-pq}, and we first record how these maps compose.

\begin{lemma}\label{lem:brauer-composition}
For all real parameters $(p_1,q_1)$ and $(p_2,q_2)$,
\begin{align}
\Phi_{p_1,q_1}\circ \Phi_{p_2,q_2}=\Phi_{p_1p_2+q_1q_2,\ p_1q_2+q_1p_2}.
\end{align}
\end{lemma}

\begin{proof}
Using the relations
\begin{align}
\top^2=\mathrm{id},
\qquad
\Delta\circ \top=\top\circ \Delta=\Delta,
\qquad
\Delta\circ \Delta=\Delta,
\end{align}
a direct expansion gives
\begin{align}
\Phi_{p_1,q_1}\circ \Phi_{p_2,q_2}
=
(p_1p_2+q_1q_2)\id
+
(p_1q_2+q_1p_2)\top
+
\bigl(1-(p_1p_2+q_1q_2)-(p_1q_2+q_1p_2)\bigr)\Delta,
\end{align}
which is exactly $\Phi_{p_1p_2+q_1q_2,\ p_1q_2+q_1p_2}$.
\end{proof}

\begin{lemma}\label{lem:mixed-sign-factorization}
Assume $\Phi_{p,q}$ is a Brauer channel and $p>0>q$. Define
\begin{align}
D_r\coloneqq \Phi_{r,0},
\qquad
H_\lambda\coloneqq \Phi_{\lambda,-\frac{1-\lambda}{d-1}},
\qquad
r\coloneqq p-(d-1)q,
\qquad
\lambda\coloneqq \frac{p}{r}.
\end{align}
Then $0\le r\le 1$, $0\le \lambda\le 1$, and
$\Phi_{p,q}=D_r\circ H_\lambda.$
\end{lemma}

\begin{proof}
Since $q<0$, we have $r=p-(d-1)q>0,$
so $\lambda=p/r$ is well-defined and satisfies $0<\lambda\le 1$. Since $q<0$, the CPTP condition $t\geq|q|$ in \eqref{eq:cptp-in-pq} is equivalent to $p-(d-1)q\le 1,$
hence $r\le 1$. By Lemma \ref{lem:brauer-composition},
\begin{align}D_r\circ H_\lambda
=
\Phi_{r,0}\circ \Phi_{\lambda,-\frac{1-\lambda}{d-1}}
=
\Phi_{r\lambda,\ -r\frac{1-\lambda}{d-1}}.\end{align}
Now
$r\lambda=p,$ and
\begin{align}
-r\frac{1-\lambda}{d-1}
=
-r\frac{1-p/r}{d-1}
=
-\frac{r-p}{d-1}
=
q.
\end{align}
Therefore $D_r\circ H_\lambda=\Phi_{p,q}.$
\end{proof}

\begin{lemma}\label{lem:transpose-reduction}
For all real $p,q$, we have $\Phi_{p,q}=\top\circ\Phi_{q,p}$. If $\Phi_{p,q}$ is a Brauer channel with $p<0<q$, then $\Phi_{q,p}$ is also a Brauer channel.
\end{lemma}

\begin{proof}
The identity follows directly from the definition. For the second claim, set $t=(1-p-q)/d$. Complete positivity of $\Phi_{p,q}$ gives $t-q\ge0$ and $t+q+dp\ge0$. Hence $t\ge q>0$ and
\begin{align}
t+p\ge\frac{(d-1)t-q}{d}\ge0.
\end{align}
The Choi eigenvalues of $\Phi_{q,p}$ are $t-p$, $t+p$, and $t+p+dq$, which are therefore nonnegative. The map is trace-preserving by definition.
\end{proof}

\begin{lemma}\label{lem:one-sided-depolarizing}
Let $\cH_A, \cH_B$ be finite-dimensional vector spaces, and let $X$ be a Hermitian operator on $\cH_A\otimes \cH_B$. Write
$X_B\coloneqq \tr_A X.$ Then
\begin{align}
(D_r\otimes \mathrm{id}_B)(X)
=
rX+\frac{1-r}{d}I_A\otimes X_B
\end{align}
and
\begin{align}
\bigl\|(D_r\otimes \mathrm{id}_B)(X)\bigr\|_2^2
=
r^2\|X\|_2^2+\frac{1-r^2}{d}\|X_B\|_2^2.
\end{align}
\end{lemma}
\begin{proof}
    The first identity is immediate from the definition of $D_r$:
\begin{align}
(D_r\otimes \mathrm{id}_B)(X)
=
rX+(1-r)(\Delta\otimes \mathrm{id}_B)(X)
=
rX+\frac{1-r}{d}I_A\otimes \tr_A X.
\end{align}
Hence
\begin{align*}
\bigl\|(D_r\otimes \mathrm{id}_B)(X)\bigr\|_2^2
&=
\left\|rX+\frac{1-r}{d}I_A\otimes X_B\right\|_2^2 \\
&=
r^2\|X\|_2^2
+
\frac{2r(1-r)}{d}\tr\bigl(X(I_A\otimes X_B)\bigr)
+
\frac{(1-r)^2}{d^2}\|I_A\otimes X_B\|_2^2.
\end{align*}
Since $X$ is Hermitian,
\begin{align}
\tr\bigl(X(I_A\otimes X_B)\bigr)
&=
\tr\bigl((\tr_A X)X_B\bigr)
=
\tr(X_B^2)
=
\|X_B\|_2^2,
\intertext{and}
\|I_A\otimes X_B\|_2^2
&=
\tr(I_A)\tr(X_B^2)
=
d\|X_B\|_2^2.
\end{align}
Substituting these identities gives
\begin{align}
\bigl\|(D_r\otimes \mathrm{id}_B)(X)\bigr\|_2^2
=
r^2\|X\|_2^2
+
\left(\frac{2r(1-r)}{d}+\frac{(1-r)^2}{d}\right)\|X_B\|_2^2
=
r^2\|X\|_2^2+\frac{1-r^2}{d}\|X_B\|_2^2,
\end{align}
proving the claim.
\end{proof}

\begin{corollary}\label{cor:depolarizing-on-nu2}
For every channel $\Psi$,
\begin{align}
\nu_2(D_r\circ \Psi)^2
=
r^2\nu_2(\Psi)^2+\frac{1-r^2}{d}.
\end{align}
\end{corollary}

\begin{proof}
Let $\rho$ be any input state and set $\sigma\coloneqq \Psi(\rho).
$ Using $D_r(\sigma)=r\sigma+(1-r)\frac{I}{d},$
we compute
\begin{align*}
\|D_r(\sigma)\|_2^2
&=
\tr\left(\left(r\sigma+(1-r)\frac{I}{d}\right)^2\right) \\
&=
r^2\tr(\sigma^2)
+
\frac{2r(1-r)}{d}\tr(\sigma)
+
\frac{(1-r)^2}{d^2}\tr(I) \\
&=
r^2\|\sigma\|_2^2+\frac{1-r^2}{d}.
\end{align*}
Therefore $\|(D_r\circ \Psi)(\rho)\|_2^2
=
r^2\|\Psi(\rho)\|_2^2+\frac{1-r^2}{d}.$ Taking the maximum over all input states $\rho$ yields the desired result.
\end{proof}

The following lemma may be of independent interest. See \cite{fukuda2005extending} for results along similar lines, where additivity of the minimum output $2$-entropy for one pair of channels can be extended to a new pair of channels.

\begin{lemma}\label{lem:transfer}
Let $\Psi$ and $\Omega$ be channels, with $\Psi$ having output dimension $d$, and let $r\in[0,1]$. If
\begin{align}
\nu_2(\Psi\otimes \Omega)=\nu_2(\Psi)\nu_2(\Omega),
\end{align}
then
\begin{align}
\nu_2((D_r\circ \Psi)\otimes \Omega)
=
\nu_2(D_r\circ \Psi)\nu_2(\Omega).
\end{align}
\end{lemma}
\begin{proof}
Let $\rho$ be any input state for $(D_r\circ \Psi)\otimes \Omega$, and write $Z\coloneqq (\Psi\otimes \Omega)(\rho).$
Then $Z$ is a state on $\cH_A\otimes \cH_B$, and Lemma \ref{lem:one-sided-depolarizing} gives
\begin{align}
\|((D_r\circ \Psi)\otimes \Omega)(\rho)\|_2^2
=
\|(D_r\otimes \mathrm{id})(Z)\|_2^2
=
r^2\|Z\|_2^2+\frac{1-r^2}{d}\|Z_B\|_2^2,
\end{align}
where $Z_B=\tr_A Z$. Using the assumed multiplicativity, $\|Z\|_2^2
\le
\nu_2(\Psi\otimes \Omega)^2
=
\nu_2(\Psi)^2\nu_2(\Omega)^2.$
Also, $Z_B
=
\tr_A\bigl((\Psi\otimes \Omega)(\rho)\bigr)
=
\Omega(\rho_B),$ since $\Psi$ is trace-preserving, and therefore $\|Z_B\|_2^2\le \nu_2(\Omega)^2.$ Hence
\begin{align*}
\|((D_r\circ \Psi)\otimes \Omega)(\rho)\|_2^2
&\le
r^2\nu_2(\Psi)^2\nu_2(\Omega)^2
+
\frac{1-r^2}{d}\nu_2(\Omega)^2 \\
&=
\left(r^2\nu_2(\Psi)^2+\frac{1-r^2}{d}\right)\nu_2(\Omega)^2 \\
&=
\nu_2(D_r\circ \Psi)^2\nu_2(\Omega)^2,
\end{align*}
where the last step uses Corollary \ref{cor:depolarizing-on-nu2}. Taking the supremum over $\rho$ yields
\begin{align}
\nu_2((D_r\circ \Psi)\otimes \Omega)
\le
\nu_2(D_r\circ \Psi)\nu_2(\Omega).
\end{align} The reverse inequality always holds, which one can see by considering product states as inputs to the channels.
Thus we have shown the equality
\begin{align}
\nu_2((D_r\circ \Psi)\otimes \Omega)
=
\nu_2(D_r\circ \Psi)\nu_2(\Omega),
\end{align}
holds, which completes the proof.
\end{proof}

\begin{theorem}\label{thm:mixed-sign-two-copy}
Let
\begin{align}
\Phi_{p,q}(\rho)=p\rho+q\rho^T+(1-p-q)\Delta(\rho)
\end{align}
be a Brauer channel on $M_d$. If $pq<0$, then
\begin{align}
\nu_2(\Phi_{p,q}^{\otimes 2})=\nu_2(\Phi_{p,q})^2.
\end{align}
Equivalently,
\begin{align}
S_{2,\min}(\Phi_{p,q}^{\otimes 2})
=
2S_{2,\min}(\Phi_{p,q}).
\end{align}
\end{theorem}

\begin{proof}
Assume first that $p>0>q$. By Lemma \ref{lem:mixed-sign-factorization}, there exist $r,\lambda\in[0,1]$ such that $\Phi_{p,q}=D_r\circ H_\lambda.$
Michalakis's result~\cite[Theorem~4]{michalakis} gives
\begin{align}
\nu_2(H_\lambda\otimes H_\lambda)=\nu_2(H_\lambda)^2.
\end{align}
Applying Lemma \ref{lem:transfer} with $\Psi=\Omega=H_\lambda$, we obtain
\begin{align}
\nu_2((D_r\circ H_\lambda)\otimes H_\lambda)
=
\nu_2(D_r\circ H_\lambda)\nu_2(H_\lambda).
\end{align}
Applying Lemma \ref{lem:transfer} once more, now to the pair $\Psi=H_\lambda$ and $\Omega=D_r\circ H_\lambda,$
and post-processing the second factor, we get
\begin{align}
\nu_2((D_r\circ H_\lambda)\otimes (D_r\circ H_\lambda))
=
\nu_2(D_r\circ H_\lambda)^2.
\end{align}
Since $D_r\circ H_\lambda=\Phi_{p,q}$, this proves
\begin{align}
\nu_2(\Phi_{p,q}^{\otimes 2})=\nu_2(\Phi_{p,q})^2
\qquad
\text{when } p>0>q.
\end{align} Now assume $p<0<q$. By Lemma \ref{lem:transpose-reduction}, $\Phi_{p,q}=\top\circ \Phi_{q,p}.$
Since $q>0>p$, the first part of the proof applies to $\Phi_{q,p}$, so
$\nu_2(\Phi_{q,p}^{\otimes 2})=\nu_2(\Phi_{q,p})^2.$
As the transposition preserves the Hilbert-Schmidt norm, we have
$\nu_2(\top\circ \Psi)=\nu_2(\Psi),$ and in the same way $\nu_2((\top\circ \Psi)^{\otimes 2})=\nu_2(\Psi^{\otimes 2})$ for every channel $\Psi$.
In particular, for $\Psi=\Phi_{q,p}$ we obtain
\begin{align}
\nu_2(\Phi_{p,q}^{\otimes 2})
=
\nu_2(\Phi_{q,p}^{\otimes 2})
=
\nu_2(\Phi_{q,p})^2
=
\nu_2(\Phi_{p,q})^2.
\end{align} We conclude that the identity
$\nu_2(\Phi_{p,q}^{\otimes 2})=\nu_2(\Phi_{p,q})^2$
holds for all Brauer channels $\Phi_{p,q}$ with $pq <0$.
\end{proof}

\subsection{Minimum output entropy}
\label{subsec:brauer-moe}

We say that the minimum output entropy of a quantum channel $\cN$ is \emph{strongly additive} if
\begin{align}
    S_{\min}(\cN\otimes\cM) = S_{\min}(\cN)+S_{\min}(\cM)
    \label{eq:moe-strong-additivity}
\end{align}
holds for every quantum channel $\cM$.
This is known for unital qubit channels \cite{king2002additivity}, depolarizing channels \cite{king2003maximal}, entanglement-breaking channels \cite{shor2002additivity} and Hadamard channels \cite{king2007properties}.
For the generalized Werner-Holevo channels $W_s$ from \Cref{subsec: depol-wh-reduction}, which are also known as transpose depolarizing channels, the minimum output entropy is known to be additive for two copies of the channel \cite{fannes2004additivity,datta2006additivity} (see also \cite{matsumoto2004entanglement,alicki2004note} for the Werner-Holevo channel).
In this subsection we prove strong additivity for a region of Brauer channels that are neither depolarizing nor entanglement-breaking.
As a consequence, the classical capacity of these channels is equal to their Holevo information.

Throughout this subsection let $d\geq 3$, and let $\Phi_{p,q}$ be a Brauer channel as in \eqref{eq:brauer-channel-pq} with $p,q\geq 0$.
Recall that $t=(1-p-q)/d$, and denote the sum of the two parameters by $s\coloneqq p+q$.
We use the following three properties of these channels.

First, the minimum output entropy of $\Phi_{p,q}$ depends on $p$ and $q$ only through their sum $s$.
By concavity of the entropy it suffices to consider pure input states.
Recall from \Cref{subsec:brauer-lp-norm} that the output of a pure input state has the eigenvalues $\lambda_\pm(u)$ from \eqref{eq:lambda-pm-u-renyi} and the eigenvalue $t$ with multiplicity $d-2$.
The sum $\lambda_+(u)+\lambda_-(u)$ does not depend on $u$, and hence the entropy of the output is smallest when the gap $\lambda_+(u)-\lambda_-(u)$ is largest.
For $p,q\geq 0$ this happens at $u=1$, where by \eqref{eq:spec} the output has the eigenvalue $s+t$ and the eigenvalue $t$ with multiplicity $d-1$.
The resulting formula for $S_{\min}(\Phi_{p,q})$ is stated in \Cref{sec:holevo-info-brauer}.

Second, a map of the form \eqref{eq:brauer-channel-pq} with $p,q\geq 0$ is completely positive if and only if $q\leq t$, since the eigenvalues of its Choi operator are $t+q+dp$, $t+q$ and $t-q$ by \eqref{eq:xyz-pq}.

Third, $\Phi_{p,q}$ is entanglement-breaking if and only if $p\leq t$.
Indeed, the entanglement-breaking Brauer channels are the channels $\Phi_{f,b}$ with $f\geq 0$ and $b\leq 1/d$ (see \Cref{subsec:antidegradability}).
For $p,q\geq 0$ we have $f\geq 0$ by \eqref{eq:pq-fb}, and the condition $b\leq 1/d$ is equivalent to $(d+1)p+q\leq 1$, that is, to $p\leq t$.

The idea of the proof of strong additivity is the following.
By the first property, all Brauer channels with $p,q\geq 0$ and the same value of $s$ have the same minimum output entropy.
One of these channels is the depolarizing channel $D_s$, whose minimum output entropy is strongly additive \cite{king2003maximal}.
If another one of them is entanglement-breaking, then its minimum output entropy is strongly additive as well \cite{shor2002additivity}, and concavity of the entropy extends strong additivity to every mixture of the two channels.
By the second and third property, an entanglement-breaking channel with a given value of $s$ exists if and only if $s\leq 2/(d+2)$.
In this case the mixtures of $D_s$ with such a channel include every Brauer channel with $p,q\geq 0$ and this value of $s$ that is not entanglement-breaking.

We first state the concavity argument for general channels.
See \cite{fukuda2005extending} for a related result, in which additivity is extended from a channel to its compositions with other channels.

\begin{lemma}\label{lem:moe-mixture}
Let $\cN_1,\dots,\cN_k$ be quantum channels with $d$-dimensional input and output systems, and let $\cN=\sum_{i=1}^k\mu_i\cN_i$ be a convex combination of these channels such that
\begin{align}
    S_{\min}(\cN) = \sum\nolimits_{i=1}^k\mu_i\,S_{\min}(\cN_i).
    \label{eq:moe-mixture-assumption}
\end{align}
If the minimum output entropy of each $\cN_i$ is strongly additive, then the minimum output entropy of $\cN$ is strongly additive.
\end{lemma}

\begin{proof}
Let $\cM$ be a quantum channel and let $\rho$ be an input state of $\cN\otimes\cM$.
Concavity of the entropy, strong additivity for each $\cN_i$, and the assumption \eqref{eq:moe-mixture-assumption} give
\begin{align}
    S\big((\cN\otimes\cM)(\rho)\big)
    &\geq \sum\nolimits_{i=1}^k\mu_i\,S\big((\cN_i\otimes\cM)(\rho)\big)\notag\\
    &\geq \sum\nolimits_{i=1}^k\mu_i\,S_{\min}(\cN_i)+S_{\min}(\cM)\notag\\
    &= S_{\min}(\cN)+S_{\min}(\cM).
\end{align}
Hence $S_{\min}(\cN\otimes\cM)\geq S_{\min}(\cN)+S_{\min}(\cM)$, and the reverse inequality holds for every pair of channels by choosing a product input state.
\end{proof}

By concavity of the entropy, the left-hand side of \eqref{eq:moe-mixture-assumption} is at least as large as the right-hand side for every convex combination of channels.
The assumption \eqref{eq:moe-mixture-assumption} is satisfied in particular if all channels $\cN_i$ have the same minimum output entropy as $\cN$, and this is how we use \Cref{lem:moe-mixture} in the proof of the following theorem.

\begin{theorem}\label{thm:brauer-moe-strong}
Let $d\geq 3$ and let $\Phi_{p,q}$ be a Brauer channel with $p,q\geq 0$ and
\begin{align}
    p+q\leq \frac{2}{d+2}.
    \label{eq:brauer-moe-region}
\end{align}
Then the minimum output entropy of $\Phi_{p,q}$ is strongly additive.
In particular, $S_{\min}(\Phi_{p,q}^{\otimes n})=n\,S_{\min}(\Phi_{p,q})$ for all $n\in\bN$.
\end{theorem}

\begin{proof}
If $\Phi_{p,q}$ is entanglement-breaking, then strong additivity was proved in \cite{shor2002additivity}.
We therefore assume that $\Phi_{p,q}$ is not entanglement-breaking, so that $p>t$.
Since $\Phi_{p,q}$ is completely positive, we also have $q\leq t$ and hence $p>q$.

Consider the Brauer channel $\Phi_{p=s/2,q=s/2}$, in which the identity and the transposition have equal weights.
The assumption \eqref{eq:brauer-moe-region} is equivalent to $s/2\leq t$, and thus $\Phi_{p=s/2,q=s/2}$ is completely positive and entanglement-breaking.
Comparing the coefficients of $\id$, $\top$ and $\Delta$, we find
\begin{align}
    \Phi_{p,q} = \frac{p-q}{s}\,D_s+\frac{2q}{s}\,\Phi_{p=s/2,q=s/2},
    \label{eq:brauer-depolarizing-eb-mixture}
\end{align}
which is a convex combination because $p>q\geq 0$.

The three channels in \eqref{eq:brauer-depolarizing-eb-mixture} have the same value of $s$ and therefore the same minimum output entropy, so that the assumption \eqref{eq:moe-mixture-assumption} of \Cref{lem:moe-mixture} is satisfied.
The minimum output entropy is strongly additive for the depolarizing channel $D_s$ \cite{king2003maximal} and for the entanglement-breaking channel $\Phi_{p=s/2,q=s/2}$ \cite{shor2002additivity}.
Hence it is strongly additive for $\Phi_{p,q}$ by \Cref{lem:moe-mixture}.
The statement about $\Phi_{p,q}^{\otimes n}$ follows by induction on $n$ with $\cM=\Phi_{p,q}^{\otimes(n-1)}$ in \eqref{eq:moe-strong-additivity}.
\end{proof}

For $q=0$ the assumption \eqref{eq:brauer-moe-region} is not needed, since the minimum output entropy of the depolarizing channel $D_{p}$ is strongly additive for all $p$ \cite{king2003maximal}.
\Cref{thm:brauer-moe-strong} determines the classical capacity of the Brauer channels in the region \eqref{eq:brauer-moe-region}, for which the Holevo information is given explicitly in \eqref{eq:final-C1-general}.

\begin{corollary}\label{cor:brauer-ccap-additive}
Let $\Phi_{p,q}$ be a Brauer channel as in \Cref{thm:brauer-moe-strong}. Then $C(\Phi_{p,q}) = \chi(\Phi_{p,q})$.
\end{corollary}

\begin{proof}
For every $n\in\bN$ the channel $\Phi_{p,q}^{\otimes n}$ is unital and covariant with respect to the representation $(O_1,\dots,O_n)\mapsto O_1\otimes\dots\otimes O_n$ of the $n$-fold direct product of $O(d)$, which is irreducible.
Hence the relation between the Holevo information and the minimum output entropy from \Cref{sec:classical-capacity} also holds for $\Phi_{p,q}^{\otimes n}$.
Together with \Cref{thm:brauer-moe-strong} we obtain
\begin{align}
    \chi(\Phi_{p,q}^{\otimes n}) = n\log d-S_{\min}(\Phi_{p,q}^{\otimes n}) = n\left(\log d-S_{\min}(\Phi_{p,q})\right) = n\,\chi(\Phi_{p,q}),
\end{align}
and the claim follows from \eqref{eq:classical-capacity}.
\end{proof}

\begin{figure}[t]
    \centering
    \includegraphics[width=0.70\linewidth,height=0.65\textheight,keepaspectratio]{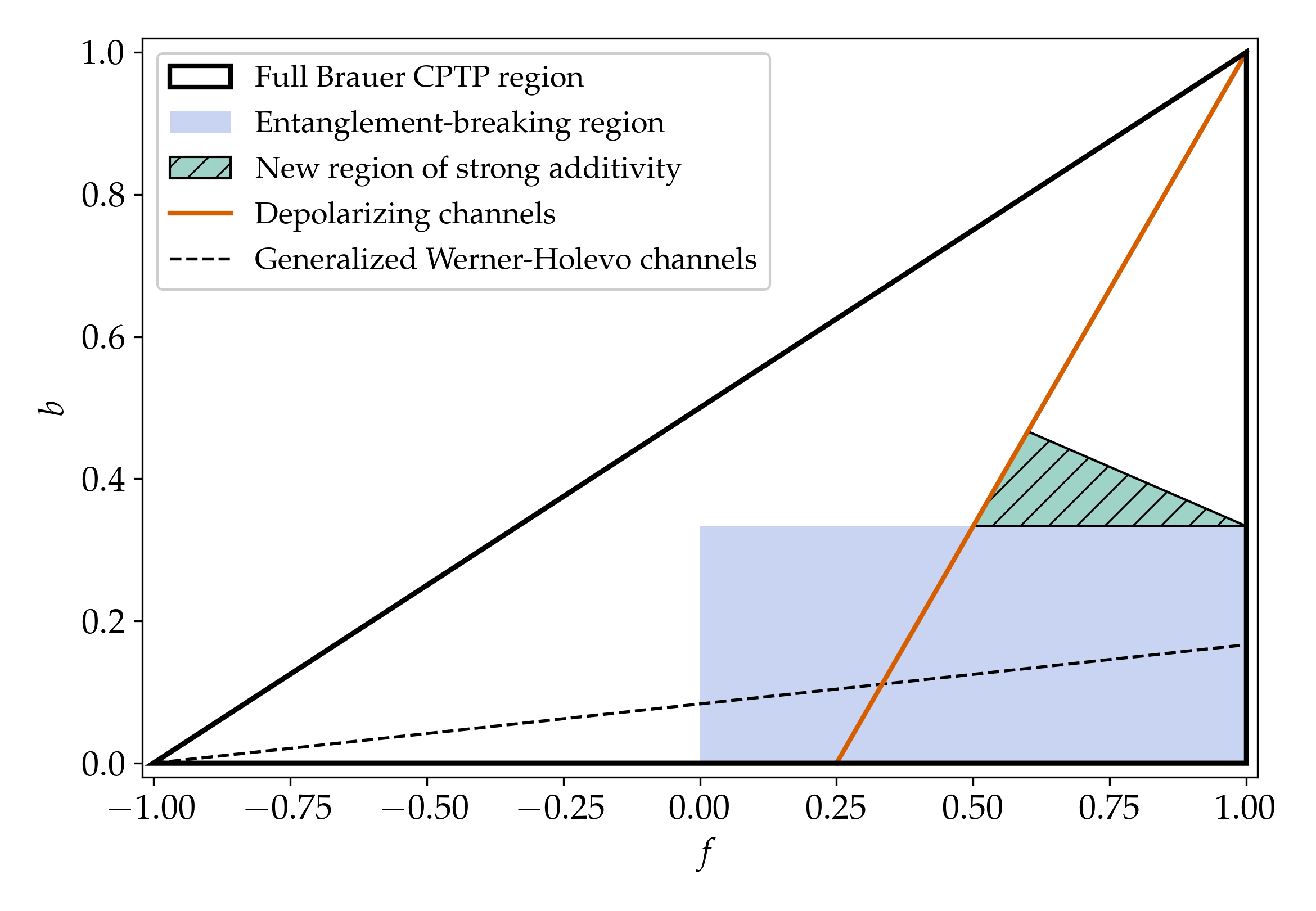}
    \caption{Regions of strong additivity of the minimum output entropy for qutrit Brauer channels in $(f,b)$ coordinates.
    In the entanglement-breaking region strong additivity holds by \cite{shor2002additivity}, and on the line of depolarizing channels by \cite{king2003maximal}.
    The hatched triangle with vertices $(1/2,1/3)$, $(1,1/3)$ and $(3/5,7/15)$ consists of the channels with $p,q\geq 0$ and $p+q\leq 2/5$ that are not entanglement-breaking, for which strong additivity holds by \Cref{thm:brauer-moe-strong}.
    In all of these regions the classical capacity is equal to the Holevo information.}
    \label{fig:brauer-moe-regions}
\end{figure}

In the $(f,b)$-parametrization, the Brauer channels in \Cref{thm:brauer-moe-strong} that are not entanglement-breaking form the triangle with vertices
\begin{align}
    \left(\frac{2}{d+1},\frac{1}{d}\right), \qquad \left(1,\frac{1}{d}\right), \qquad \left(\frac{3}{d+2},\frac{2d+1}{d(d+2)}\right).
\end{align}
The first and the third vertex are depolarizing channels, and the second vertex is the channel $\Phi_{p=s/2,q=s/2}$ with $s=2/(d+2)$.
This triangle is shown in \Cref{fig:brauer-moe-regions} for $d=3$, together with the entanglement-breaking region and the depolarizing and generalized Werner-Holevo channels.

\section{Upper bounds on classical capacity}\label{sec:classical-cap-ub}

In this section we bound the classical capacity of Brauer channels using the Holevo information as well as various known upper bounds from the literature.
Both lower and upper bounds can be computed analytically using the covariance properties of Brauer channels.
The resulting bounds are compared numerically in \Cref{fig:ccap-bounds-difference} at the end of this section.
For the entanglement-breaking Brauer channels and the channels in \Cref{thm:brauer-moe-strong} the classical capacity is equal to the Holevo information (see \Cref{cor:brauer-ccap-additive}), so that the gap in \Cref{fig:ccap-bounds-difference} vanishes for these channels.
In \Cref{fig:ccap-comparison} we indicate which upper bound performs best for the remaining Brauer channels.

\subsection{Holevo information}\label{sec:holevo-info-brauer}

In \cite{roofehkarimipour-wh}, the authors calculate the Holevo information for $\Phi^{u,v}$ defined in \eqref{eq:roofehkarimipour-WH}.
With $u_d=u/(d-1)$ and $v_d=v/(d+1)$,
\begin{itemize}
    \item If $u_d > v_d$:
    \begin{equation}
        \chi(\Phi^{u,v}) = \log d + \mu_1 \log \mu_1 + \mu_2 \log \mu_2 + (d-2) \mu_3 \log \mu_3,
\end{equation} where $\mu_1 = 2v_d, \mu_2 = 1-(d-2)u_d - dv_d$ and $\mu_3 = u_d + v_d.$
\item If $u_d \leq v_d$:
\begin{equation}
\chi(\Phi^{u,v}) = \log d + \lambda_1 \log \lambda_1 + (d-1) \lambda_2 \log \lambda_2,
\end{equation} where $\lambda_1 = 1-(d-1)(u_d + v_d), \lambda_2 = u_d + v_d.$
\end{itemize}
The Holevo information of a Brauer channel is related to the minimum output entropy via \cite{holevo2019quantum,leditzky2018approaches} (see also \Cref{sec:classical-capacity})
\begin{equation}\label{eq:chi1-logd-Smin}
\chi(\Phi)=\log d - S_{\min}(\Phi).
\end{equation}
For completeness we include the short proof.
For any ensemble $\{p_i,\rho_i\}$, the average output state has entropy at most $\log d$ and every output state has entropy at least $S_{\min}(\Phi)$, so that $\chi(\Phi)\leq\log d-S_{\min}(\Phi)$.
Conversely, let $\rho$ be a state with $S(\Phi(\rho))=S_{\min}(\Phi)$, and consider the finite group of signed permutation matrices, which is a subgroup of $O(d)$.
Averaging $O\rho O^T$ uniformly over this group removes the off-diagonal entries of $\rho$ through the sign changes and makes the diagonal uniform through the permutations, so that the average input state is $\one/d$.
Since $\Phi$ is unital, the average output state is $\one/d$.
By covariance, $S(\Phi(O\rho O^T))=S(O\Phi(\rho)O^T)=S_{\min}(\Phi)$ for every such $O$, so that this ensemble achieves $\log d-S_{\min}(\Phi)$.

We now derive an explicit formula for $\chi(\Phi)$.
Recall the spectrum \eqref{eq:spec} of the output of a Brauer channel $\Phi_{p,q}$ at a pure state from \Cref{subsec:brauer-lp-norm}: when $pq\geq 0$ the eigenvalues are $\lambda_1= t+p+q$ and $\lambda_2= t$ with multiplicity $d-1$, and when $pq< 0$, the eigenvalues are
$\mu_1= t+q$, $\mu_2= t+p$, and $\mu_3= t$ with multiplicity $d-2$.
Thus, with $S(\sigma)=-\tr(\sigma\log\sigma)$,
\begin{align}
S_{\min}(\Phi)=
\begin{cases}
-\lambda_1\log\lambda_1-(d-1)\lambda_2\log\lambda_2, & pq\ge 0,\\[1ex]
-\mu_1\log\mu_1-\mu_2\log\mu_2-(d-2)\mu_3\log\mu_3, & pq<0,
\end{cases}
\end{align}
and by \eqref{eq:chi1-logd-Smin},
\begin{equation}\label{eq:final-C1-general}
\chi(\Phi)=
\begin{cases}
\displaystyle
\log d+\lambda_1\log\lambda_1+(d-1)\lambda_2\log\lambda_2, & pq\ge 0,\\[2ex]
\displaystyle
\log d+\mu_1\log\mu_1+\mu_2\log\mu_2+(d-2)\mu_3\log\mu_3, & pq<0.
\end{cases}
\end{equation} In the $(u_d,v_d)$ parametrization (so $t=u_d+v_d$ and $q=v_d-u_d$),
\begin{align}
\lambda_1=1-(d-1)(u_d+v_d),\qquad \lambda_2=u_d+v_d,
\end{align}
and
\begin{align}
\mu_1=t+q=2v_d,\qquad
\mu_2=t+p=1-(d-2)u_d-dv_d,\qquad
\mu_3=t=u_d+v_d.
\end{align}
The case distinction in \eqref{eq:final-C1-general} is determined by
\begin{align}
    pq=(1-u-v)(v_d-u_d).
\end{align}
On the Roofeh-Karimipour subregion $1-u-v\ge0$, this reduces to
$v_d\ge u_d$ for the first case and $v_d<u_d$ for the second case.
Outside of this subregion, however, the sign of $1-u-v$ has to be taken into account as well.

\subsection{SDP-based upper bounds}
\label{sec:C_beta-SDP}

The authors in \cite{roofehkarimipour-wh} bounded the classical capacity of the subfamily $\Phi^{u,v}$ of Brauer channels using the following bound from \cite{wang2017semidefinite},
\begin{align}
    C(\cN) \leq \log\bigl(d_B \|J(\mathcal{N})^{T_B}\|_{\infty}\bigr),
    \label{eq:wang-C-transposition-bound}
\end{align}
and explicitly computing $\|J(\mathcal{N})^{T_B}\|_{\infty}$ using the special structure of the Choi operator of a Brauer channel.
In fact, the main result of \cite{wang2017semidefinite} is an even stronger upper bound on the classical capacity based on semidefinite programming: 
\begin{align}
C(\mathcal N)
\le C_{\beta}(\mathcal N) 
\le \log\bigl(d_B \|J(\mathcal{N})^{T_B}\|_{\infty}\bigr),
\end{align}
where $C_\beta(\cN)=\log\beta(\cN)$ with
\begin{align} 
\beta(\mathcal N) = \min \left\lbrace \tr S_B :  -R_{AB} \le J(\mathcal{N})^{T_B} \le R_{AB}\:\text{and}\: -\mathbbm{1}_A \otimes S_B \le R_{AB}^{T_B} \le \mathbbm{1}_A \otimes S_B \right\rbrace.
\label{eq:classical_sdp}
\end{align}

In Appendix \ref{sec:C_beta-LP} we show how the $O(d)$-covariance of Brauer channels can be used to reduce the SDP \eqref{eq:classical_sdp} to a linear program in 4 variables, which can be efficiently computed for arbitrary local dimension $d$.
However, we show in \Cref{prop:beta-vs-fg} that for Brauer channels even the stronger SDP bound $C_\beta$ is never better than a bound for unital channels derived by \textcite{fukuda-gour}, which we discuss in the next section.

\subsection{Fukuda-Gour bound for unital channels}

Theorem 1 in \cite{fukuda-gour} derives the following upper bound on the classical capacity of a unital channel $\cN$ acting on a $d$-dimensional system:
\begin{align}
    C(\cN) \leq \log d + \log\gamma(\cN),
\end{align}
where $\gamma(\cN)$ is the quantity defined in \eqref{eq:gamma-quantity}.

For a Brauer channel $\Phi_{p,q}$, the decomposition in \Cref{sec:2-moe-previous-work} gives
\begin{align}
\|A_{\Phi_{p,q}}\|_\infty = \max\{(p + q)^2, (p-q)^2\}\leq 1.
\end{align}
To see that the inequality holds throughout the CPTP region, we note that complete positivity and unitality of $\Phi$ imply the Schwarz inequality $\Phi(X)^2\le\Phi(X^2)$ for every Hermitian $X$, and taking the trace and using trace preservation we obtain
\begin{align}
\|\Phi(X)\|_2^2\le\tr\Phi(X^2)=\|X\|_2^2.
\end{align}
Hence the restriction of $\Phi$ to $H_{d,0}$ is a contraction, which gives the inequality above.
Substituting the corresponding value of $\gamma(\Phi_{p,q})$ yields
\begin{align}
   C(\Phi_{p,q}) &\leq \log d + \log \gamma(\Phi_{p,q}) = \log(1+ (d-1) \max\{(p + q)^2, (p-q)^2\}).
    \label{eq: fukuda-gour-ccap-ub}
\end{align}
This bound is used in \Cref{fig:ccap-bounds-difference,fig:ccap-comparison}.

We now compare \eqref{eq: fukuda-gour-ccap-ub} with the SDP-based bound $C_\beta$ from the previous subsection.
The following proposition shows that for Brauer channels $C_\beta$ is never smaller than the Fukuda-Gour bound, and the comparison passes through the maximum output operator norm $\nu_\infty$.

\begin{proposition}\label{prop:beta-vs-fg}
For every Brauer channel $\Phi_{p,q}$ on $\C^d$ with $d\geq2$,
\begin{align}\label{eq:beta-nu-gamma}
  \beta(\Phi_{p,q})\ \geq\ d\,\nu_\infty(\Phi_{p,q})\ \geq\ d\,\gamma(\Phi_{p,q}).
\end{align}
In particular, $C_\beta(\Phi_{p,q})\geq\log d+\log\gamma(\Phi_{p,q})$, so that the SDP-based bound is never better than the Fukuda-Gour bound \eqref{eq: fukuda-gour-ccap-ub}.
\end{proposition}

\begin{proof}
We write $\Phi=\Phi_{p,q}$ and $J=J(\Phi)$, and we recall that $t=(1-p-q)/d$.
For the first inequality in \eqref{eq:beta-nu-gamma}, \Cref{prop:beta-twirl} provides an optimal solution of \eqref{eq:classical_sdp} of the form $(R,s\one)$ with $R\in\cB_d\coloneqq\spn\{\one,F,\psi^+\}$ and $s\in\bR$, with optimal value $\beta(\Phi)= \tr (s \one) = ds$.
Let $Y$ be a state on $\C^d\otimes\C^d$ with $Y^{T_B}\geq0$.
Pairing the constraint $\one\otimes s\one-R^{T_B}\geq0$ with $Y\geq0$ and the constraint $R-J^{T_B}\geq0$ with $Y^{T_B}\geq0$, we obtain
\begin{align}\label{eq:ppt-witness}
  s=\tr[(\one\otimes s\one)Y]\ \geq\ \tr[R^{T_B}Y]=\tr[R\,Y^{T_B}]\ \geq\ \tr[J^{T_B}Y^{T_B}]=\tr[JY].
\end{align}
This is an instance of weak duality for \eqref{eq:classical_sdp}, with the positive partial transpose state $Y$ playing the role of a dual feasible point.
We now take $Y=|\psi^*\rangle\langle\psi^*|\otimes|\varphi\rangle\langle\varphi|$ for unit vectors $\psi,\varphi\in\C^d$, which is a product state and hence satisfies $Y^{T_B}\geq0$.
Since $\tr[J(A^{T}\otimes B)]=\tr[\Phi(A)B]$ for all operators $A,B$ on $\C^d$, and since $(|\psi\rangle\langle\psi|)^{T}=|\psi^*\rangle\langle\psi^*|$, we have $\tr[JY]=\langle\varphi|\Phi(\psi)|\varphi\rangle$.
Maximizing \eqref{eq:ppt-witness} over $\varphi$ and $\psi$ then gives $s\geq\max_\psi\|\Phi(\psi)\|_\infty=\nu_\infty(\Phi)$, where the last equality holds because the maximum in the definition of $\nu_\infty$ is attained on a pure state by convexity of the norm.

For the second inequality we first evaluate $\nu_\infty(\Phi)$.
By \eqref{eq:lambda-pm-u-renyi}, the largest eigenvalue of $\Phi(\psi)$ for a pure input with $u=|\langle\psi|\psi^*\rangle|$ is $\max\{\lambda_+(u),t\}$, and $\lambda_+(u)$ is monotone in $u^2$, so that it is maximized at $u=1$ if $pq\geq0$ and at $u=0$ if $pq<0$.
The corresponding values are $\lambda_+(1)=t+\max\{0,p+q\}$ and $\lambda_+(0)=t+\max\{p,q\}$, and in both cases we find
\begin{align}\label{eq:d-nu-infty}
  d\,\nu_\infty(\Phi)=1-p-q+d\max\{0,p,q,p+q\}.
\end{align}
On the other hand, $d\,\gamma(\Phi)=1+(d-1)\max\{(p+q)^2,(p-q)^2\}$ by \eqref{eq: fukuda-gour-ccap-ub}.
We compare the two quantities in three cases, using the CPTP conditions \eqref{eq:cptp-in-pq}.

If $pq\geq0$, then $d\,\gamma(\Phi)=1+(d-1)(p+q)^2$.
For a real unit vector $\psi$ we have $\Phi(\psi)=t\one+(p+q)|\psi\rangle\langle\psi|$, and hence
\begin{align}
  \tr\Phi(\psi)^2=dt^2+2t(p+q)+(p+q)^2=\frac1d+\Bigl(1-\frac1d\Bigr)(p+q)^2=\gamma(\Phi).
\end{align}
Since every state $\rho$ satisfies $\tr\rho^2\leq\|\rho\|_\infty$, it follows that $\gamma(\Phi)=\tr\Phi(\psi)^2\leq\|\Phi(\psi)\|_\infty\leq\nu_\infty(\Phi)$.

If $p>0>q$, we set $x=p$ and $y=-q$, so that $d\,\nu_\infty(\Phi)=1+(d-1)x+y$ and $d\,\gamma(\Phi)=1+(d-1)(x+y)^2$.
The CPTP condition $t\geq|q|$ reads $x+(d-1)y\leq1$, which gives both $(d-1)y\leq1-x$ and $x+y\leq1$.
Therefore
\begin{align}
  (d-1)(x+y)^2&\leq(x+y)\bigl[(d-1)x+1-x\bigr]\notag\\
  &=(x+y)+(d-2)x(x+y)\notag\\
  &\leq(x+y)+(d-2)x=(d-1)x+y.
\end{align}

If $q>0>p$, we set $x=-p$ and $y=q$, so that $d\,\nu_\infty(\Phi)=1+x+(d-1)y$ and $d\,\gamma(\Phi)=1+(d-1)(x+y)^2$.
The conditions $t\geq|q|$ and $t+q+dp\geq0$ read $(d+1)y-x\leq1$ and $(d^2-1)x-(d-1)y\leq1$, respectively.
Adding $\tfrac1d$ times the first inequality to $\tfrac{1}{d(d-1)}$ times the second gives $x+y\leq\tfrac{1}{d-1}$, and hence $(d-1)(x+y)^2\leq x+y\leq x+(d-1)y$.
Adding $1$ to both sides gives $\gamma(\Phi)\leq\nu_\infty(\Phi)$ in this final case, establishing \eqref{eq:beta-nu-gamma}, and taking logarithms gives $C_\beta(\Phi_{p,q})\geq\log d+\log\gamma(\Phi_{p,q})$.
\end{proof}

\subsection{Approximate entanglement-breaking bound}\label{subsec:ccap-approx-eb}
In this subsection, we use orthogonal covariance to simplify an upper bound on the classical capacity using approximately entanglement-breaking channels from \cite{leditzky2018approaches}.

For a Brauer channel $\Phi_{f,b}$, let $\rho_{f,b}\coloneqq J(\Phi_{f,b})/d$ denote the normalized Choi state. Let $\mathrm{EB}=\lbrace \cN\colon A\to B \mid J(\cN)\text{ is separable}\rbrace$ denote the set of entanglement-breaking quantum channels, and define
\begin{align}
\varepsilon_{\mathrm{EB}}(\Phi_{f,b})
\coloneqq
\inf_{\Psi \in \mathrm{EB}}
\frac{1}{2}\|\Phi_{f,b}-\Psi\|_{\diamond},
\end{align}
where $\|\Theta\|_{\diamond}\coloneqq\max_{\rho_{RA}}\|(\id_R\otimes\Theta)(\rho_{RA})\|_1$ denotes the diamond norm of a Hermiticity-preserving linear map $\Theta\colon\cL(\cH_A)\to\cL(\cH_B)$, the maximum is over all states $\rho_{RA}$, and $R\cong A$ is a reference system.
Define the parameters $f^{\mathrm{EB}} \coloneqq  \max\{f, 0\}, b^{\mathrm{EB}} \coloneqq  \min\{b, 1/d\},$
and set $\Phi^{\mathrm{EB}}_{f,b} \coloneqq  \Phi_{f^{\mathrm{EB}}, b^{\mathrm{EB}}}$.

\begin{proposition}\label{prop:approx-eb}
Let $\Phi_{f,b}$ be a Brauer channel. Then,
\begin{align}
\varepsilon_{\mathrm{EB}}(\Phi_{f,b})
= \tfrac{1}{2}\|\Phi_{f,b} - \Phi^{\mathrm{EB}}_{f,b}\|_\diamond
= \frac{(-f)_+}{2} + \left(b - \frac{1}{d}\right)_+,
\end{align}
where $(x)_+ = \max\{x, 0\}$. Consequently,
\begin{align}
C(\Phi_{f,b})
\leq
\chi\left(\Phi_{f,b}^{\mathrm{EB}}\right)
+
2\varepsilon_{\mathrm{EB}}(\Phi_{f,b})\log d
+
g\left(\varepsilon_{\mathrm{EB}}(\Phi_{f,b})\right),
\end{align}
with $g(\eps) \coloneqq  (1 + \eps) \log(1 + \eps) - \eps \log \eps$.
\end{proposition}

\begin{proof}
    Let $\Psi$ be any entanglement-breaking channel. For each $O \in O(d)$, the conjugated channel $\rho \mapsto O\Psi(O^\top \rho O) O^\top$ is again entanglement-breaking, because pre- and post-composition with channels preserves the entanglement-breaking property. The set of entanglement-breaking channels is convex and closed. Therefore the twirled channel
\begin{align}
\widetilde{\Psi} \coloneqq  \int_{O(d)} O\Psi(O^\top(\cdot)O)O^\top dO
\end{align}
is an entanglement-breaking Brauer channel. Since $\Phi_{f,b}$ is $O(d)$-covariant, we have $\Phi_{f,b} - \widetilde{\Psi} = \int_{O(d)} O(\Phi_{f,b} - \Psi)(O^\top(\cdot)O)O^\top dO$. Convexity and unitary invariance of the diamond norm give $\|\Phi_{f,b} - \widetilde{\Psi}\|_\diamond \le \|\Phi_{f,b} - \Psi\|_\diamond$. So the infimum defining $\varepsilon_{\mathrm{EB}}$ may be restricted to entanglement-breaking Brauer channels.

Now let $\Phi_{f',b'}$ be a second Brauer channel, and consider the difference $\Delta = \Phi_{f,b} - \Phi_{f',b'}$.
Since $\Delta$ is again $O(d)$-covariant and the defining representation of $O(d)$ on $\mathbb{C}^d$ is irreducible, it follows from \cite[Proposition II.4]{leditzky2018approaches} that the diamond norm of $\Delta$ is achieved at a purification of the unique invariant state $\one/d$.
As every purification of $\one/d$ is maximally entangled, we therefore have
\begin{align}
\frac{1}{2}\|\Phi_{f,b} - \Phi_{f',b'}\|_\diamond
= \frac{1}{2}\|\rho_{f,b} - \rho_{f',b'}\|_1.
\end{align}
We write $\delta f \coloneqq  f - f'$ and $\delta b \coloneqq  b - b'$.
By the decomposition from \Cref{sec:cptp-brauer}, we have
\begin{align}
\rho_{f,b} = b\Pi_\varnothing + \frac{1 + f - 2b}{(d-1)(d+2)}\Pi_+ + \frac{1-f}{d(d-1)}\Pi_-,
\end{align}
and hence the difference $\rho_{f,b} - \rho_{f',b'}$ is supported on the same three mutually orthogonal projectors:
\begin{align}
\rho_{f,b} - \rho_{f',b'} = \delta b\Pi_\varnothing + \frac{\delta f - 2\delta b}{(d-1)(d+2)}\Pi_+ + \frac{-\delta f}{d(d-1)}\Pi_-.
\end{align}
Since $\rank \Pi_\varnothing = 1$, $\rank \Pi_+ = \tfrac{(d-1)(d+2)}{2}$, and $\rank \Pi_- = \tfrac{d(d-1)}{2}$, the trace norm is given by
\begin{equation}\label{eq:trace-norm-brauer}
\|\rho_{f,b} - \rho_{f',b'}\|_1
= |\delta b| + \tfrac{1}{2}|\delta f - 2\delta b| + \tfrac{1}{2}|\delta f|.
\end{equation}
Applying the identity $|x| + |y| + |x - y| = 2\max\{|x|,|y|,|x-y|\}$, which is valid for all real numbers $x, y$, with $x = \delta f$ and $y = 2\delta b$, we obtain
\begin{equation}\label{eq:trace-norm-max}
\|\rho_{f,b} - \rho_{f',b'}\|_1
= \max\bigl\{|\delta f|,\; 2|\delta b|,\; |\delta f - 2\delta b|\bigr\}.
\end{equation}

By the first part of the proof, it now remains to minimize $\|\rho_{f,b} - \rho_{f',b'}\|_1$ over $f' \in [0,1]$ and $b' \in [0, 1/d]$, which is the region of entanglement-breaking Brauer channels \cite{keyl2002fundamentals}.
For this minimization we distinguish the following four cases.

\begin{enumerate}
    \item If $f \ge 0$ and $b \le 1/d$, the point $(f,b)$ already lies in the EB region, and the minimum is therefore $0$.
    \item If $f < 0$ and $b \le 1/d$, we choose $f' = 0$ and $b' = b$, so that $\delta f = f$ and $\delta b = 0$ and hence $\|\rho - \rho'\|_1 = |f| = -f$. Every feasible $f' \ge 0$ gives $|\delta f| = f' - f \ge -f$ so no smaller value is possible.
    \item If $f \ge 0$ and $b > 1/d$, we choose $f' = f$ and $b' = 1/d$, so that $\delta f = 0$ and $\delta b = b - 1/d$ and hence $\|\rho - \rho'\|_1 = 2(b - 1/d)$. Again no smaller value is possible, since every feasible $b' \le 1/d$ gives $2|\delta b| \ge 2(b - 1/d)$.
    \item   If $f < 0$ and $b > 1/d$, choose $f' = 0$ and $b' = 1/d$. Then $\delta f = f < 0$ and $\delta b = b - 1/d > 0$, so $\delta f - 2\delta b < 0$ and
\begin{align}
\|\rho - \rho'\|_1 = \max\{-f,\; 2(b - 1/d),\; -f + 2(b - 1/d)\} = -f + 2(b - 1/d).
\end{align}
For any feasible $(f', b')$ we have $\delta f - 2\delta b = (f - f') - 2(b - b') \le f - 2(b - 1/d) < 0$, so $|\delta f - 2\delta b| = (f' - f) + 2(b - b') \ge -f + 2(b - 1/d)$. Hence no smaller value is possible.
\end{enumerate}

In each case the minimizer is $(f^{\mathrm{EB}}, b^{\mathrm{EB}})$, and dividing by $2$ gives $\varepsilon_{\mathrm{EB}}(\Phi_{f,b}) = (-f)_+/2 + (b - 1/d)_+$, which proves the claim.
\end{proof}

Substituting the Holevo information formula from \Cref{sec:holevo-info-brauer} gives an explicit
upper bound on $C(\Phi_{f,b})$ in terms of $f$ and $b$, which we use in \Cref{fig:ccap-bounds-difference,fig:ccap-comparison}.

\subsection{Approximate covariance}
In this subsection, we simplify another bound  from \cite{leditzky2018approaches} on the classical capacity using approximately covariant channels. Recall that $g(\eps) \coloneqq  (1 + \eps) \log(1 + \eps) - \eps \log \eps$.

For a Brauer channel $\Phi_{f,b}$, let $\Phi^{U}_{f,b}$ denote its twirl with respect to the unitary group, and define
\begin{align}
\varepsilon_{\mathrm{cov}}(\Phi_{f,b})
\coloneqq
\frac{1}{2}\|\Phi_{f,b}-\Phi^{U}_{f,b}\|_{\diamond}.
\end{align}
Set
\begin{align}
f^{\mathrm{dep}}(b) \coloneqq  \frac{db+1}{d+1},
\end{align}
and let $\Phi^{\mathrm{dep}}_{b} \coloneqq  \Phi_{f^{\mathrm{dep}}(b),b}$.

\begin{proposition}\label{prop:approx-cov}
Let $\Phi_{f,b}$ be a Brauer channel. Then $\Phi^{U}_{f,b} = \Phi^{\mathrm{dep}}_{b}.$
Consequently,
\begin{align}
\varepsilon_{\mathrm{cov}}(\Phi_{f,b})
= \tfrac{1}{2}\|\Phi_{f,b} - \Phi^{\mathrm{dep}}_{b}\|_\diamond
= \frac{1}{2}\left|f - \frac{db+1}{d+1}\right|.
\end{align}
In particular,
\begin{align}
C(\Phi_{f,b})
\leq
\chi\left(\Phi^{\mathrm{dep}}_{b}\right)
+
2\varepsilon_{\mathrm{cov}}(\Phi_{f,b})\log d
+
g\left(\varepsilon_{\mathrm{cov}}(\Phi_{f,b})\right).
\end{align}
\end{proposition}

\begin{proof}
The Haar unitary twirl of any channel is $U(d)$-covariant and is thus a depolarizing channel. It remains to identify which depolarizing channel occurs. The Choi operator of the twirled channel is
\begin{align}
J(\Phi_{f,b}^{U})
=
\int_{U(d)}
(U\otimes \overline{U})J(\Phi_{f,b})(U\otimes \overline{U})^{\dagger} dU,
\end{align}
and $(U\otimes \overline{U})|\psi^{+}\rangle=|\psi^{+}\rangle$ for every $U\in U(d)$, so that
\begin{align}
\langle \psi^{+}|J(\Phi_{f,b}^{U})|\psi^{+}\rangle
=
\langle \psi^{+}|J(\Phi_{f,b})|\psi^{+}\rangle.
\end{align}
Hence the unitary twirl preserves the parameter $b$ in \eqref{eq:invariant-scalars}. By \Cref{subsec: depol-wh-reduction}, depolarizing channels satisfy $(d+1)f=db+1$, that is, $f=f^{\mathrm{dep}}(b)$. Therefore $\Phi^{U}_{f,b}=\Phi^{\mathrm{dep}}_{b}$.
Now let $\Delta=\Phi_{f,b}-\Phi^{\mathrm{dep}}_{b}$, which is $O(d)$-covariant since both channels individually are.
By \cite[Proposition II.4]{leditzky2018approaches}, the diamond norm of $\Delta$ is achieved at a purification of the unique invariant input state $\one/d$. Any such purification is maximally entangled, and so we obtain similarly as in \Cref{subsec:ccap-approx-eb} that
\begin{align}
\tfrac{1}{2}\|\Phi_{f,b} - \Phi^{\mathrm{dep}}_{b}\|_\diamond
= \tfrac{1}{2}\|\rho_{f,b} - \rho_{f^{\mathrm{dep}}(b),b}\|_1.
\end{align}

Set $\delta f\coloneqq f-f^{\mathrm{dep}}(b)$ and $\delta b\coloneqq b-b=0$. Using \eqref{eq:trace-norm-brauer},
\begin{align}
\|\rho_{f,b} - \rho_{f^{\mathrm{dep}}(b),b}\|_1
= |\delta b| + \tfrac{1}{2}|\delta f - 2\delta b| + \tfrac{1}{2}|\delta f|
= |\delta f|.
\end{align}
Hence
\begin{align}
\varepsilon_{\mathrm{cov}}(\Phi_{f,b})
=
\frac{1}{2}\left|f-\frac{db+1}{d+1}\right|.
\end{align}

The final inequality is the approximate covariance upper bound applied to the covariant approximator $\Phi^{\mathrm{dep}}_{b}$.
Here, we use the strong additivity of the Holevo information of a depolarizing channel \cite{king2003maximal}, which implies that $C(\Phi^{\mathrm{dep}}_{b})=\chi(\Phi^{\mathrm{dep}}_{b})$.
\end{proof}

The Holevo information of a $d$-dimensional depolarizing channel $D_r = r\id_d + (1-r) \Delta_d$, and thus also its classical capacity $C(D_r)$ \cite{king2003maximal}, has the explicit formula
\begin{align}
    \chi(D_r) = C(D_r) = \log(d) + \left(r+(1-r)/d\right)\log\left(r+(1-r)/d\right) + (d-1)(1-r)/d \log((1-r)/d).
\end{align}
Thus, the bound in \Cref{prop:approx-cov} is available in analytical and closed form, and plotted in \Cref{fig:ccap-bounds-difference,fig:ccap-comparison}.

\subsection{Entanglement-assisted classical capacity}\label{subsec:ccap-eacc}

Since shared entanglement can only help the sender and receiver, the entanglement-assisted classical capacity $C_{\mathrm{EA}}$ is an upper bound on the unassisted classical capacity, that is, $C(\cN)\leq C_{\mathrm{EA}}(\cN)$ for every quantum channel $\cN$ \cite{bennett2001entanglementassisted}.
In this subsection, we compute $C_{\mathrm{EA}}$ for all Brauer channels, extending the calculation in \cite{roofehkarimipour-wh} for a two-parameter family of Werner-Holevo channels.

\begin{proposition}\label{prop:CEA-brauer}
Let $\Phi$ be a Brauer channel with Choi operator $J(\Phi) = x\Pi_{\varnothing} + y\Pi_{+} + z\Pi_{-}$ as in \eqref{eq:brauer-choi-state}.
Then the entanglement-assisted classical capacity is
\begin{equation}\label{eq:CEA-choi}
C_{\mathrm{EA}}(\Phi)=2\log_2 d-S\left(\frac{1}{d}J(\Phi)\right)
=\log_2 d+\frac{1}{d}\Big(x\log_2 x + r_+y\log_2 y + r_-z\log_2 z\Big),
\end{equation}
where $r_+\coloneqq \tr(\Pi_+)=\frac{d(d+1)}{2}-1$, $r_-\coloneqq \tr(\Pi_-)=\frac{d(d-1)}{2}$.
The parameters $x,y,z$ are given in terms of $(f,b)$ in \eqref{eq:xyz-fb} and in terms of $(p,q)$ in \eqref{eq:xyz-pq}.
\end{proposition}

\begin{proof}
It is known that $C_{\mathrm{EA}}(\Phi)=\max_\rho I(R;B)_{(\id\otimes\Phi)(\varphi_\rho)}$ \cite{bennett2001entanglementassisted}.
For $O(d)$-covariant $\Phi$, concavity of the mutual information and invariance under $\rho\mapsto O\rho O^\top$ imply $C_{\mathrm{EA}}$ is maximized at $\one/d$,
and then $I(R;B)=2\log d - S\big(\frac{1}{d}J(\Phi)\big)$ since $(\id\otimes\Phi)(\phi^+)=\frac{1}{d}J(\Phi)$ and $\Phi$ is unital.
Finally, $\frac{1}{d}J(\Phi)$ has eigenvalues $\frac{x}{d},\frac{y}{d},\frac{z}{d}$ with multiplicities $1,r_+,r_-$, giving \eqref{eq:CEA-choi}.
\end{proof}

\begin{figure}[t]
    \centering
    \includegraphics[width=0.70\linewidth,height=0.65\textheight,keepaspectratio]{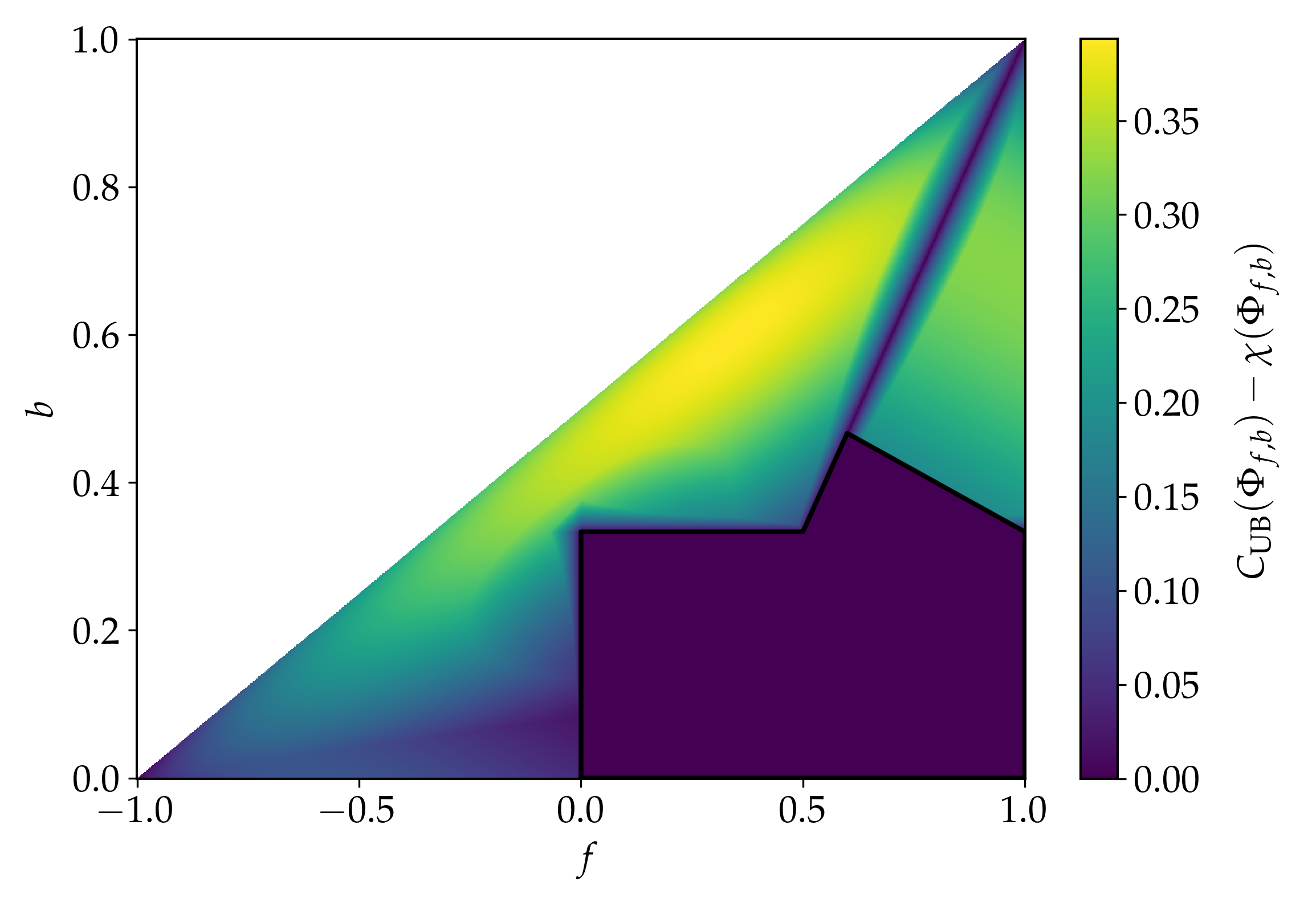}
    \caption{Heat map of $C_{\mathrm{UB}}(\Phi_{f,b})-\chi(\Phi_{f,b})$ for qutrit Brauer channels ($d=3$), where $C_{\mathrm{UB}}$ is the strongest upper bound on the classical capacity $C(\Phi_{f,b})$, as indicated in \Cref{fig:ccap-comparison}. Note that we have the chain of inequalities $\chi(\Phi_{f,b})\leq C(\Phi_{f,b})\leq C_{\mathrm{UB}}(\Phi_{f,b})$.
    The black line encloses the entanglement-breaking region and the triangle from \Cref{fig:brauer-moe-regions}. In this region the classical capacity is equal to the Holevo information (either by \cite{shor2002additivity} or by \Cref{cor:brauer-ccap-additive}), and we therefore set $C_{\mathrm{UB}}(\Phi_{f,b})=\chi(\Phi_{f,b})$ there.}
\label{fig:ccap-bounds-difference}
\end{figure}

\begin{figure}[t]
    \centering
    \includegraphics[width=0.70\linewidth,height=0.65\textheight,keepaspectratio]{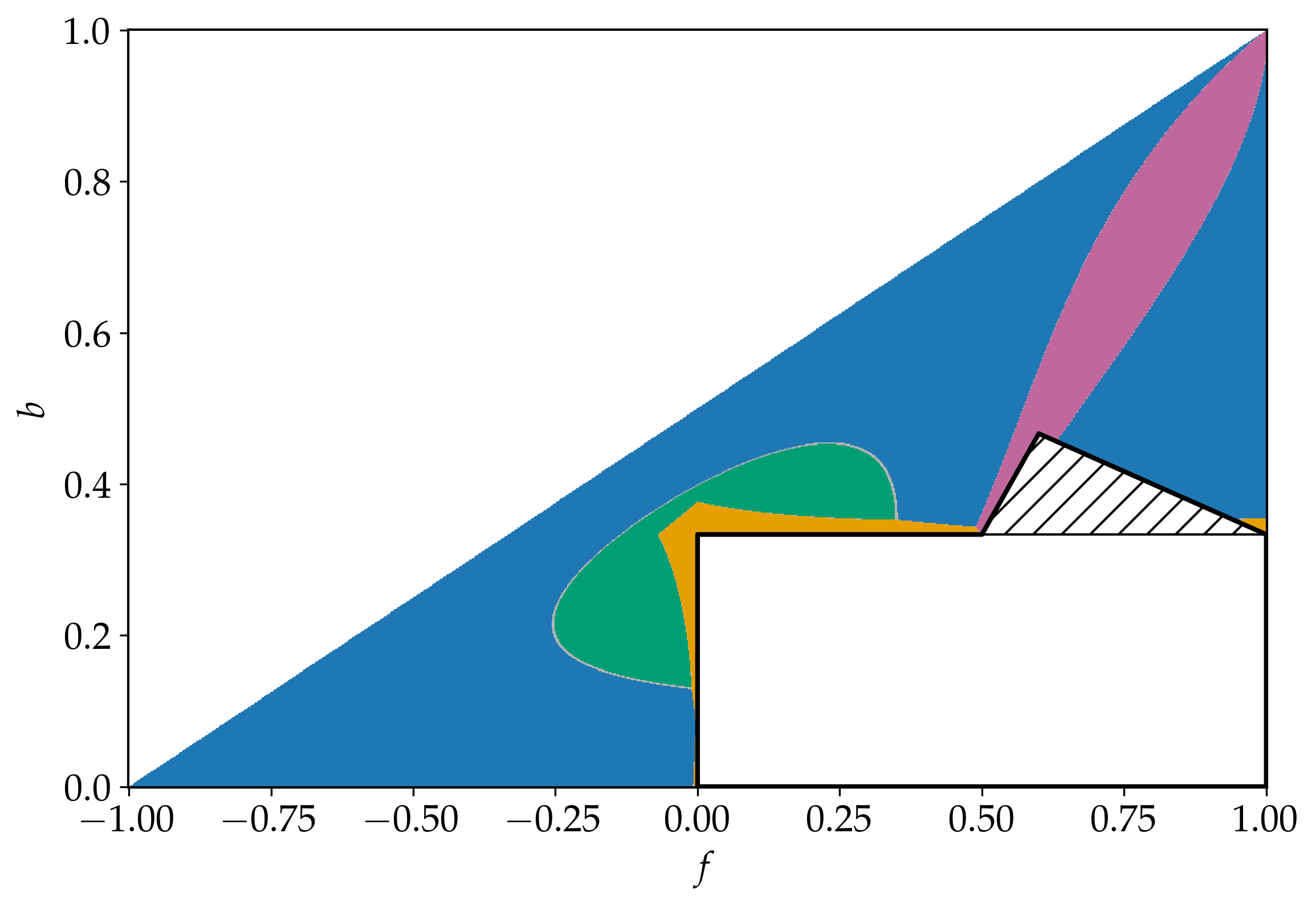}\\[4pt]
    {\small
    \begin{tabular}{@{}l@{\hspace{2em}}l@{}}
    \legendswatch{ccapFG}~Fukuda-Gour bound \cite{fukuda-gour} &
    \legendswatch{ccapEB}~Approx.\ EB (\Cref{prop:approx-eb}) \\
    \legendswatch{ccapCov}~Approx.\ Cov.\ (\Cref{prop:approx-cov}) &
    \legendswatch{ccapEA}~Ent.-assisted (\Cref{prop:CEA-brauer}) \\
    \legendframe~EB region &
    \legendhatch~Strongly additive (\Cref{thm:brauer-moe-strong})
    \end{tabular}}
    \caption{Comparison of the upper bounds on the classical capacity over the region of qutrit Brauer channels. As in \Cref{fig:ccap-bounds-difference}, the black line encloses the entanglement-breaking region and the hatched triangle from \Cref{fig:brauer-moe-regions}, where the classical capacity is equal to the Holevo information by \Cref{thm:brauer-moe-strong}. Outside of this region, we find that for an envelope around the depolarizing channel, the approximate covariance upper bound from \Cref{prop:approx-cov} is best, while near the entanglement-breaking region the approximate entanglement breaking bound from \Cref{prop:approx-eb} is best.
    Around the corner $(f,b)=(0,1/3)$ of the entanglement-breaking region, the entanglement-assisted classical capacity from \Cref{prop:CEA-brauer} is the strongest bound.
    In the remainder of the Brauer channels region the Fukuda-Gour bound for unital channels in \eqref{eq: fukuda-gour-ccap-ub} is the strongest one among the bounds we consider.
    }
\label{fig:ccap-comparison}
\end{figure}

The bound in \Cref{prop:CEA-brauer} is included in the comparison in \Cref{fig:ccap-bounds-difference,fig:ccap-comparison}.

\section{Lower bounds on quantum capacity}\label{sec:qcap-lb}

In this section we give lower bounds on the quantum capacity of Brauer channels.
We first evaluate the coherent information at the maximally mixed input in \Cref{subsec:qcap-lb-hashing}, and then optimize the single-copy coherent information numerically for qutrit Brauer channels in \Cref{brauer:subsec:qcap-triangle-one-copy}.
In \Cref{subsec:qcap-lb-brauer-rep-codes,subsec:qcap-lb-depolarizing-rep-codes} we derive the coherent information of weighted qudit repetition codes through any number of channel copies, and in \Cref{brauer:subsec:qcap-rho14} we evaluate a fixed fourteen-qutrit permutation-invariant input.

\subsection{Hashing bound}\label{subsec:qcap-lb-hashing}
We first evaluate the coherent information of Brauer channels at the maximally mixed input, which gives the hashing bound, and then at maximally mixed inputs of lower rank.

For a Brauer channel $\Phi_{x,y}$ as defined in \eqref{eq:brauer-channel-ab} with Choi operator $J(\Phi) = x\Pi_{\varnothing} + y\Pi_{+} + z\Pi_{-}$ as in \eqref{eq:brauer-choi-state}, the coherent information at the completely mixed state is
\begin{align}
  I_c\left(\Phi_{x,y}, \one/d\right)
  &= \log_2 d - S\left(\tfrac{1}{d}J(\Phi)\right) \\
  &= \log_2 d - H(\{\tfrac{x}{d},
     \underbrace{\tfrac{y}{d},\ldots,\tfrac{y}{d}}_{r_+\text{ times}},
     \underbrace{\tfrac{z}{d},\ldots,\tfrac{z}{d}}_{r_-\text{ times}}\}) \\
  &= \frac{1}{d}\Big[x\log_2 x + r_+ y\log_2 y + r_- z\log_2 z\Big],
\end{align}
where the multiplicities are
\begin{align}
  r_+ = \frac{d(d+1)}{2} - 1,
  \qquad
  r_- = \frac{d(d-1)}{2}.
\end{align}
For the subfamily of channels in \eqref{eq:roofehkarimipour-WH} this expression was obtained in \cite{roofehkarimipour-wh}.

More generally, we can evaluate the coherent information at a maximally mixed input of any rank as follows.

\begin{proposition}\label{prop:rank-k-mixed}
Let $\Phi_{p,q}$ be a Brauer channel as defined in \eqref{eq:brauer-channel-pq}.
Let $1\leq k\leq d$, and let $\pi_k\coloneqq\frac{1}{k}P_k$ with $P_k\coloneqq\sum_{i=0}^{k-1}|i\rangle\langle i|$. Then
\begin{align}
I_c(\Phi_{p,q},\pi_k)
=H\Bigl(\bigl\{\underbrace{t+\tfrac{p+q}{k}}_{k\text{ times}},\ \underbrace{t}_{d-k\text{ times}}\bigr\}\Bigr)
-H\Bigl(\bigl\{\tfrac{t+q+kp}{k},\ \underbrace{\tfrac{t+q}{k}}_{r_+^{(k)}\text{ times}},\ \underbrace{\tfrac{t-q}{k}}_{r_-^{(k)}\text{ times}},\ \underbrace{\tfrac{t}{k}}_{k(d-k)\text{ times}}\bigr\}\Bigr),
\label{eq:CI-k-rank-completely-mixed}
\end{align}
where $t=\frac{1-p-q}{d}$, $r_+^{(k)}=\frac{k(k+1)}{2}-1$, $r_-^{(k)}=\frac{k(k-1)}{2}$, and $H$ denotes the Shannon entropy.
\end{proposition}

\begin{proof}
The output state is $\Phi_{p,q}(\pi_k)=\frac{p+q}{k}P_k+tI$, which gives the first Shannon entropy term in the formula \eqref{eq:CI-k-rank-completely-mixed}.
The vector $|\psi_k\rangle=k^{-1/2}\sum_{i=0}^{k-1}|ii\rangle$ purifies $\pi_k$, and
\begin{align}
(\id\otimes\Phi_{p,q})(\psi_k)=\frac{1}{k}\Bigl(p\psi^+_k+qF_k+t\,P_k\otimes I\Bigr),
\end{align}
where $\psi_k^+=\sum_{i,j<k}|ii\rangle\langle jj|$ and $F_k=\sum_{i,j<k}|ij\rangle\langle ji|$ are the unnormalized maximally entangled operator and the flip operator on $\C^k\otimes\C^k$.
By \Cref{lem:brauer-algebra} with $d$ replaced by $k$, the operator $p\psi_k^++qF_k+tI$ on $\C^k\otimes\C^k$ has the eigenvalues $t+q+kp$, $t+q$ and $t-q$ with multiplicities $1$, $r_+^{(k)}$ and $r_-^{(k)}$, while on the range of $P_k\otimes(I-P_k)$ the joint state acts as $t/k$.
This gives the second Shannon entropy term in \eqref{eq:CI-k-rank-completely-mixed}.
\end{proof}

For $k=d$ this recovers the expression above, and for $d=3$ and $k=2$ it is the coherent information of the input $\rho_{\rm R}$ in \eqref{brauer:eq:one-copy-families}.

\subsection{Single-copy coherent information}
\label{brauer:subsec:qcap-triangle-one-copy}

Orthogonal covariance can be used to reduce the number of parameters needed to optimize single-copy coherent information. Write
\begin{equation}
 \rho=\Re\rho+i\Im\rho,\qquad
 \Re\rho=\frac{\rho+\rho^*}{2},\qquad
 \Im\rho=\frac{\rho-\rho^*}{2i},
\end{equation}
where $\rho^*$ denotes entrywise complex conjugation. The real part is
symmetric and the imaginary part is real antisymmetric. Conjugation by a
real orthogonal matrix leaves coherent information unchanged and can
be used to diagonalize $\Re\rho$. Thus, for $d=3$, the optimization can
be restricted without loss to states of the form
\begin{equation}
 \rho=\begin{pmatrix}
 r_1&iy_{12}&iy_{13}\\
 -iy_{12}&r_2&iy_{23}\\
 -iy_{13}&-iy_{23}&r_3
 \end{pmatrix},
 \qquad r_i\geq0,\quad \sum_i r_i=1,\quad y_{ij}\in\mathbb R,
 \quad \rho\geq0.
 \label{brauer:eq:one-copy-normal-form}
\end{equation}
The positivity condition on the full matrix is required in addition to
the constraints on its diagonal.

For the numerical comparisons we use the coordinates $(f,b)$ from \eqref{eq:invariant-scalars} with $d=3$.
The CPTP region is the triangle
\begin{equation}
 \mathcal T=\{(f,b):-1\leq f\leq1,\ 0\leq b\leq(1+f)/2\},
 \qquad
 p=\frac{12b-f-1}{10},\quad q=\frac{4f-3b-1}{10}.
 \label{brauer:eq:triangle-coordinates}
\end{equation}
Its vertices are $(-1,0)$, $(1,0)$ and the identity channel $(1,1)$.
We sample this triangle along rays from the identity to base points
$(x_0,0)$:
\begin{equation}
 (f,b)=(1-\nu)(1,1)+\nu(x_0,0)
       =\bigl(1-(1-x_0)\nu,\,1-\nu\bigr),
 \qquad -1\leq x_0\leq1,\quad 0\leq\nu\leq1.
 \label{brauer:eq:ray-rasterization}
\end{equation}
Increasing $\nu$ moves downward along a fixed ray, corresponding to the
convex mixture $\Phi_{f,b}=(1-\nu)\id{}+\nu\Phi_{f=x_0,b=0}$.
Away from the identity vertex, the inverse coordinates are
$\nu=1-b$ and $x_0=(f-b)/(1-b)$. We refine the sampling near changes
in the maximizing input and near the single-copy zero.

The positive maxima found in our numerical search are reproduced by four families of states and their real
orthogonal rotations. With
$|\pm\rangle=(|0\rangle\mp i|1\rangle)/\sqrt2$, these are
\begin{align}
 \begin{aligned}
 	\rho_{\rm M}&=I_3/3,
 &\rho_{\rm R}&=\tfrac12\diag(1,1,0),\\
 \rho_{\rm C}(u)&=u|+\rangle\langle+|+(1-u)|2\rangle\langle2|,
 &\rho_{\pm}(u)&=u|+\rangle\langle+|+(1-u)|-\rangle\langle-|,
 \end{aligned}
 \label{brauer:eq:one-copy-families}
\end{align}
where $u\in[0,1]$ is optimized for each channel.
We write $\widehat Q^{(1)}(\Phi)$ for the largest single-copy coherent information found in the search, including the value $I_c=0$ attained by pure inputs.
We note, however, that we have not proved that these four families attain $Q^{(1)}(\Phi)$ throughout the channel triangle.

\begin{figure}[htbp]
 \centering
 \includegraphics[width=\linewidth]{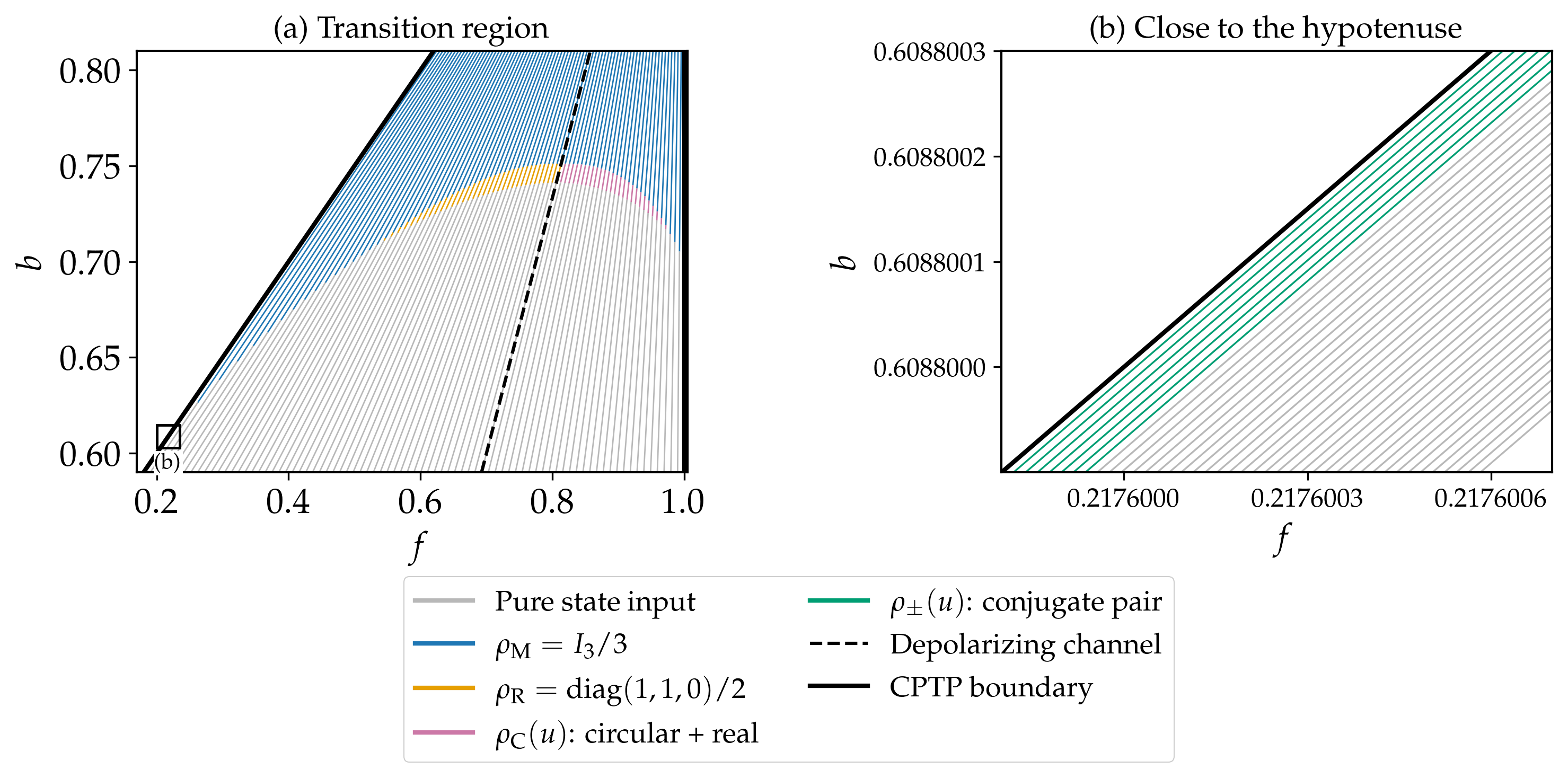}
 \caption{Numerically maximizing single-copy input families for qutrit
 Brauer channels. (a) Transition regions between the families in
 \eqref{brauer:eq:one-copy-families} and pure state inputs.
 (b) Enlargement of the box in (a), showing the thin strip near the hypotenuse in which the conjugate-pair family is optimal.
 The colors indicate the best input along the sampled rays, with values of at most $10^{-9}$ bits treated as zero,
 and the white space between neighbouring rays was not sampled. The dashed line represents the
 depolarizing channel, for which $b=(4f-1)/3$.}
 \label{brauer:fig:one-copy-maximizers}
\end{figure}

In \Cref{brauer:fig:one-copy-maximizers} we show which of the families is numerically optimal in each part of the triangle of Brauer channels.
The maximally mixed state is optimal near the identity, and in parts of the transition region the real and complex rank-two inputs are optimal, whereas the conjugate-pair family $\rho_{\pm}(u)$ gives the largest value in a much thinner strip near the hypotenuse.
For this figure we used 81 rays in panel (a) of \Cref{brauer:fig:one-copy-maximizers}  and 41 rays in panel (b).

The depolarizing channel
$\mathcal D_{q_{\rm dep}}^{(3)}(X)=(1-q_{\rm dep})X+
q_{\rm dep}\tr(X)I_3/3$ corresponds to $x_0=1/4$, with
\begin{equation}
 p=1-q_{\rm dep},\quad q=0,\qquad
 f=1-\frac23q_{\rm dep},\quad b=1-\frac89q_{\rm dep},\quad
 \nu=\frac89q_{\rm dep}.
 \label{brauer:eq:depolarizing-ray}
\end{equation}
In the triangle, this channel is represented by the line defined by $b=(4f-1)/3$.

\subsection{Coherent information of qudit repetition codes for Brauer channels}\label{subsec:qcap-lb-brauer-rep-codes}

In this subsection we derive the coherent information of weighted qudit repetition codes sent through $n$ copies of an arbitrary Brauer channel, by computing the spectra of the output state and of the joint reference-output state.

We work in the parametrization \eqref{eq:brauer-channel-pq} for Brauer channels $\Phi_{p,q}$.
Let 
\begin{align}\bm{\theta} = (\theta_0,\ldots,\theta_{d-1}), \qquad 
\theta_i\geq 0,
\qquad
\sum_{i=0}^{d-1}\theta_i=1,\end{align} 
be a probability vector. These inputs generalize the weighted qubit repetition codes in \cite{bhalerao2025permutation} to $d$ levels. For the weighted $n$-repetition code, define
\begin{enumerate}
    \item The input state
\begin{align}
	\phi_{n,\btheta}=\sum_{i=0}^{d-1} \theta_i (E_{ii})^{\otimes n}
= \sum_{i=0}^{d-1} \theta_i (|i\rangle\langle i|)^{\otimes n}.
\end{align}
\item A purification of the code state 
\begin{align}
	|\psi_{n,\btheta}\rangle=\sum_{i=0}^{d-1}\sqrt{\theta_i}|i\rangle_R|i^n\rangle_B.
\end{align}

\item The output states 
\begin{align}
	\sigma_{B^n} &\coloneqq  \Phi_{p,q}^{\otimes n}(\phi_{n,\btheta}) &
\sigma_{RB^n} &\coloneqq (\mathrm{id}_R\otimes \Phi_{p,q}^{\otimes n})(|\psi_{n,\btheta}\rangle\langle \psi_{n,\btheta}|).
\end{align}
\end{enumerate}

We evaluate the coherent information defined in \Cref{sec:quantum-capacity} by computing the spectra of these two output states.
The starting point is the action of $\Phi_{p,q}$ on the matrix units, and as we will show later, each diagonal image $\rho_{ii}=\Phi_{p,q}(E_{ii})$ is a diagonal matrix with only two distinct eigenvalues $\lambda_1$ and $\lambda_2$, while for $i\neq j$ the image of $E_{ij}$ is a linear combination of $E_{ij}$ and $E_{ji}$.
The output state $\sigma_{B^n}=\sum_i\theta_i\rho_{ii}^{\otimes n}$ is then a mixture of diagonal operators, so it is diagonal in the computational basis, and its eigenvalues only depend on the type of the corresponding basis string.

The joint state $\sigma_{RB^n}$ is not diagonal, but the space $\mathbb C^d\otimes(\mathbb C^d)^{\otimes n}$ splits into $\sigma_{RB^n}$-invariant subspaces of three kinds, on each of which the spectrum can be computed separately.
There is a single $d$-dimensional subspace spanned by the matched vectors $\{|i\rangle_R|i^n\rangle_{B^n}\}$, a family of two-dimensional subspaces, each labelled by a pair of distinct symbols together with a two-letter string, and the remaining computational basis vectors, which make up a diagonal remainder.
On the matched subspace, $\sigma_{RB^n}$ is a diagonal matrix plus a rank-one matrix, with up to $d$ distinct eigenvalues for general weights.
Each two-dimensional block contributes two nonnegative eigenvalues, and with the diagonal remainder this gives the full spectrum of $\sigma_{RB^n}$.

We start by recording the action of a Brauer channel on matrix units.

\begin{proposition}\label{prop:units}
For $i\neq j$,
\begin{align}
\Phi_{p,q}(E_{ij})=pE_{ij}+qE_{ji}.
\end{align}
For $i=j$,
\begin{align}
\rho_{ii}\coloneqq \Phi_{p,q}(E_{ii})=(p+q)E_{ii}+tI.
\end{align}
In particular, $\rho_{ii}$ is diagonal in the computational basis and has the eigenvalues $\lambda_1$ and $\lambda_2$ from \eqref{eq:spec},
\begin{align}
\lambda_1= p+q+t=\frac{1+(d-1)(p+q)}{d},
\qquad
\lambda_2= t=\frac{1-p-q}{d}.
\end{align}
Thus
\begin{equation}\label{eq:rhoii_ab}
\rho_{ii}=\lambda_1|i\rangle\langle i|+\lambda_2\sum_{l\neq i}|l\rangle\langle l|,
\qquad \lambda_1+(d-1)\lambda_2=1.
\end{equation}
\end{proposition}

The tensor powers of the off-diagonal images have an equally simple form, which we record in the following lemma.

\begin{lemma}
\label{lem:twoletter}
Let $i\neq j$. For $\mathbf{s}=(s_1,\ldots,s_n)\in\{i,j\}^n$, let $\overline{\mathbf{s}}$ be the string with $i$ and $j$ exchanged in every position, and let $w_i(\mathbf{s})=|\{t:s_t=i\}|$.
Then
\begin{equation}
\label{eq:tensor-offdiag}
\Phi_{p,q}(E_{ij})^{\otimes n}
=
\sum_{\mathbf{s}\in\{i,j\}^n}
p^{w_i(\mathbf{s})}
q^{n-w_i(\mathbf{s})}
|\mathbf{s}\rangle
\langle\overline{\mathbf{s}}|.
\end{equation}
Hence $\Phi_{p,q}(E_{ij})^{\otimes n}$ only connects $|\mathbf{s}\rangle$ with $|\overline{\mathbf{s}}\rangle$ inside the two-letter sector $\{i,j\}^n$, and it is zero on every computational basis vector with a symbol outside $\{i,j\}$.
\end{lemma}

\begin{proof}
We expand $\Phi_{p,q}(E_{ij})^{\otimes n}=(pE_{ij}+qE_{ji})^{\otimes n}$ into $2^n$ terms.
A term with $E_{ij}$ in $w$ of the factors and $E_{ji}$ in the other $n-w$ factors is
\begin{align}
p^wq^{n-w}
|\mathbf{s}\rangle
\langle\overline{\mathbf{s}}|,
\end{align}
where $s_t=i$ if the $t$-th factor is $E_{ij}$ and $s_t=j$ otherwise.
Summing over all terms gives \eqref{eq:tensor-offdiag}, and the last statement is clear since each term is a tensor product of the matrix units $E_{ij}$ and $E_{ji}$.
\end{proof}

For a string
$\mathbf{k}=(k_1,\ldots,k_n)\in\{0,\ldots,d-1\}^n$, define its type
by
\begin{align}
\mathbf{n}(\mathbf{k})
=
(n_0,\ldots,n_{d-1}),
\qquad
n_t
=
|\{s:k_s=t\}|,
\qquad
\sum_{t=0}^{d-1}n_t=n.
\end{align}
Let
\begin{align}
\mathcal T_{d,n}
=
\left\{
\mathbf{m}=(m_0,\ldots,m_{d-1})\in\mathbb N_0^d:
\sum_{t=0}^{d-1}m_t=n
\right\}.
\end{align}
For $\mathbf{m}\in\mathcal T_{d,n}$, write
$\binom{n}{\mathbf{m}}=n!/\prod_t m_t!$ and
$\supp(\mathbf{m})=\{t:m_t>0\}$.

\begin{proposition}
\label{prop:sigmaB}
The state $\sigma_{B^n}$ is diagonal in the computational basis.
For a string $|\mathbf{k}\rangle$ of type $\mathbf{m}$, the
corresponding eigenvalue is
\begin{equation}
\label{eq:eigB}
E_{\mathbf{m}}(\bm{\theta})
=
\sum_{i=0}^{d-1}
\theta_i
\lambda_1^{m_i}\lambda_2^{n-m_i},
\end{equation}
with multiplicity $\binom{n}{\mathbf{m}}$. Hence, with $\eta(x)\coloneqq-x\log x$ and $\eta(0)\coloneqq 0$,
\begin{equation}
\label{eq:SB}
S(\sigma_{B^n})
=
\sum_{\mathbf{m}\in\mathcal T_{d,n}}
\binom{n}{\mathbf{m}}
\eta\left(E_{\mathbf{m}}(\bm{\theta})\right).
\end{equation}
\end{proposition}

\begin{proof}
Each $\rho_{ii}$ is diagonal, hence so is $\sigma_{B^n}=\sum_{i=0}^{d-1}\theta_i\rho_{ii}^{\otimes n}$.
Let $\mathbf{k}$ be a string of type $\mathbf{m}$.
Then
\begin{align}
\langle\mathbf{k}|
\rho_{ii}^{\otimes n}
|\mathbf{k}\rangle
=
\lambda_1^{m_i}\lambda_2^{n-m_i},
\end{align}
because $\rho_{ii}$ has eigenvalue $\lambda_1$ on $|i\rangle$ and $\lambda_2$ on the other basis vectors.
Averaging over $i$ with weights $\theta_i$ gives \eqref{eq:eigB}.
The result only depends on the type of $\mathbf{k}$, so the multiplicity is the number $\binom{n}{\mathbf{m}}$ of strings of type $\mathbf{m}$.
\end{proof}

For distinct symbols $u$ and $v$, we denote by $\{u,v\}^n$ the set of strings of length $n$ over the alphabet $\{u,v\}$.
For $\mathbf{s}\in\{u,v\}^n$, we write $\overline{\mathbf{s}}$ for the string obtained by exchanging $u$ and $v$ in every position, and $w_u(\mathbf{s})$ for the number of occurrences of $u$ in $\mathbf{s}$.

In order to determine the spectrum of the joint state of the reference and the channel outputs, we write it as
\begin{equation}
\label{eq:sigmaRB_def}
\sigma_{RB^n}
=
\sum_{i,j=0}^{d-1}
\sqrt{\theta_i\theta_j}\,
|i\rangle\langle j|_R
\otimes
\Phi_{p,q}(E_{ij})^{\otimes n}.
\end{equation}
With respect to the computational basis $\{|r\rangle_R|\mathbf{k}\rangle_{B^n}\}$, the matrix elements of $\sigma_{RB^n}$ are given by
\begin{equation}
\label{eq:matrix_el}
\langle r,\mathbf{k}|
\sigma_{RB^n}
|r',\mathbf{k}'\rangle
=
\sqrt{\theta_r\theta_{r'}}
\langle\mathbf{k}|
\Phi_{p,q}(E_{rr'})^{\otimes n}
|\mathbf{k}'\rangle,
\end{equation}
as can be read off directly from \eqref{eq:sigmaRB_def}.

The block structure of $\sigma_{RB^n}$ can be understood from these matrix elements as follows.
For $r=r'$ the operator $\Phi_{p,q}(E_{rr})^{\otimes n}=\rho_{rr}^{\otimes n}$ is diagonal, whereas for $r\neq r'$ it follows from \Cref{lem:twoletter} that the operator $\Phi_{p,q}(E_{rr'})^{\otimes n}$ only couples $|\mathbf{s}\rangle$ with $|\overline{\mathbf{s}}\rangle$ inside the two-letter sector $\{r,r'\}^n$.
This suggests that we define the \emph{matched subspace}
\begin{align}
\mathcal H_{\mathrm{match}}
\coloneqq
\spn\{
|i\rangle_R|i^n\rangle_{B^n}:
i=0,\ldots,d-1
\},
\end{align}
and, for $0\leq u<v\leq d-1$ and $\mathbf{s}\in\{u,v\}^n$ with $\mathbf{s}\neq u^n$, the subspaces
\begin{align}
\mathcal H_{u,v;\mathbf{s}}
\coloneqq
\spn\{
|u\rangle_R|\mathbf{s}\rangle_{B^n},
|v\rangle_R|\overline{\mathbf{s}}\rangle_{B^n}
\}.
\end{align}
The computational basis vectors that lie neither in $\mathcal H_{\mathrm{match}}$ nor in one of the subspaces $\mathcal H_{u,v;\mathbf{s}}$ span the remaining subspace, which we call $\mathcal H_{\mathrm{rest}}$.
The reason for requiring $u<v$ is that otherwise every unordered pair $\{u,v\}$ would appear twice, and the condition $\mathbf{s}\neq u^n$ is needed because for $\mathbf{s}=u^n$ both vectors spanning $\mathcal H_{u,v;\mathbf{s}}$ already lie in $\mathcal H_{\mathrm{match}}$.
We note, however, that the choice $\mathbf{s}=v^n$ is allowed, in which case $\mathcal H_{u,v;\mathbf{s}}$ is the \emph{mismatched constant block}
\begin{align}
\spn\{
|u\rangle_R|v^n\rangle_{B^n},
|v\rangle_R|u^n\rangle_{B^n}
\}.
\end{align}

\begin{proposition}
\label{prop:block_decomp}
The subspaces $\mathcal H_{\mathrm{match}}$, $\mathcal H_{u,v;\mathbf{s}}$ and $\mathcal H_{\mathrm{rest}}$ are pairwise orthogonal, their direct sum is the full space $\mathbb C^d\otimes(\mathbb C^d)^{\otimes n}$, and each of them is invariant under $\sigma_{RB^n}$.
In particular, $\sigma_{RB^n}$ is block diagonal, consisting of one $d\times d$ block, disjoint $2\times2$ blocks, and a diagonal part.
\end{proposition}

\begin{proof}
Which of the subspaces contains a given computational basis vector $|r\rangle_R|\mathbf{k}\rangle_{B^n}$ is determined by the symbols occurring in $\mathbf{k}$ other than $r$.
If there are none, i.e., $\mathbf{k}=r^n$, the vector lies in $\mathcal H_{\mathrm{match}}$, and if $\supp(\mathbf{k})\setminus\{r\}$ consists of a single symbol, it lies in exactly one of the subspaces $\mathcal H_{u,v;\mathbf{s}}$, whereas otherwise $\supp(\mathbf{k})\setminus\{r\}$ has at least two elements and the vector belongs to $\mathcal H_{\mathrm{rest}}$.
Since all of these subspaces are spanned by computational basis vectors and every basis vector belongs to exactly one of them, they are pairwise orthogonal and sum to the full space.
The invariance under $\sigma_{RB^n}$ is a consequence of the fact that $\rho_{rr}^{\otimes n}$ is diagonal, together with \Cref{lem:twoletter}.
\end{proof}

It remains to diagonalize $\sigma_{RB^n}$ on each of these blocks, which we do in the following theorem.

\begin{theorem}
\label{thm:spectrum_RB}
Let $\lambda_1$ and $\lambda_2$ be as in
Proposition~\ref{prop:units}.

\begin{enumerate}
\item On $\mathcal H_{\mathrm{match}}$, define
\begin{align}
|\sqrt{\bm{\theta}}\rangle
=
\sum_{i=0}^{d-1}\sqrt{\theta_i}|i\rangle.
\end{align}
The matrix of $\sigma_{RB^n}$ is
\begin{equation}
\label{eq:weighted-matched-block}
M_{\mathrm{match}}
=
\left(\lambda_1^n-p^n\right)
\diag(\theta_0,\ldots,\theta_{d-1})
+
p^n
|\sqrt{\bm{\theta}}\rangle
\langle\sqrt{\bm{\theta}}|.
\end{equation}
Let $\mu_1,\ldots,\mu_d$ denote the eigenvalues of
$M_{\mathrm{match}}$.

\item Fix $0\leq u<v\leq d-1$ and
$\mathbf{s}\in\{u,v\}^n$ with $\mathbf{s}\neq u^n$. Let
$w=w_u(\mathbf{s})$, so that $0\leq w\leq n-1$, and define
\begin{align}
A_w=\lambda_1^w\lambda_2^{n-w},
\qquad
C_w=p^wq^{n-w}.
\end{align}
On $\mathcal H_{u,v;\mathbf{s}}$, the restriction of
$\sigma_{RB^n}$ is
\begin{equation}
\label{eq:weighted-two-block}
M_{u,v;w}
=
\begin{pmatrix}
\theta_uA_w &
\sqrt{\theta_u\theta_v}C_w\\
\sqrt{\theta_u\theta_v}C_w &
\theta_vA_w
\end{pmatrix}.
\end{equation}
Its two eigenvalues are
\begin{equation}
\label{eq:lambda_w_pm}
\lambda_{u,v,w}^{\pm}
=
\frac{1}{2}
\left[
A_w(\theta_u+\theta_v)
\pm
\sqrt{
A_w^2(\theta_u-\theta_v)^2
+
4\theta_u\theta_v C_w^2
}
\right].
\end{equation}
For fixed $u,v$ and $w\in\{1,\ldots,n-1\}$, each eigenvalue
$\lambda_{u,v,w}^{\pm}$ occurs with multiplicity $\binom{n}{w}$.

The case $w=0$ gives the mismatched constant block. Its eigenvalues
are
\begin{equation}
\label{eq:mismatch_pm}
\lambda_{u,v,\mathrm{mismatch}}^{\pm}
=
\frac{1}{2}
\left[
\lambda_2^n(\theta_u+\theta_v)
\pm
\sqrt{
\lambda_2^{2n}(\theta_u-\theta_v)^2
+
4\theta_u\theta_vq^{2n}
}
\right].
\end{equation}
For each pair $u<v$, each of these eigenvalues occurs once.

\item For every computational basis vector
$|r\rangle_R|\mathbf{k}\rangle_{B^n}
\in\mathcal H_{\mathrm{rest}}$, the eigenvalue is
\begin{equation}
\label{eq:rest_eig}
\lambda_{r,\mathbf{k}}
=
\theta_r
\langle\mathbf{k}|
\rho_{rr}^{\otimes n}
|\mathbf{k}\rangle
=
\theta_r
\lambda_1^{n_r(\mathbf{k})}
\lambda_2^{n-n_r(\mathbf{k})}.
\end{equation}
Equivalently:
\begin{itemize}
\item If $\mathbf{k}$ has type $\mathbf{m}$ with
$|\supp(\mathbf{m})|\geq3$, then for each reference symbol $r$,
the value
\begin{align}
\theta_r\lambda_1^{m_r}\lambda_2^{n-m_r}
\end{align}
occurs with multiplicity $\binom{n}{\mathbf{m}}$.

\item If $\mathbf{k}$ uses exactly the two symbols $\{u,v\}$ and
$r\notin\{u,v\}$, then the eigenvalue is
$\theta_r\lambda_2^n$. For each $u<v$ and each
$r\notin\{u,v\}$, this value occurs with multiplicity $2^n-2$.
\end{itemize}
\end{enumerate}
\end{theorem}

\begin{proof}
We begin with the first part, for which we compute the matrix elements of $\sigma_{RB^n}$ on $\mathcal H_{\mathrm{match}}$ from \eqref{eq:matrix_el}.
At the basis vector $|i\rangle_R|i^n\rangle_{B^n}$, the diagonal entry is given by
\begin{align}
\langle i,i^n|
\sigma_{RB^n}
|i,i^n\rangle
=
\theta_i
\langle i^n|
\rho_{ii}^{\otimes n}
|i^n\rangle
=
\theta_i\lambda_1^n,
\end{align}
and for $i\neq j$ the off-diagonal entries are given by
\begin{align}
\langle i,i^n|
\sigma_{RB^n}
|j,j^n\rangle
=
\sqrt{\theta_i\theta_j}
\langle i^n|
\Phi_{p,q}(E_{ij})^{\otimes n}
|j^n\rangle.
\end{align}
In order to map $|j^n\rangle$ to $|i^n\rangle$, the term $pE_{ij}$ has to be chosen at every tensor position, and hence the off-diagonal entry is equal to $\sqrt{\theta_i\theta_j}p^n$.
Together, these diagonal and off-diagonal entries give \eqref{eq:weighted-matched-block}.

For the second part, we fix $u<v$ and $\mathbf{s}\in\{u,v\}^n$, and set $w=w_u(\mathbf{s})$.
The diagonal entry at $|u\rangle_R|\mathbf{s}\rangle_{B^n}$ is
\begin{align}
\theta_u
\langle\mathbf{s}|
\rho_{uu}^{\otimes n}
|\mathbf{s}\rangle
=
\theta_u\lambda_1^w\lambda_2^{n-w}
=
\theta_uA_w.
\end{align}
Since the string $\overline{\mathbf{s}}$ contains $w$ copies of $v$, the other diagonal entry is $\theta_vA_w$, and by \Cref{lem:twoletter} the off-diagonal entry is $\sqrt{\theta_u\theta_v}C_w$.
This gives \eqref{eq:weighted-two-block}, and diagonalizing this $2\times2$ matrix gives \eqref{eq:lambda_w_pm}.
For fixed $w$, there are $\binom{n}{w}$ strings containing exactly $w$ copies of $u$.
The value $w=n$ is excluded, since $\mathbf{s}=u^n$ belongs to the matched subspace, while the value $w=0$ corresponds to $\mathbf{s}=v^n$ and gives \eqref{eq:mismatch_pm}.

For the third part, we consider a basis vector $|r\rangle_R|\mathbf{k}\rangle_{B^n}\in\mathcal H_{\mathrm{rest}}$, for which the string $\mathbf{k}$ contains at least two symbols different from $r$.
Consequently, $\mathbf{k}$ lies outside the two-letter sector $\{r,r'\}^n$ for every $r'\neq r$, and \Cref{lem:twoletter} implies that $\Phi_{p,q}(E_{rr'})^{\otimes n}|\mathbf{k}\rangle=0$.
It follows from \eqref{eq:sigmaRB_def} that
\begin{align}
\sigma_{RB^n}
\left(
|r\rangle_R|\mathbf{k}\rangle_{B^n}
\right)
=
\theta_r
|r\rangle_R
\otimes
\rho_{rr}^{\otimes n}
|\mathbf{k}\rangle_{B^n}.
\end{align}
Hence the vector is an eigenvector of $\sigma_{RB^n}$ with eigenvalue \eqref{eq:rest_eig}, and the multiplicity statements follow by counting the strings of each type.
\end{proof}

\begin{corollary}
\label{cor:SRB}
With the notation of Theorem~\ref{thm:spectrum_RB}, the entropy of
the joint reference-output state is
\begin{align}
S(\sigma_{RB^n})
&=
\sum_{\ell=1}^{d}\eta(\mu_\ell)
\label{eq:SRB-first}
\\
&\quad+
\sum_{0\leq u<v\leq d-1}
\sum_{\tau\in\{+,-\}}
\eta\left(
\lambda_{u,v,\mathrm{mismatch}}^\tau
\right)
\\
&\quad+
\sum_{0\leq u<v\leq d-1}
\sum_{w=1}^{n-1}
\binom{n}{w}
\sum_{\tau\in\{+,-\}}
\eta\left(\lambda_{u,v,w}^\tau\right)
\\
&\quad+
(2^n-2)
\sum_{0\leq u<v\leq d-1}
\sum_{\substack{r=0\\r\notin\{u,v\}}}^{d-1}
\eta\left(\theta_r\lambda_2^n\right)
\\
&\quad+
\sum_{\substack{\mathbf{m}\in\mathcal T_{d,n}\\
|\supp(\mathbf{m})|\geq3}}
\binom{n}{\mathbf{m}}
\sum_{r=0}^{d-1}
\eta\left(
\theta_r\lambda_1^{m_r}\lambda_2^{n-m_r}
\right).
\label{eq:SRB}
\end{align}
\end{corollary}

\begin{proof}
This follows by summing $\eta$ over the
spectrum in Theorem~\ref{thm:spectrum_RB}. The fourth line is the
contribution of strings using exactly two symbols $\{u,v\}$ with
reference symbol $r\notin\{u,v\}$. For each $u<v$ and each such
$r$, there are $2^n-2$ nonconstant strings over $\{u,v\}$. The last
line is the contribution of strings whose type has support size at
least three.
\end{proof}

\begin{corollary}
\label{cor:Ic}
The coherent information of the weighted $n$-repetition code input
through the Brauer channel $\Phi_{p,q}$ is
\begin{align}
I_c\left(
\Phi_{p,q}^{\otimes n},
\phi_{n,\bm{\theta}}
\right)
=
S(\sigma_{B^n})-S(\sigma_{RB^n}),
\end{align}
where $S(\sigma_{B^n})$ is given by \eqref{eq:SB} and $S(\sigma_{RB^n})$ is given by
\eqref{eq:SRB-first}--\eqref{eq:SRB}.
\end{corollary}

Consequently, for every blocklength $n$,
\begin{equation}
\label{eq:weighted-repetition-lower-bound}
Q(\Phi_{p,q})
\geq
\frac{1}{n}
\max_{\substack{\theta_i\geq0\\
\sum_i\theta_i=1}}
I_c\left(
\Phi_{p,q}^{\otimes n},
\phi_{n,\bm{\theta}}
\right).
\end{equation}
Since permutation matrices belong to $O(d)$, simultaneously
permuting the entries of $\bm{\theta}$ does not change the coherent
information. The optimization may therefore be restricted to
$\theta_0\geq\theta_1\geq\cdots\geq\theta_{d-1}\geq0$.

For the uniform weights $\theta_i=1/d$, these formulas simplify, and the matched block has eigenvalues
\begin{align}
\mu_1
&=
\frac{1}{d}
\left[
\lambda_1^n+(d-1)p^n
\right],
&
\mu_2
&=
\frac{1}{d}
\left[
\lambda_1^n-p^n
\right],
\label{eq:uniform-matched-eigenvalues}
\end{align}
where $\mu_2$ has multiplicity $d-1$. The unordered pair of
eigenvalues of each two-dimensional block becomes
\begin{align}
\left\{
\frac{\lambda_1^w\lambda_2^{n-w}
+p^wq^{n-w}}{d},
\frac{\lambda_1^w\lambda_2^{n-w}
-p^wq^{n-w}}{d}
\right\}.
\end{align}

\subsection{Qudit depolarizing channel}
\label{subsec:qcap-lb-depolarizing-rep-codes}

We record a simplification for the $d$-dimensional depolarizing
channel
\begin{align}
\mathcal D_{q_{\rm dep}}^{(d)}(X)
=
(1-q_{\rm dep})X+\frac{q_{\rm dep}}{d}\tr(X)I.
\end{align}
This is the Brauer channel with $p=1-q_{\rm dep}$ and $q=0$.

\begin{theorem}
\label{thm:coherent_info}
Let
\begin{align}
p_0=1-q_{\rm dep}+\frac{q_{\rm dep}}{d},
\qquad
p_1=\frac{q_{\rm dep}}{d}.
\end{align}
For $\mathbf{m}=(m_0,\ldots,m_{d-1})\in\mathcal T_{d,n}$, define
\begin{align}
E_{\mathbf{m}}(\bm{\theta})
=
\sum_{k=0}^{d-1}
\theta_k p_0^{m_k}p_1^{n-m_k}
\end{align}
and
\begin{align}
D_{\mathbf{m}}^{(i)}(\bm{\theta})
=
\theta_i p_0^{m_i}p_1^{n-m_i}.
\end{align}
Let
\begin{align}
|\sqrt{\bm{\theta}}\rangle
=
\sum_{i=0}^{d-1}\sqrt{\theta_i}|i\rangle
\end{align}
and define the $d\times d$ matched block
\begin{equation}
\label{eq:depolarizing-weighted-matched-block}
M_{\mathrm{dep}}
=
\left(
p_0^n-(1-q_{\rm dep})^n
\right)
\diag(\theta_0,\ldots,\theta_{d-1})
+
(1-q_{\rm dep})^n
|\sqrt{\bm{\theta}}\rangle
\langle\sqrt{\bm{\theta}}|.
\end{equation}
Let $\mu_1^{\mathrm{dep}},\ldots,\mu_d^{\mathrm{dep}}$ be its
eigenvalues. Then
\begin{align}
I_c\left(
(\mathcal D_{q_{\rm dep}}^{(d)})^{\otimes n},
\phi_{n,\bm{\theta}}
\right)
&=
S(\sigma_{B^n})-S(\sigma_{RB^n}),
\\
S(\sigma_{B^n})
&=
\sum_{\mathbf{m}\in\mathcal T_{d,n}}
\binom{n}{\mathbf{m}}
\eta\left(E_{\mathbf{m}}(\bm{\theta})\right),
\\
S(\sigma_{RB^n})
&=
\sum_{\ell=1}^{d}
\eta\left(\mu_\ell^{\mathrm{dep}}\right)
+
\sum_{\mathbf{m}\in\mathcal T_{d,n}}
\binom{n}{\mathbf{m}}
\sum_{i=0}^{d-1}
\eta\left(D_{\mathbf{m}}^{(i)}(\bm{\theta})\right)
\label{eq:depolarizing-weighted-joint-first}
\\
&\quad-
\sum_{i=0}^{d-1}
\eta\left(\theta_i p_0^n\right).
\label{eq:depolarizing-weighted-entropies}
\end{align}
\end{theorem}

\begin{proof}
For the depolarizing channel, $\lambda_1=p_0$, $\lambda_2=p_1$, $p=1-q_{\rm dep}$ and $q=0$.
The formula for $S(\sigma_{B^n})$ is then just Proposition~\ref{prop:sigmaB}.

Because $q=0$, the coefficient $p^wq^{n-w}$ vanishes for $w<n$, and every two-dimensional block outside the matched subspace is diagonal.
The only off-diagonal terms that remain are those obtained by choosing $pE_{ij}$ in each of the $n$ tensor factors and these terms form the matched block \eqref{eq:depolarizing-weighted-matched-block}.

Outside the matched block, the eigenvalue of the joint state associated with reference symbol $i$ and an output string of type $\mathbf{m}$ is the diagonal entry $D_{\mathbf{m}}^{(i)}(\bm{\theta})$.
However, if we sum these contributions over all types and reference symbols, we also count the matched basis vector $|i\rangle_R|i^n\rangle_{B^n}$ with diagonal value $\theta_i p_0^n$.
These $d$ diagonal contributions therefore have to be removed and replaced by the eigenvalues of $M_{\mathrm{dep}}$, which gives \eqref{eq:depolarizing-weighted-joint-first}--\eqref{eq:depolarizing-weighted-entropies}.
\end{proof}

\subsection{Lower bound using a permutation-invariant state}
\label{brauer:subsec:qcap-rho14}

In this subsection we show that a fixed state on fourteen qutrits gives a positive rate beyond the numerically optimized single-copy zero of the depolarizing channel.
This state is maximally mixed on a two-dimensional subspace of
$\Sym^{14}(\mathbb C^2)\subset\Sym^{14}(\mathbb C^3)$, so that the input only uses the levels $|0\rangle,|1\rangle$ of each qutrit, even though the channel output occupies the full qutrit space.
We define the Dicke states $|D_w^{14}\rangle_{01}$, where the subscript indicates that only the levels $|0\rangle$ and $|1\rangle$ of each qutrit are used: they are the normalized uniform superpositions of all strings in $\{0,1\}^{14}$ with $w$ ones. The two codewords $|v_0\rangle,|v_1\rangle$ are then given by
\begin{equation}
 |D_w^{14}\rangle_{01}
   =\binom{14}{w}^{-1/2}
      \sum_{\substack{z\in\{0,1\}^{14}\\|z|=w}}|z\rangle,
 \qquad
 |v_a\rangle=\sum_{w=0}^{14}c_{a,w}|D_w^{14}\rangle_{01},\quad a=0,1.
 \label{brauer:eq:rho14-dicke}
\end{equation}
Writing $V=(|v_0\rangle,|v_1\rangle)$, the input state is then given by
\begin{equation}
 \rho_{14}=\frac12P_{\operatorname{span}\{v_0,v_1\}}
           =\frac12V(V^\dagger V)^{-1}V^\dagger.
 \label{eq:rho14-state}
\end{equation}
We note that this definition does not depend on the normalization of the two spanning vectors.
The state used here, including all coefficients $c_{a,w}$, is available in our GitHub repository~\cite{github_brauer}.

To evaluate the coherent information of this state, we use the extension of the permutation-invariant method of \cite{bhalerao2025permutation} to arbitrary inputs on the symmetric subspace, which was developed in \cite{agarwal2026enhanced}.
This gives the lower bound
\begin{equation}
 R_{14}(\Phi)=\frac1{14}I_c(\Phi^{\otimes14},\rho_{14}),
 \qquad Q(\Phi)\geq\max\{0,R_{14}(\Phi)\}.
 \label{brauer:eq:rho14-lower-bound}
\end{equation}
The same input state is held fixed throughout the channel triangle.

For the qutrit depolarizing channel in \eqref{brauer:eq:depolarizing-ray}, we find that the fourteen-copy rate exceeds the numerical single-copy value $\widehat Q^{(1)}$ of \Cref{brauer:subsec:qcap-triangle-one-copy} for approximately $0.2910567<q_{\rm dep}<0.2914077$.
The numerically optimized single-copy rate vanishes at $q_{\rm dep}\simeq0.2910672$, and the hashing expression for the maximally mixed input at $q_{\rm dep}\simeq0.2870867$.
At two points of this interval we obtain the following rates, in bits per channel use:
\begin{equation}
 \begin{array}{@{}ccc@{}}
 \toprule
 q_{\rm dep} & R_{14}(\mathcal D_{q_{\rm dep}}^{(3)})
             & \widehat Q^{(1)}(\mathcal D_{q_{\rm dep}}^{(3)})\\ \midrule
 0.29106 & 2.6877\times10^{-5} & 1.8557\times10^{-5}\\
 0.29110 & 2.3784\times10^{-5} & 0\\
 \bottomrule
 \end{array}
 \label{brauer:eq:rho14-benchmarks}
\end{equation}
Every positive value of $R_{14}$ is an achievable rate.
Since we do not know that our single-copy optimization is globally optimal, the gap between $R_{14}$ and $\widehat Q^{(1)}$ is only numerical evidence for superadditivity.

\begin{figure}[htbp]
 \centering
 \includegraphics[width=0.80\linewidth]{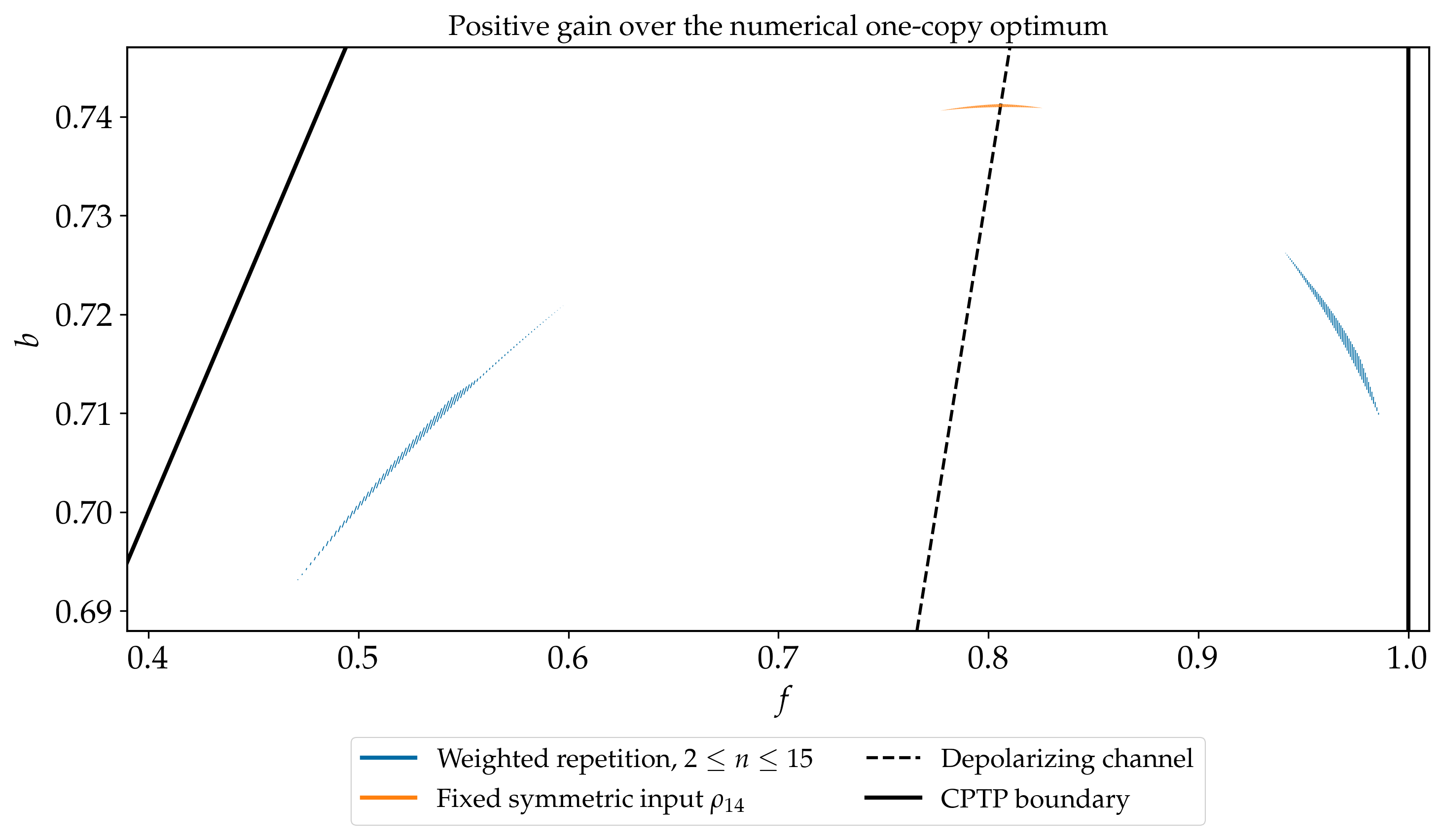}
 \caption{Regions of qutrit Brauer channels with positive coherent-information
 gain per channel use over the numerical single-copy value
 $\widehat Q^{(1)}$, obtained from weighted repetition codes with $2\leq n\leq15$
 (blue) and from the fixed permutation-invariant input $\rho_{14}$ (orange).
 Along each sampled ray only the segments with positive superadditivity gain are colored and the white space between
 neighbouring rays was not sampled. 
 The dashed line represents the depolarizing
 channel, for which $b=(4f-1)/3$, and the solid black lines mark the CPTP triangle boundaries.
 }
 \label{brauer:fig:superadditivity-regions}
\end{figure}

In \Cref{brauer:fig:superadditivity-regions} we compare the regions in which weighted repetition codes with $2\leq n\leq15$ and the fixed permutation-invariant state $\rho_{14}$ improve on the numerical single-copy value.
The repetition codes give two superadditivity regions away from the depolarizing line, while the superadditivity region for $\rho_{14}$ crosses the depolarizing channel line.
At every point with positive superadditivity gain, uniform weights on two or three symbols already achieve the optimized repetition code rate.

\section{Upper bounds on quantum capacity}\label{sec:q-cap-ub}

In this section we use orthogonal covariance to simplify several upper bounds on the quantum capacity of Brauer channels.
In \Cref{subsec:rains-qcap-ub} we reduce the Rains information to a convex optimization over three variables, and in \Cref{subsec:distillable-ent-qcap-ub} we bound the quantum capacity by an entanglement measure of the normalized Choi state, which we evaluate on restricted families of degradable states.
We compare these two bounds in \Cref{fig:qcap-comparison}.

\subsection{Rains information}\label{subsec:rains-qcap-ub}

The Rains relative entropy was introduced in \cite{rains1999bound,rains2001sdp} as an upper bound on the distillable entanglement of a state, and the Rains information of a channel is an upper bound on its quantum capacity \cite{tomamichel2017strong}.
Similarly, the relative entropy of entanglement \cite{vedral1998entanglement} of a channel is an upper bound on its private capacity \cite{pirandola2017fundamental,wilde2017converse}.
We follow the presentation of these bounds in~\cite{Khatri_2020}.

\begin{definition}
Define
\begin{align}
\PPTp(A:B)
\coloneqq \left\{\sigma_{AB}\ge 0:\ \bigl\|\sigma_{AB}^{T_B}\bigr\|_1\le 1\right\},
\end{align}
where $T_B$ denotes partial transpose on $B$ in a fixed basis and $\|\cdot\|_1$ is the trace norm.
For a state $\rho_{AB}$, its Rains relative entropy is
\begin{align}
\cR(A;B)_\rho
\coloneqq \inf_{\sigma_{AB}\in \PPTp(A:B)} D(\rho_{AB}\Vert\sigma_{AB})\end{align} where
$D(\rho\Vert\sigma)\coloneqq \tr[\rho(\log\rho-\log\sigma)]$ is the relative entropy.
\end{definition}

\begin{definition}
Let $\mathcal{N}_{A\to B}$ be a channel and let $R\simeq A$ be a reference system.
Define
\begin{align}
\cR(\mathcal{N})\coloneqq \sup_{\phi_{RA}} \cR(R;B)_{(\id_R\otimes\mathcal{N})(\phi_{RA})},
\end{align}
where the supremum is over pure states $\phi_{RA}$.
\end{definition}

Audenaert et al.~\cite[Sections IV and VI]{audenaert2002asymptotic} calculated the Rains relative entropy of $O\otimes O$-invariant states. Their calculation uses the three invariant subspaces to express the relative entropy and the partial-transpose trace norm. We apply this reduction to the normalized Choi state of a Brauer channel, after showing that a maximally entangled input attains its channel Rains information.

\begin{lemma}\label{lem:brauer-twirl-min}
Let $\rho_{RB}$ be $O\otimes O$-invariant, i.e.
$(O\otimes O)\rho_{RB}(O\otimes O)^T=\rho_{RB}$ for all $O\in O(d)$.
Let $\TwirlO{X}$ denote the twirl of $X$ w.r.t. the orthogonal group. Then for every $\sigma_{RB}\in \PPTp(R:B)$,
\begin{align}
\TwirlO{\sigma_{RB}}\in \PPTp(R:B)
\quad\text{and}\quad
D(\rho_{RB}\Vert \TwirlO{\sigma_{RB}})\le D(\rho_{RB}\Vert \sigma_{RB}).
\end{align}
Thus, the infimum in $\cR(R;B)_\rho$ can be restricted to $O(d)$-invariant
$\sigma_{RB}$.
\end{lemma}

\begin{proof}
We first show that the orthogonal twirl preserves $\mathrm{PPT}'(R:B)$.
Let $\sigma_{RB}\in \mathrm{PPT}'(R:B)$ and define
\begin{align}
\widetilde{\sigma}_{RB}\coloneqq T_{O(d)}[\sigma_{RB}]
=\int_{O(d)} (O\otimes O)\sigma_{RB}(O\otimes O)^Td\mu(O).
\end{align}
Since each integrand is positive semidefinite and the set of positive semidefinite operators is convex,
we have $\widetilde{\sigma}_{RB}\geq 0$. Next, because
\begin{align}
\bigl((O\otimes O)\sigma_{RB}(O\otimes O)^T\bigr)^{T_B}
=(O\otimes O)\sigma_{RB}^{T_B}(O\otimes O)^T
\end{align} we have
\begin{align}
\widetilde{\sigma}_{RB}^{T_B}
=\int_{O(d)} (O\otimes O)\sigma_{RB}^{T_B}(O\otimes O)^Td\mu(O).
\end{align}
Using convexity of the trace norm and its invariance under unitary conjugation,
\begin{align*}
\|\widetilde{\sigma}_{RB}^{T_B}\|_1
&\leq \int_{O(d)}
\left\|(O\otimes O)\sigma_{RB}^{T_B}(O\otimes O)^T\right\|_1d\mu(O) \\
&= \int_{O(d)} \|\sigma_{RB}^{T_B}\|_1d\mu(O) \\
&= \|\sigma_{RB}^{T_B}\|_1 \leq 1.
\end{align*}
Hence $\widetilde{\sigma}_{RB}\in \mathrm{PPT}'(R:B)$. Now let $\rho_{RB}$ be $O\otimes O$-invariant. Since $\cT_{O(d)}$ is a CPTP map, by the data-processing inequality
\begin{align}
D\left(T_{O(d)}[\rho_{RB}]\middle\|T_{O(d)}[\sigma_{RB}]\right)
\leq D(\rho_{RB}\|\sigma_{RB}).
\end{align}
But $T_{O(d)}[\rho_{RB}]=\rho_{RB}$ by invariance, so $D\left(\rho_{RB}\middle\|T_{O(d)}[\sigma_{RB}]\right)\leq D(\rho_{RB}\|\sigma_{RB}).$
Thus the twirl of a feasible $\sigma_{RB}\in \mathrm{PPT}'(R:B)$ is again feasible, with no larger objective value, and we may restrict the infimum in $\cR(R;B)_\rho$ to $O\otimes O$-invariant positive operators.
\end{proof}

\begin{proposition}\label{prop:brauer-rains-choi}
Let $\Phi$ be a Brauer channel.
The supremum in $\cR(\Phi)$ is attained by a maximally entangled input, and $\cR(\Phi) = \cR(R;B)_{\omega(\Phi)}$ with $
\omega(\Phi)=\frac{1}{d}J(\Phi).$
\end{proposition}

\begin{proof}
Define
\begin{align}
f(\rho_A)\coloneqq \cR(R;B)_{(\id_R\otimes \Phi)(\phi^\rho_{RA})},
\end{align}
where $\phi^\rho_{RA}$ is any purification of $\rho_A$.
By \cite[Proposition 1]{Khatri_2020}, the function $f$ is concave in $\rho_A$. Let $\rho_A$ be any state, and let $\phi^\rho_{RA}$ be a purification of $\rho_A$.
A purification of the conjugated state $O\rho_A O^T$ is obtained as
\begin{align}
\phi^{O\rho_A O^T}_{RA}
\coloneqq
(I_R\otimes O_A)\phi^\rho_{RA}(I_R\otimes O_A)^T .
\end{align}
Taking the partial trace over $R$ gives
\begin{align}
\tr_R\left[\phi^{O\rho_A O^T}_{RA}\right]
=
O_A\tr_R[\phi^\rho_{RA}]O_A^T
=
O_A\rho_A O_A^T,
\end{align}
so this is indeed a purification of $O\rho_A O^T$. Let $\omega_{RB}\coloneqq (\id_R\otimes \Phi)(\phi^\rho_{RA}).$
The covariance relation
$\Phi(O_A X O_A^T)=O_B \Phi(X) O_B^T$
implies that
\begin{align}
(\id_R\otimes \Phi)(\phi^{O\rho_A O^T}_{RA})
=
(I_R\otimes O_B)\omega_{RB}(I_R\otimes O_B)^T.
\end{align}
Because the Rains relative entropy is invariant under local unitary conjugation,
\begin{align}
\cR(R;B)_{(\id_R\otimes \Phi)(\phi^{O\rho_A O^T}_{RA})}
=
\cR(R;B)_{\omega_{RB}}.
\end{align}
Therefore $f(O\rho_A O^T)=f(\rho_A)$
for all $O\in O(d).$ Now average $\rho_A$ over the orthogonal group $\overline{\rho}_A\coloneqq \int_{O(d)} O\rho_A O^Td\mu(O).$ By Schur's lemma, $\overline{\rho}_A=\frac{I_A}{d}.$
Using concavity of $f$ and the invariance established above,
\begin{align*}
f\left(\frac{I_A}{d}\right)
&= f\left(\int_{O(d)} O\rho_A O^Td\mu(O)\right) \\
&\geq \int_{O(d)} f(O\rho_A O^T)d\mu(O) \\
&= f(\rho_A).
\end{align*}
This shows that $f$ is maximized at the maximally mixed input $\rho_A=I_A/d$, and since every purification of $I_A/d$ is maximally entangled, the supremum in $\cR(\Phi)$ is attained by a maximally entangled input.
For the normalized Choi state $\omega(\Phi)=(\id_R\otimes \Phi)(\phi^+_{RA})=\frac{1}{d}J(\Phi),$
we therefore obtain
$\cR(\Phi)=\cR(R;B)_{\omega(\Phi)}.$
\end{proof}
We now recall the three $O\otimes O$-invariant orthogonal projectors $\Pi_{\varnothing},\Pi_+,\Pi_{-}$ on
$\mathbb C^d\otimes \mathbb C^d$ defined in \eqref{eq:O-invariant-projectors}, which have the ranks
\begin{align}
\tr\Pi_{\varnothing} = 1,
\qquad
\tr\Pi_+ =  \frac{d(d+1)}{2}-1 \eqqcolon r_+,
\qquad
\tr\Pi_- = \frac{d(d-1)}{2} \eqqcolon r_-.
\end{align}

\begin{corollary}\label{cor:brauer-rains-3var}
Let $\Phi_{x,y}$ be a Brauer channel with Choi operator $J(\Phi) = x\Pi_{\varnothing}+y\Pi_+ + z\Pi_-$ as in \eqref{eq:brauer-choi-state}.
Then $\cR(\Phi)=\cR(R;B)_{\omega(\Phi)}$ equals
\begin{align}
\inf_{\substack{s_\varnothing,s_+,s_-\ge 0\\ \|\sigma^{T_B}\|_1\le 1}}
\left[
\frac{x}{d}\log\frac{x/d}{s_\varnothing}
+\frac{r_+y}{d}\log\frac{y/d}{s_+}
+\frac{r_-z}{d}\log\frac{z/d}{s_-}
\right],
\end{align}
where $\sigma\coloneqq s_\varnothing\Pi_{\varnothing}+s_+\Pi_+ + s_-\Pi_-$ and \begin{align}
\|\sigma^{T_B}\|_1
=
r_+\lambda_+
+r_-|\lambda_-|
+|\lambda_\varnothing|,
\end{align}
with
\begin{align}
\lambda_+=\frac{(d-2)s_++d s_-+2s_\varnothing}{2d}\ \ge 0,
\end{align}
\begin{align}
\lambda_-=\frac{(d+2)s_++d s_--2s_\varnothing}{2d},
\end{align}
\begin{align}
\lambda_\varnothing=\frac{(d^2+d-2)s_+-d(d-1)s_-+2s_\varnothing}{2d}.
\end{align}

\end{corollary}

\begin{proof}
    For the constraint, we compute the partial transposes of the projectors,
\begin{align*}
\Pi_{\varnothing}^{T_B}&=\frac{F}{d}, &
\Pi_-^{T_B}&=\frac{I-F^{T_B}}{2}, &
\Pi_+^{T_B}&=\frac{I+F^{T_B}}{2}-\frac{F}{d},
\end{align*}
which gives
\begin{align}
\sigma^{T_B}=\frac{s_++s_-}{2}I + \frac{s_+-s_-}{2}F^{T_B} + \frac{s_\varnothing-s_+}{d}F.
\end{align}
Since the operators $(I,F,F^{T_B})$ act by scalars on each of the three invariant subspaces $\Pi_-,\Pi_+,\Pi_{\varnothing}$, this yields the eigenvalues $\lambda_-,\lambda_+,\lambda_\varnothing$ as stated, with multiplicities $r_-,r_+,1$, and therefore the trace norm formula for $\|\sigma^{T_B}\|_1$.
\end{proof}

Thus, the channel Rains information of a Brauer channel reduces to a convex optimization over the three coefficients of an $O(d)$-invariant operator and we use this reduction to evaluate the Rains upper bound numerically in \Cref{fig:qcap-comparison}.

\subsection{Bound from distillable entanglement}\label{subsec:distillable-ent-qcap-ub}
In this subsection we bound the quantum capacity of Brauer channels by the one-way distillable entanglement of their Choi states, and then bound the latter using a convex-roof construction from \cite{leditzky2017useful}.
For any channel $\cN$, Alice can send halves of maximally entangled states through $\cN$ and thereby share copies of the normalized Choi state $\tau_\cN\coloneqq\frac{1}{d}J(\cN)$ with Bob.
Distilling maximally entangled states from these copies with local operations and forward classical communication, and then using them for teleportation, shows that the quantum capacity of $\cN$ is at least the one-way distillable entanglement of $\tau_\cN$, since forward classical communication does not increase the quantum capacity \cite{bennett1996mixed,barnum2000capacities}.
If $\cN$ is teleportation-simulable with resource state $\tau_\cN$, the converse inequality also holds, because every use of $\cN$ in a coding scheme can be replaced by teleportation through a copy of $\tau_\cN$, which turns the coding scheme into a one-way entanglement distillation protocol for $\tau_\cN$ \cite{bennett1996mixed,pirandola2017fundamental}.
Every channel that is covariant with respect to an irreducible representation is teleportation-simulable in this sense \cite{wilde2018entanglement}, so for every Brauer channel the quantum capacity equals the one-way distillable entanglement of $\tau_\cN$.

The one-way distillable entanglement is itself difficult to compute.
The work \cite{leditzky2017useful} gives an upper bound $E_{DA}$ on the one-way distillable entanglement as a convex roof over degradable and antidegradable states, which we define below.
Together with the above, this gives $Q(\cN)\leq E_{DA}(\tau_\cN)$ for every Brauer channel, and we use the orthogonal covariance to reduce $E_{DA}(\tau_\cN)$ to a convex roof over the two invariants $(f,b)$.

\begin{definition}
Let $\rho_{AB}$ be a bipartite state and let $\rho_{ABE}$ be a purification.
The state $\rho_{AB}$ is \emph{degradable} if there exists a CPTP map $\mathcal D\colon B\to E$ such that
$\rho_{AE}=(\mathrm{id}_A\otimes\mathcal D)(\rho_{AB}).$
The state $\rho_{AB}$ is \emph{antidegradable} if there exists a CPTP map $\mathcal A\colon E\to B$ such that
$\rho_{AB}=(\mathrm{id}_A\otimes\mathcal A)(\rho_{AE}).$
Write $\mathrm{DEG}$ for the set of degradable states and $\ADG$ for the set of antidegradable states.
\end{definition}
These definitions are the adaptation of degradability and antidegradability of channels to bipartite states \cite{smith2008quantum,leditzky2017useful}.
If $\rho_{AB}=(\id_A\otimes\cN)(\psi_{AA'})$ for a pure state $\psi_{AA'}$ whose marginal on $A$ has full rank, then $\rho_{AB}$ is degradable (antidegradable) if and only if the channel $\cN$ is degradable (antidegradable).

\begin{definition}
Define the function $\varphi$ on $\mathrm{DEG}\cup \ADG$ by
\begin{align}
\varphi(\omega_{AB}) \coloneqq
\begin{cases}
I(A\rangle B)_{\omega} & \text{if }\omega_{AB}\in \mathrm{DEG},\\
0 & \text{if }\omega_{AB}\in \ADG.
\end{cases}
\end{align}
Define its convex roof extension $\widehat\varphi$ to all bipartite states by
\begin{equation}\label{eq:DE-convex-roof}
\widehat\varphi(\rho_{AB})
\coloneqq \inf\left\{\sum\nolimits_i p_i\varphi(\omega^i_{AB})
:\ \rho_{AB}=\sum\nolimits_i p_i\omega^i_{AB},\ \omega^i_{AB}\in \mathrm{DEG}\cup \ADG \right\}.
\end{equation}
Define
$E_{DA}(\rho_{AB}) \coloneqq  \widehat\varphi(\rho_{AB}).$
\end{definition}Then $E_{DA}$ is an upper bound for the one-way distillable entanglement \cite[Theorem 2.8]{leditzky2017useful}.
\begin{theorem}[\cite{vollbrechtwerner}]\label{thm: vollbrechtwerner}
Let $K$ be a compact convex set, let $M\subseteq K$, let $G$ be a compact group acting affinely on $K$,
and let $\varphi\colon M\to\mathbb R\cup\{+\infty\}$ satisfy
\begin{align}
G\cdot M\subseteq M,\qquad \varphi(g\cdot x)=\varphi(x)\ \text{for all }g\in G,\ x\in M.
\end{align}
Let $T_G\colon K\to K$ be the twirl map, and for $x\in T_G(K)$ define $\varphi_G(x)\coloneqq \inf\{\varphi(y):y\in M,\ T_G(y)=x\}.$
Then for all $x\in T_G(K)$,
\begin{align}
\widehat\varphi(x)=\widehat{\varphi_G}(x),
\end{align}
where the right-hand side is the convex roof of $\varphi_G$ restricted to the invariant set $T_G(K)$.
\end{theorem}

We apply \Cref{thm: vollbrechtwerner} with $K = \cD(\C^d \otimes \C^d)$, $G = O(d)$ acting by $O \cdot \rho = (O \otimes O)\rho(O \otimes O)^T$, $M = \DEG \cup \ADG$, and $\varphi$ as above. We verify the two hypotheses. If $\rho_{AB}$ is degradable with degrading map $\cD$, then $O \cdot \rho$ is degradable with degrading map $\cD' = \cD(O^\dagger \cdot O)$, since 
\begin{align}
	(\id_A \otimes \cD')(O \cdot \rho) = (O \otimes \one_E)\rho_{AE}(O^\dagger \otimes \one_E) = (O \cdot \rho)_{AE}.
\end{align}
The argument for antidegradability is identical with $B$ and $E$ exchanged. Thus $G \cdot M \subseteq M$. On antidegradable states both sides of the desired equality $\varphi(O \cdot \rho) = \varphi(\rho)$ are $0$. On degradable states both sides equal $I(A\rangle B)$, which is invariant under local unitaries.
The $O(d)$-twirl maps any $\rho_{AB}$ to an $O \otimes O$-invariant state. In analogy with \eqref{eq:invariant-scalars}, we define for a bipartite state $\rho$ on $\C^d\otimes\C^d$ the invariants
\begin{align}
f(\rho) = \tr(F\rho), \qquad b(\rho) = \bra{\phi^+}\rho\ket{\phi^+}.
\end{align}
Then the normalized Choi state $\tau_{f,b}=J(\Phi_{f,b})/d$ of a Brauer channel $\Phi_{f,b}$ satisfies $f(\tau_{f,b})=f$ and $b(\tau_{f,b})=b$. These quantities are $O(d)$-invariant, since $(O \otimes O)\ket{\phi^+} = \ket{\phi^+}$ and $F$ commutes with $O \otimes O$. For $d\geq2$, the invariant states are parametrized by the same triangle as in \Cref{thm:cptp-region-brauer},
\begin{align}
\Omega_d
=\left\{(f,b):b\geq0,\ 2b-1\leq f\leq 1\right\}
=\conv\{(-1,0),(1,0),(1,1)\}.
\end{align}
Let $\Omega_d^{\ADG}$ be the subset corresponding to antidegradable Brauer channels. For $d\geq3$, it is the region described in \Cref{subsec:antidegradability}.

\begin{definition}\label{def:phiG-brauer}
For $(f,b) \in \Omega_d$, define
\begin{align}
\varphi_{O(d)}(f,b) \coloneqq  \inf\bigl\{\varphi(\rho) : \rho \in \DEG \cup \ADG,\ f(\rho) = f,\ b(\rho) = b\bigr\}.
\end{align}
\end{definition}

\begin{theorem}\label{thm:EDA-brauer-reduction}
For a Brauer channel $\Phi_{f,b}$ with normalized Choi state $\tau_{f,b}=J(\Phi_{f,b})/d$,
\begin{equation}\label{eq:Q-brauer-EDA-bound}
Q(\Phi_{f,b}) \leq E_{DA}(\tau_{f,b}) = \conv_{\Omega_d} \varphi_{O(d)}(f,b),
\end{equation}
where $\conv_{\Omega_d} g(v) \coloneqq  \inf\bigl\{\sum_i p_i g(v_i) : v = \sum_i p_i v_i, v_i \in \Omega_d, p_i \geq 0, \sum_i p_i = 1\bigr\}$ for a function $g$ on $\Omega_d$.
\end{theorem}

\begin{proof}
The hypotheses of the Vollbrecht-Werner theorem are verified above. The invariant set is parametrized by $(f,b)$ over the convex polygon $\Omega_d$, so the convex roof on the invariant set equals $\conv_{\Omega_d}\varphi_{O(d)}$.
\end{proof}

The function $\varphi_{O(d)}$ vanishes on $\Omega_d^{\ADG}$, since the normalized Choi state of an antidegradable channel contributes $\varphi=0$, while degradable states contribute $I(A\rangle B)\geq0$. Conversely, twirling an antidegradable state preserves antidegradability and its invariants. Thus, outside $\Omega_d^{\ADG}$, no antidegradable state achieves the given invariants, so only degradable states contribute:
\begin{equation}\label{eq:phiG-summary}
\varphi_{O(d)}(f,b) =
\begin{cases}
0 & (f,b) \in \Omega_d^{\ADG}, \\[6pt]
\displaystyle\inf_{\substack{\rho \in \DEG \\ f(\rho) = f \\ b(\rho) = b}} I(A\rangle B)_\rho & (f,b) \in \Omega_d \setminus \Omega_d^{\ADG}.
\end{cases}
\end{equation}
The infimum is over a nonempty set because every pure state is degradable, and pure states achieve all parameter values in $\Omega_d$. Moreover, $\conv_{\Omega_d}\varphi_{O(d)}$ is at most the entanglement of formation
\begin{align}
E_F(\rho_{AB})\coloneqq\inf\left\{\sum\nolimits_ip_iS(\psi^i_B):\ \rho_{AB}=\sum\nolimits_ip_i\psi^i_{AB},\ \psi^i_{AB}\text{ pure}\right\}
\end{align}
of $\tau_{f,b}$, which is itself an upper bound on the distillable entanglement, so the bound $E_{DA}$ is never weaker than $E_F$.
To see this, let $\psi_{AB}$ be a pure state. Its purification is $\psi_{AB}\otimes|0\rangle\langle0|_E$, so $\psi_{AE}=\psi_A\otimes|0\rangle\langle0|_E$ is obtained from $\psi_{AB}$ by the channel $X\mapsto\tr(X)|0\rangle\langle0|_E$ on $B$.
Hence $\psi_{AB}$ is degradable with $\varphi(\psi_{AB})=I(A\rangle B)_\psi=S(\psi_B)$, and if $\psi_{AB}$ is also antidegradable, then it is a product state and both cases in the definition of $\varphi$ give $0$.
For every decomposition $\tau_{f,b}=\sum_ip_i\psi^i_{AB}$ into pure states we therefore have $E_{DA}(\tau_{f,b})\leq\sum_ip_iS(\psi^i_B)$, and taking the infimum over these decompositions gives $\conv_{\Omega_d}\varphi_{O(d)}=E_{DA}(\tau_{f,b})\leq E_F(\tau_{f,b})$ by \Cref{thm:EDA-brauer-reduction}.

For $(f,b) \notin \Omega_d^{\ADG}$, computing $\varphi_{O(d)}$ requires solving
\begin{align}
\inf\bigl\{I(A\rangle B)_\rho : \rho \in \DEG, f(\rho) = f, b(\rho) = b\bigr\},
\end{align}
which is non-convex since $\DEG$ is not convex. For $d=2$, every two-qubit state of rank at most two is either degradable or antidegradable.
Indeed, such a state has a purification with a two-dimensional environment, so it corresponds to a qubit channel with two Kraus operators, and these channels are either degradable or antidegradable \cite{wolf2007quantum}.
Since degradable states satisfy $I(A\rangle B)\geq0$ and antidegradable states satisfy $I(A\rangle B)\leq0$ by data processing, every such state $\omega$ satisfies $\varphi(\omega)=\max\{I(A\rangle B)_\omega,0\}$.
Given this, restricting the convex roof to decompositions into states of rank at most two therefore gives an upper bound on $E_{DA}$ that is an optimization over rank-two states.
Such a decomposition into rank-two states is easily achieved by starting from a pure-state decomposition and grouping pairs of states together. 

To obtain a computable upper bound on $E_{DA}$, we restrict the convex roof to two explicit families of degradable states, the Choi states of multilevel amplitude damping channels and of a qutrit dephasing channel, which we introduce first.

\begin{definition}\label{def:mad-set}
Let $\MAD \subset \DEG$ denote the set of normalized Choi states of degradable multilevel
amplitude damping channels \cite{chessa2021mad,chessa2023resonant}, i.e.\ channels with Kraus operators
$K_0 = \ketbra{0}{0} + \sum_{j=1}^{d-1}\sqrt{r_j}\,\ketbra{j}{j}$ and
$K_j = \sqrt{1-r_j}\,\ketbra{0}{j}$ with $r_j \in [\tfrac12,1]$.
\end{definition}

Let $\zeta = e^{\frac{2 \pi i}{3}}$ and $Z = \diag(1,\zeta,\zeta^2).$ For $\kappa \in [0,1]$, consider the qutrit dephasing channel

\begin{align}\cD_{\kappa}(X) = \kappa X +\frac{(1-\kappa)}{2} (ZXZ^\dagger + Z^\dagger X Z).\end{align} This is a special case of the generalized dephasing channels when $d = 3$ \cite{devetak2005capacity}.
The normalized Choi state is
\begin{align}\omega_{\kappa} = \frac{3\kappa-1}{2} | \phi_3^+\rangle\langle\phi_3^+|+ \frac{1-\kappa}{2} \sum_{j= 0}^2 \ket{jj}\bra{jj}, \quad |\phi_3^+\rangle = \frac{1}{\sqrt3} \sum_{j = 0}^2 \ket{jj}.\end{align} The action of the channel leaves diagonal entries of the input unchanged and multiplies off-diagonal entries by $\frac{3\kappa - 1}{2}$.
Since $F_{AB}\ket{jj} = \ket{jj},$ its invariants are $f = \tr(F_{AB}\omega_\kappa) = 1$ and $b= \langle \phi_3^+ | \omega_{\kappa} | \phi_3^+\rangle = {\kappa}.$
Moreover $\tr_A(\omega_\kappa) = I_B/3,$ and the eigenvalues of $\omega_{\kappa}$ are $\kappa, \frac{1-\kappa}{2}, \frac{1-\kappa}{2}$.

Define
\begin{align}|e_j\rangle=\sqrt{\kappa}|0\rangle+
\sqrt{(1-\kappa)/2}\bigl(\zeta^j|1\rangle+\zeta^{-j}|2\rangle\bigr).\end{align}
The isometry $V|j\rangle=|j\rangle_B|e_j\rangle_E$ is a Stinespring isometry for the channel $\cD_{\kappa},$ with complementary channel
\begin{align}\mathcal D_{\kappa}^c(X)=\sum_{j=0}^2\langle j|X|j\rangle
|e_j\rangle\langle e_j|.\end{align} These channels are known to be degradable \cite{devetak2005capacity}.
Thus $\omega_{\kappa}$ is degradable, with coherent information
\begin{align}I(A\rangle B)_{\omega_{\kappa}} = S((\omega_{\kappa})_B) - S(\omega_{\kappa}) = \log_2 3 - h_2(\kappa) - (1-\kappa),\end{align} where $h_2(\kappa)$ is the binary entropy function. The orthogonal twirl of $\omega_{\kappa}$ is the Brauer state $\rho_{1,\kappa}.$ Thus by the convex roof $E_{DA}(\rho_{1,\kappa}) \leq \log_2 3 - h_2(\kappa) - (1-\kappa).$

\begin{figure}[t]
    \centering
    \includegraphics[width=0.70\linewidth,height=0.65\textheight,keepaspectratio]{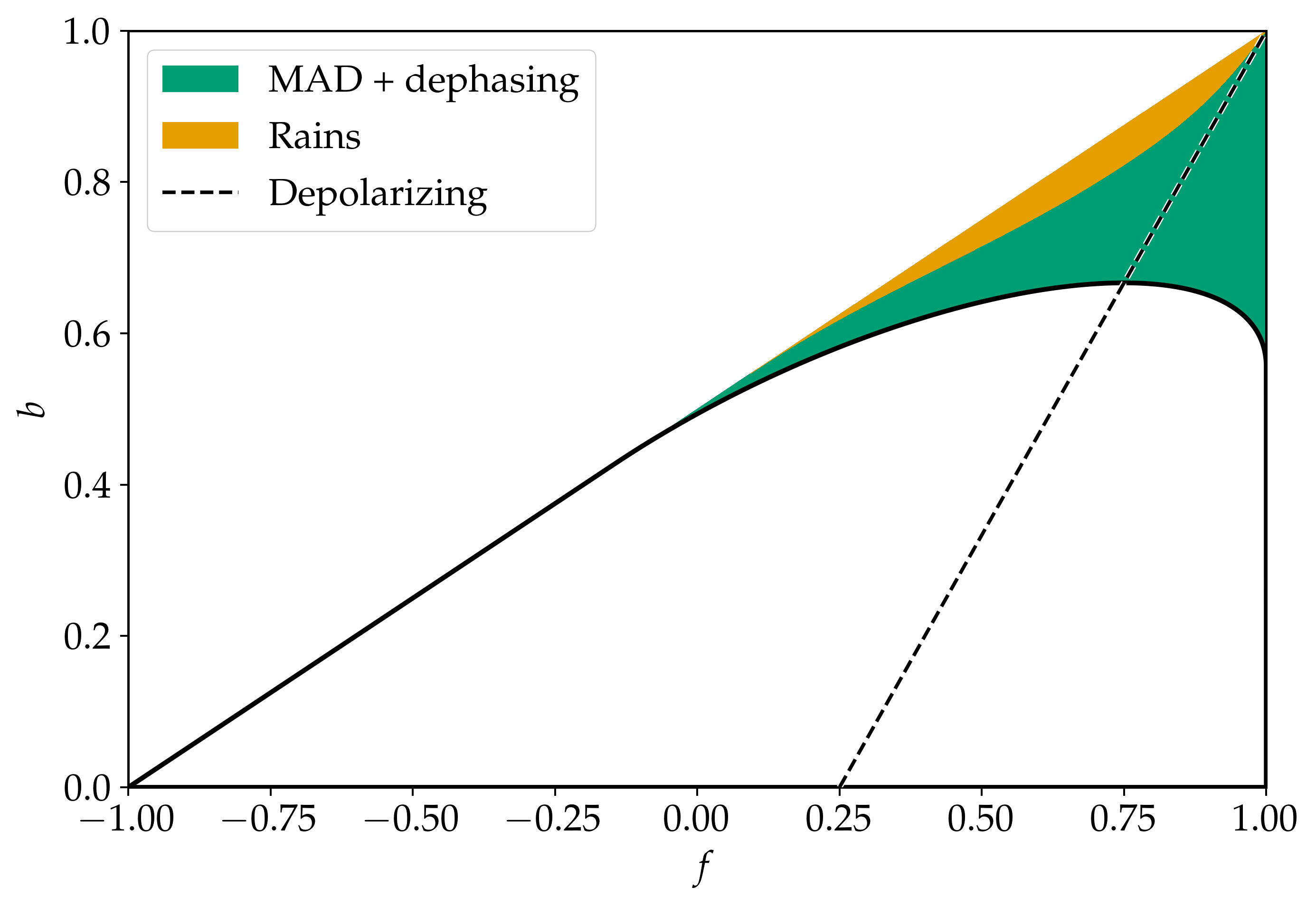}
    \caption{Comparison of the Rains information bound and the partial convex-roof bound using MAD and generalized dephasing channels for qutrit Brauer channels. In the colored region, the numerical evaluation gives the smaller bound from Rains information near the hypotenuse and from the partial convex roof elsewhere. The black curve bounds the antidegradable region, where the quantum capacity is zero. We also note that there is a small region in the top-right corner of the triangle around the point $(f,b)=(1,1)$ marking the identity channel, in which Brauer channels are \emph{low-noise channels} in the sense of \cite{leditzky2018low}.
    In this region, the quantum capacity is approximately given by the coherent information determined in \Cref{brauer:subsec:qcap-triangle-one-copy}.
    }
\label{fig:qcap-comparison}
\end{figure}

We now define the partial convex roof with respect to a set $S$:
\begin{equation}\label{eq:DE-partial-convex-roof}
\widehat\varphi_{S}(\rho_{AB})
\coloneqq \inf\left\{\sum_i p_i\varphi(\omega^i_{AB})
:\ \rho_{AB}=\sum_i p_i\omega^i_{AB},\ \omega^i_{AB}\in (O(d) \cdot S)\cup \ADG \right\}.
\end{equation}

where $O(d)\cdot S \coloneqq \{(O\otimes O)\,\omega\,(O\otimes O)^T
: O \in O(d),\ \omega \in S\}$. For the qutrit comparison below, we choose $S$ to be the set of normalized Choi states of MAD channels and the generalized dephasing channels defined above. The infimum over a subset is never smaller than the infimum over the original set, so it follows that $Q(\Phi_{f,b}) \leq E_{DA}(\tau_{\Phi_{f,b}}) \leq
\widehat\varphi_S(\tau_{\Phi_{f,b}})$. This restricted optimization gives a computable upper bound. We compare its numerical evaluation with the Rains information bound in \Cref{fig:qcap-comparison}, without claiming to solve the full optimization defining $E_{DA}$.

\section{Brauer channels with zero private and quantum capacity}
\label{sec:zero-capacity}

A longstanding open problem \cite{smith-smolin-incapacity} in quantum information theory has been to find an example of a channel that is neither PPT nor antidegradable but has zero quantum capacity.
This was recently resolved by Zhu and Wang \cite{zhu2026quantum}, who showed that a specific qutrit Brauer channel is dominated by its complementary channel in the complete relative-entropy order defined below, which implies that its quantum and private capacities vanish, although the channel is neither PPT nor antidegradable.
Hirche \cite{hirche2026quantum} subsequently showed that the set of channels satisfying this criterion is closed under convex mixtures, and determined which members of the noisy Werner-Holevo family containing the example of Zhu and Wang have zero private capacity.
In this section we review these results and apply them to Brauer channels, which gives a two-parameter region of qutrit Brauer channels with zero quantum and private capacity beyond the antidegradable region.

If $\cM: \cL(\cH_A) \to \cL(\cH_B)$ and $\cN:\cL(\cH_A) \to \cL(\cH_C)$ are channels with the same input space and possibly different output spaces, then we say $\cM \succeq_{\mathrm{cRE}} \cN$ if for every reference system $R$ and all $\rho_{RA}, \sigma_{RA} \in \cD(\cH_R \otimes \cH_A)$ satisfying $\supp \rho_{RA} \subseteq \supp \sigma_{RA}$,
\begin{equation}\label{eq:complete-relative-entropy-order}
    D(\cM_R(\rho) || \cM_R(\sigma)) \geq D(\cN_R(\rho) || \cN_R(\sigma)),
\end{equation}
with $\cM_R \coloneqq \id_R \otimes \cM$ and $\cN_R \coloneqq \id_R \otimes \cN.$
By \cite[Theorem~3.2]{hirche2026quantum}, this order is equivalent to the complete less-noisy order of \cite{Hirche2022contraction}.

Recall that the private capacity of a channel $\cN$ is $P(\cN)=\lim_{n\to\infty}\frac1n P^{(1)}(\cN^{\otimes n})$ \cite{devetak2005private}.
Here, $P^{(1)}(\cN)$ is the supremum over all ensembles $(p_i,\rho_i)_i$ of input states of the difference between the Holevo information of the output ensemble $(p_i,\cN(\rho_i))_i$ and that of the ensemble $(p_i,\cN^c(\rho_i))_i$ received by the environment.
It satisfies $Q(\cN)\leq P(\cN)$.
The following capacity consequence is standard for channels that are dominated by their complement in this order \cite{watanabe,Hirche2022contraction}, and we state it in the form given by Zhu and Wang \cite[Corollary~S1]{zhu2026quantum}.

\begin{corollary}[{\cite[Corollary~S1]{zhu2026quantum}}]\label{cor:anti-less-noisy-zero-capacity}
    If $\cN^c \succeq_{\mathrm{cRE}} \cN$ for a channel $\cN$, then for every $n \geq 1$,
    \begin{align}P^{(1)}(\cN^{\otimes n}) = Q^{(1)}(\cN^{\otimes n}) = 0\end{align} and so $P(\cN) = Q(\cN) = 0.$
\end{corollary}

Zhu and Wang verify the hypothesis of \Cref{cor:anti-less-noisy-zero-capacity} for their qutrit channel by constructing a reconstruction of every receiver observable from the environment that is unbiased and has no larger variance, for arbitrary reference systems, which they call complete observable shadowing \cite{zhu2026quantum}.
Hirche \cite[Theorem~3.2]{hirche2026quantum} places this criterion in a hierarchy of channel orders, in which physical postprocessing implies domination in a complete order based on measured $\chi^2$ divergences, and the latter implies the complete relative-entropy order \eqref{eq:complete-relative-entropy-order}.
He also shows that domination of a channel by its complement in the complete measured-$\chi^2$ order is preserved under convex mixtures \cite[Proposition~3.3]{hirche2026quantum}.
The same argument applies to the complete relative-entropy order, which gives the following statement, whose proof we include for completeness.

\begin{proposition}[{cf.~\cite[Proposition~3.3]{hirche2026quantum}}]
\label{prop:anti-less-noisy-convex}
Fix input and output systems $A$ and $B$. The set \begin{align}\mathfrak C_{A\to B}= \left\{
\cN_{A\to B}:
\cN^c\succeq_{\mathrm{cRE}}\cN
\right\}\end{align}
is convex. It contains every antidegradable channel.
\end{proposition}

\begin{proof}
Let $\cN_0,\cN_1\in\mathfrak C_{A\to B}$ and let
$\cN=t\cN_0+(1-t)\cN_1$, where $0\leq t\leq1$. We want to show that $\cN \in \mathfrak C_{A \to B}.$ Choose Stinespring
isometries $V_i:A\to B\otimes E_i$ for $\cN_i$. Let $E=E_0\oplus E_1$, and let
$\iota_i\colon E_i\hookrightarrow E$ be the isometric embeddings of $E_0$ and $E_1$ as orthogonal subspaces of $E$. Define
\begin{align}
V=\sqrt{t}\,(\one_B\otimes\iota_0)V_0 + \sqrt{1-t}\,(\one_B\otimes\iota_1)V_1.
\end{align}

Then $V$ is a Stinespring isometry for $\cN$. Let $P_i$ denote the orthogonal projection of $E$ onto $E_i$, and let
\begin{align}\cD_E(X)=P_0XP_0+P_1XP_1\end{align}
be the dephasing channel with respect to the decomposition $E=E_0\oplus E_1$.
Thus $\cD_E$ removes the off-diagonal blocks between $E_0$ and
$E_1$. Indeed, writing
$\widehat V_i=(I_B\otimes\iota_i)V_i$, the complementary output has
the block form
\begin{align}\cN^c(X)=
\begin{pmatrix}
t\cN_0^c(X) &
\sqrt{t(1-t)}\,\tr_B(\widehat V_0X\widehat V_1^\dagger)\\
\sqrt{t(1-t)}\,\tr_B(\widehat V_1X\widehat V_0^\dagger) &
(1-t)\cN_1^c(X)
\end{pmatrix}
\end{align}
relative to $E_0\oplus E_1$. Applying $\cD_E$ removes the two
off-diagonal blocks, and therefore
\begin{align}
\cD_E\circ\cN^c =
t\cN_0^c\oplus(1-t)\cN_1^c.
\end{align}
Let $R$ be any reference system, and let $\rho_{RA},\sigma_{RA}$
satisfy the support condition in
\eqref{eq:complete-relative-entropy-order}. Data processing under
$\cD_E$, additivity of relative entropy on direct sums, the
assumptions on $\cN_0$ and $\cN_1$, and joint convexity give
\begin{align}
D\left(\cN_R^c(\rho)\middle\|\cN_R^c(\sigma)\right)
&\geq
tD\left(\cN_{0,R}^c(\rho)\middle\|
        \cN_{0,R}^c(\sigma)\right)+
(1-t)D\left(\cN_{1,R}^c(\rho)\middle\|
        \cN_{1,R}^c(\sigma)\right)
\\
&\geq
tD\left(\cN_{0,R}(\rho)\middle\|
        \cN_{0,R}(\sigma)\right)
+
(1-t)D\left(\cN_{1,R}(\rho)\middle\|
        \cN_{1,R}(\sigma)\right)
\\
&\geq
D\left(\cN_R(\rho)\middle\|\cN_R(\sigma)\right).
\end{align}
Thus $\cN^c\succeq_{\mathrm{cRE}}\cN$.

If $\cN$ is antidegradable, there is a channel $\cA$ such that
$\cN=\cA\circ\cN^c$. The data-processing inequality immediately
gives $\cN^c\succeq_{\mathrm{cRE}}\cN$.
\end{proof}

We now apply this observation to qutrit Brauer channels. Consider the
noisy Werner-Holevo family
\begin{equation}\label{eq:noisy-wh}
\Lambda_x(X) = (1-x)X +
\frac{x}{2}
\left(
\tr(X)I-X^T
\right),
\qquad
0\leq x\leq1.
\end{equation}
This is a Brauer channel with $p=1-x, q=-\frac{x}{2}$ in the $(p,q)$ parametrization, and $(f,b)=(1-2x,1-x)$ in the $(f,b)$ parametrization.
Thus the family lies on the hypotenuse $b=(1+f)/2$ of the qutrit
Brauer triangle.

The channel studied by Zhu and Wang in \cite{zhu2026quantum} is the point $x=1/2$,
\begin{equation}
\Lambda_{1/2}(X) = \frac12X + \frac14
\left(
\tr(X)I-X^T
\right),
\label{eq:zhu-wang-channel}
\end{equation}
corresponding to
\begin{align}
(p,q)
=
\left(\frac12,-\frac14\right),
\qquad
(f,b)
=
\left(0,\frac12\right).
\end{align}
Zhu and Wang \cite[Theorem~S13]{zhu2026quantum} prove that
$\Lambda_{1/2}^c\succeq_{\mathrm{cRE}}\Lambda_{1/2}$.
Hirche \cite[Theorem~5.1]{hirche2026quantum} determined the members of the family \eqref{eq:noisy-wh} with zero private capacity: the private capacity of $\Lambda_x$ vanishes for $x\geq1/2$, the channel $\Lambda_x$ is antidegradable for $x\geq4/7$, and every $\Lambda_x$ is NPT.
For $x\geq1/2$, the proof in \cite{hirche2026quantum} writes $\Lambda_x=2(1-x)\Lambda_{1/2}+(2x-1)\Lambda_1$ and applies the closure under convex mixtures.
In particular, the channels $\Lambda_x$ with $1/2\leq x<4/7$ have zero private capacity, and hence zero quantum capacity, but are neither PPT nor antidegradable.

Let $\mathsf{AD}_3$ denote the set of antidegradable qutrit Brauer
channels, identified with its region in the $(f,b)$ plane.
Combining \Cref{prop:anti-less-noisy-convex} with the result of Zhu and Wang gives the following two-parameter region of qutrit Brauer channels with zero quantum and private capacity.
The same conclusion also follows from \cite[Proposition~3.3 and Theorem~5.1]{hirche2026quantum}, since antidegradable channels and $\Lambda_{1/2}$ are dominated by their complements in the complete measured-$\chi^2$ order, which implies the complete relative-entropy order.
The region contains the segment $1/2\leq x\leq1$ of the noisy Werner-Holevo family and the mixtures of $\Lambda_{1/2}$ with the completely depolarizing channel considered in \cite[Example~5.3]{hirche2026quantum}.

\begin{theorem}
\label{thm:convex-zero-capacity-brauer-region}
Every channel $\cN$ in
\begin{equation}
\cR_3\coloneqq\conv\left(\mathsf{AD}_3
\cup\left\{
\Lambda_{1/2}\right\}
\right)
\label{eq:convex-zero-capacity-region}
\end{equation}
satisfies $P(\cN)=Q(\cN)=0$.
\end{theorem}

\begin{proof}
Every channel in $\mathsf{AD}_3$ belongs to
$\mathfrak C_{A\to B}$ by
Proposition~\ref{prop:anti-less-noisy-convex}, and $\Lambda_{1/2}$ belongs to this set by \cite[Theorem~S13]{zhu2026quantum}. Convexity therefore gives
$\cR_3\subseteq\mathfrak C_{A\to B}$, and
Corollary~\ref{cor:anti-less-noisy-zero-capacity} proves the claim.
\end{proof}

The region $\cR_3$ is strictly larger than the antidegradable region $\mathsf{AD}_3$, since $\Lambda_{1/2}$ is not antidegradable.
The channels in $\cR_3$ that are not antidegradable are not PPT either.
To see this, recall that a channel $\Phi$ is PPT if $J(\Phi)^{T_B}\geq 0$.
By \eqref{eq:lambda-of-JTB}, a PPT Brauer channel satisfies $t-p\geq 0$ and $t+p+dq\geq 0$, which by \eqref{eq:pq-fb} is equivalent to $b\leq 1/d$ and $f\geq 0$.
Hence a PPT Brauer channel is entanglement-breaking and therefore antidegradable (see \Cref{subsec:antidegradability}).

\section{Discussion}

In this work, we carried out an information-theoretic study of Brauer channels, the two-parameter family of quantum channels covariant under the orthogonal group $O(d)$. By identifying the full CPTP region, we showed that previously studied parametrizations capture only a proper subfamily of these channels. We derived formulas for the maximum output Schatten $\alpha$-norms and proved that the minimum output Renyi 2-entropy is additive for two channel copies across the entire CPTP region. We also proved strong additivity of the minimum output entropy for a region of Brauer channels that are neither depolarizing nor entanglement-breaking, so that the classical capacity of these channels is equal to their Holevo information. Using orthogonal covariance, we also simplified a variety of classical and quantum capacity upper bounds, including Rains information, SDP bounds, and the entanglement-assisted classical capacity, into closed-form expressions or tractable optimization problems and evaluated them numerically.

We obtain a closed-form expression for the coherent information of
weighted qudit repetition inputs through multiple copies of any Brauer
channel. For qutrits and blocklengths $2\leq n\leq15$, the numerical scan
finds two nondepolarizing regions where these inputs improve on the best
single-copy value found. A fixed fourteen-qutrit permutation-invariant state in the symmetric subspace
gives positive rates beyond the numerical one-copy threshold of the qutrit
depolarizing channel. These comparisons provide numerical evidence of
superadditivity. The single-copy optimization finds both maximally mixed inputs
and real or complex rank-two inputs, with another state in a region
near the hypotenuse of the triangle representing the CPTP region. 

We also combined the zero-capacity criterion of Zhu and Wang~\cite{zhu2026quantum} with its closure under convex mixtures~\cite{hirche2026quantum}, which gives a two-parameter region of qutrit Brauer channels that are neither PPT nor antidegradable but have zero quantum and private capacity (\Cref{thm:convex-zero-capacity-brauer-region}).
It remains open whether this region contains all qutrit Brauer channels with zero quantum capacity, and whether Brauer channels in higher dimensions admit a similar construction.

Natural extensions of this work include investigating permutation-invariant codes for the qudit depolarizing channel alongside other Brauer channels, exploring new capacity upper bounds using Riemannian optimization \cite{zhu2025geometric}, and determining whether our additivity results generalize to other Renyi $\alpha$-entropies. For the qubit depolarizing channel, it was recently shown that a bosonic Gaussian channel emerges from the action of many channel uses on symmetric subspaces, and that optimized codes for this Gaussian channel translate back into inputs with improved thresholds for positive quantum capacity \cite{ahmed2026depolarizing}.
Investigating whether a similar connection holds for Brauer channels acting on the symmetric subspace in the limit of infinitely many channel copies is left for future work.

\subsection*{\textbf{AI statement.}} 

We acknowledge the use of GPT 5.6, GPT 6 and Opus 5.5 in this work.
The strong additivity result of \Cref{subsec:brauer-moe} and \Cref{prop:anti-less-noisy-convex} were suggested by LLMs.
We checked both arguments and rewrote the statements and proofs ourselves.
All code for this work was written by LLMs and checked by the authors, and is available at \cite{github_brauer}.
We also used LLMs to check the correctness of proofs.

\subsection*{\textbf{Acknowledgments.}}

We appreciate helpful conversations with Adrian Solymos and Zolt\'{a}n Zimbor\'{a}s about the extendibility of Brauer states. 
The authors acknowledge the hospitality of the Banff International Research Station for Mathematical Innovation and Discovery in Banff, Alberta, Canada, during the workshop ``Additivity Problems in Quantum and Classical Information Theory [26w5621]'', July 12-17, 2026, during which parts of this work were discussed.
This work was supported by National Science Foundation Grants No.~2426103 and 2442410.
It also made use of the Illinois Campus Cluster, a computing resource that is operated by the Illinois Campus Cluster Program (ICCP) in conjunction with the National Center for Supercomputing Applications (NCSA) and which is supported by funds from the University of Illinois Urbana-Champaign. 

\printbibliography

\appendix
\crefalias{section}{appendix}
\crefalias{subsection}{subappendix}
\section{Equivalent parametrizations of orthogonally covariant channels}\label{app: brauer-parametrizations}

In this appendix we relate the parameters $(u,v)$ of the Brauer channels $\Phi^{u,v}$ from \cite{roofehkarimipour-wh} to the parametrizations of Brauer channels from \Cref{sec:cptp-brauer}, and we prove \Cref{thm:cptp-region-brauer}.
The channels in \eqref{eq:roofehkarimipour-WH} are
\begin{align}
\Phi^{u,v}(\rho)=(1-u-v)\rho+(u_d+v_d)\tr(\rho)I+(v_d-u_d)\rho^{\top},
\qquad u_d=\frac{u}{d-1},\quad v_d=\frac{v}{d+1}.
\end{align}
Comparing with \eqref{eq:brauer-channel-pq}, we have $\Phi^{u,v}=\Phi_{p,q}$ with
\begin{align}
p=1-u-v,\qquad q=\frac{v}{d+1}-\frac{u}{d-1},
\end{align}
and conversely
\begin{align}
u=\frac{d-1}{2d}\Big(1-p-(d+1)q\Big),\qquad
v=\frac{d+1}{2d}\Big(1-p+(d-1)q\Big).
\end{align}
Together with \eqref{eq:pq-fb}, this gives the relation between $(u,v)$ and $(f,b)$,
\begin{align}
u=\frac{1-f}{2},\qquad
v=\frac{d(d+1)(1+f-2b)}{2(d-1)(d+2)},
\end{align}
and
\begin{align}
f = 1-2u, \qquad b = 1-u - \frac{(d-1)(d+2)}{d(d+1)}\, v.
\end{align}
Recall that for a channel $\Phi$ with (unnormalized) Choi operator $J(\Phi)$ we denote the normalized Choi state as $\omega(\Phi) \coloneqq \frac{1}{d}J(\Phi).$
We also use $|\phi^+\rangle = \frac{1}{\sqrt{d}}|\psi^+\rangle$ for the normalized maximally entangled vector and $\phi^+=|\phi^+\rangle\langle\phi^+|$ for its density operator.
In terms of these, the parameters $(f,b)$ in \eqref{eq:invariant-scalars} are
\begin{equation}\label{eq:fb-def}
f= \tr(\omega(\Phi) F),\qquad b= \tr(\omega(\Phi) \phi^+),
\end{equation}
which are the parameters used in \cite{Solymos_2026}.

\subsection{CPTP region for Brauer channels}\label{app: subsec-cptp-brauer}

As stated in \Cref{thm:cptp-region-brauer}, in the $(f,b)$ coordinates the conditions 
\begin{align} b \geq 0, \quad f \leq 1, \quad f \geq 2b-1
\end{align}
characterize the CPTP region of Brauer channels.

\begin{proof}[Proof of \Cref{thm:cptp-region-brauer}]
For a compact group $G$ with unitary representations $\pi_A,\pi_B$, Proposition 2.4 of \cite{Nechita_2025} gives
\begin{align}
J(T_{\pi_A,\pi_B}(\cN))
=T_{\overline{\pi_A}\otimes\pi_B}(J(\cN)),
\end{align}
where the reference system is the first tensor factor in our Choi convention. For $G=O(d)$ with $\pi_A=\pi_B$ the defining representation, $T_{\pi_A,\pi_B}$ is the channel twirl $T_O$ of \eqref{eq:O(d)-twirl}, and since this representation is real,
\begin{align}
J(T_{O}(\cN))=T_{O\otimes O}(J(\cN)).
\end{align}
Here $T_{O}$ acts on channels, while the operator twirl is
\begin{align}
T_{O\otimes O}(J(\cN))
=\int_{O(d)}(O\otimes O)J(\cN)(O\otimes O)^\top\,dO.
\end{align}
This is the Hilbert-Schmidt orthogonal projection onto the invariant subalgebra
\begin{align}
\operatorname{End}_{O(d)}(\cH\otimes\cH)
=\left\{X\in\cL(\cH\otimes\cH):(O\otimes O)X(O\otimes O)^\top=X\text{ for all }O\in O(d) \right\}.
\end{align}
By Schur-Weyl duality, the commutant is spanned by the three orthogonal projectors $\Pi_\varnothing,\Pi_+,\Pi_-$ \cite{Nechita_2025}. Thus
\begin{align*}
J(T_{O}(\cN))
&=\sum_{i\in\{\varnothing,+,-\}}
\frac{\langle J(\cN),\Pi_i\rangle_{\mathrm{HS}}}{\|\Pi_i\|_2^2}\Pi_i\\
&=\sum_{i\in\{\varnothing,+,-\}}
\frac{\tr(\Pi_iJ(\cN))}{\tr\Pi_i}\Pi_i,
\end{align*}
where $\langle X,Y\rangle_{\mathrm{HS}}=\tr(X^\dagger Y)$ and $\|\Pi_i\|_2^2=\tr\Pi_i$. The twirled channel is CP iff $\tr(\Pi_iJ(\cN))\geq0$ for each $i$. We compute each of these traces:
\begin{align} 
\tr(\Pi_\varnothing J(\cN)) &= \frac{1}{d} \bra{\psi^+}J(\cN)\ket{\psi^+} = db\\
\tr(\Pi_+ J(\cN)) &= \frac{1}{2} (\tr(J(\cN)) + \tr(FJ(\cN))) - \tr(\Pi_{\varnothing}J(\cN)) = \frac{d(1+f)}{2}-db\\
\tr(\Pi_- J(\cN)) &= \frac{1}{2} (\tr(J(\cN)) - \tr(FJ(\cN))) = \frac{d(1-f)}{2},
\end{align}
which yields the CP conditions in the theorem statement.
Finally, $T_{O}(\cN)$ is also TP because
\begin{align}
\tr_BJ(T_{O}(\cN))
&=\tr_B T_{O\otimes O}(J(\cN))\\
&=\int_{O(d)}O\,\tr_BJ(\cN)\,O^\top\,dO\\
&=\int_{O(d)}OIO^\top\,dO=I,
\end{align}
concluding the proof.
\end{proof}

The CP conditions on $(f,b)$ translate to the $(u,v)$ coordinates of \cite{roofehkarimipour-wh} as
\begin{align}
    u \geq 0, \quad v \geq 0, \quad v\ \le\ \frac{d(d+1)}{(d-1)(d+2)}(1-u).
\end{align}

\section{SDP-to-LP reduction of $C_\beta$}
\label{sec:C_beta-LP}

The semidefinite program \eqref{eq:classical_sdp} has $O(d^4)$ variables, which
makes it impractical to solve directly beyond small local dimension. We write the SDP as
\begin{equation}\label{eq:sdp-restated}
  \beta(\cN) = \min \tr S_B
  \quad\text{s.t.}\quad
  -R_{AB} \le J(\cN)^{T_B} \le R_{AB},
  \qquad
  -\one_A \otimes S_B \le R_{AB}^{T_B} \le \one_A \otimes S_B ,
\end{equation}
with $R_{AB}$ and $S_B$ Hermitian. We use the $O(d)$-covariance of Brauer channels to reduce it to
a linear program in four variables.
 
Let $\cB_d=\spn\{\one,F,\psi^+\}$ denote the algebra of operators on $\C^d\otimes\C^d$ that commute with $O\otimes O$ for all $O\in O(d)$.

\begin{lemma}\label{lem:brauer-algebra}
Every $X = x_{\one}\one + x_F F + x_\psi \psi^+ \in \cB_d$ has spectrum
\begin{align}\label{eq:brauer-spectrum}
  \lambda_-(X) = x_{\one} - x_F,
  \qquad
  \lambda_+(X) = x_{\one} + x_F,
  \qquad
  \lambda_\varnothing(X) = x_{\one} + x_F + d\,x_\psi
\end{align}
on $\Pi_-$, $\Pi_+$ and $\Pi_\varnothing$.
In particular $X\ge 0$ if and only if all three quantities are nonnegative.
\end{lemma}
 
\begin{proof}
The operators $\Pi_\varnothing,\Pi_+,\Pi_-$ are mutually orthogonal projectors
summing to $\one$, with $F\Pi_\pm = \pm\Pi_\pm$, $F\Pi_\varnothing =
\Pi_\varnothing$, $\psi^+\Pi_\pm = 0$ and $\psi^+\Pi_\varnothing =
d\,\Pi_\varnothing$, which gives \eqref{eq:brauer-spectrum}.
\end{proof}

Expanding the Brauer channel in this basis gives
\begin{align}\label{eq:choi-in-brauer-basis}
  J(\Phi_{p,q}) = t\,\one + q F + p\,\psi^+,
  \qquad
  J(\Phi_{p,q})^{T_B} = t\,\one + p F + q\,\psi^+,
\end{align}
with $t=(1-p-q)/d$ as in \eqref{eq:t-def}.
By \eqref{eq:brauer-spectrum} the eigenvalues of $J(\Phi_{p,q})$ are
$t+q+dp$, $t+q$ and $t-q$, in agreement with \eqref{eq:xyz-pq}, and those of $J(\Phi_{p,q})^{T_B}$ are
\begin{align}\label{eq:lambda-of-JTB}
  \lambda_- = t - p,
  \qquad
  \lambda_+ = t + p,
  \qquad
  \lambda_\varnothing = t + p + d\,q .
\end{align}
Recall from \eqref{eq:cptp-in-pq} that $\Phi_{p,q}$ is CPTP
exactly when $t \ge |q|$ and $t + q + d\,p \ge 0$.

\subsection{Symmetry reduction}
 
Write $\cU_O(X) = (O\otimes O)X(O\otimes O)^\top$ for $O\in O(d)$, so that
$\TwirlO{X} = \int_{O(d)} \cU_O(X)\,\HaarO$. Partial transposition does not commute with conjugation by a
general $U\otimes U$, but it does commute with conjugation by $O\otimes O$.
 
\begin{lemma}\label{lem:twirl-commutes-PT}
For every $O\in O(d)$ and every operator $X$ on $\C^d\otimes\C^d$ we have
$\cU_O(X)^{T_B} = \cU_O(X^{T_B})$, and hence
$\TwirlO{X}^{T_B} = \TwirlO{X^{T_B}}$.
\end{lemma}
 
\begin{proof}
By linearity, it suffices to take $X = A\otimes B$.
Since $O$ is real, $(OBO^\top)^\top = OB^\top O^\top$, so
$\cU_O(A\otimes B)^{T_B} = OAO^\top \otimes OB^\top O^\top
= \cU_O(A\otimes B^{T_B})$.
Integrating over $\mu(O)$ completes the proof.
\end{proof}
 
\begin{proposition}\label{prop:beta-twirl}
For a Brauer channel, \eqref{eq:sdp-restated} admits an optimal solution of the
form
\begin{align}
  \tilde R = r_{\one}\one + r_F F + r_\psi \psi^+ \in \cB_d,
  \qquad
  \tilde S_B = s\,\one,
  \qquad
  r_{\one}, r_F, r_\psi, s \in \bR .
\end{align}
\end{proposition}
 
\begin{proof}
Covariance of the Brauer channel is equivalent, at the level of the Choi matrix,
to $\cU_O\bigl(J(\Phi_{p,q})\bigr) = J(\Phi_{p,q})$ for all $O\in O(d)$, and
hence by \Cref{lem:twirl-commutes-PT} also to
$\cU_O\bigl(J(\Phi_{p,q})^{T_B}\bigr) = J(\Phi_{p,q})^{T_B}$.
 
Let $(R,S_B)$ be optimal and set $\tilde R = \TwirlO{R}$ and
$\tilde S_B = \int_{O(d)} O S_B O^\top \HaarO$.
Applying $\cU_O$ to the first constraint of \eqref{eq:sdp-restated} and using the
invariance of $J(\Phi_{p,q})^{T_B}$ gives
$-\cU_O(R) \le J(\Phi_{p,q})^{T_B} \le \cU_O(R)$ for every $O$; averaging over
$\mu(O)$ yields $-\tilde R \le J(\Phi_{p,q})^{T_B} \le \tilde R$.
For the second constraint, $\cU_O(\one\otimes S_B) = \one \otimes OS_BO^\top$ and,
by \Cref{lem:twirl-commutes-PT}, $\cU_O(R^{T_B}) = \cU_O(R)^{T_B}$; averaging as
before gives $-\one\otimes\tilde S_B \le \tilde R^{T_B} \le \one\otimes\tilde S_B$.
Thus $(\tilde R, \tilde S_B)$ is feasible, and it is optimal because
$\tr\tilde S_B = \tr S_B$.
 
By construction $\tilde R$ commutes with every $O^{\otimes 2}$ and therefore lies
in $\cB_d$, while $\tilde S_B$ commutes with every $O\in O(d)$. Since the
standard representation of $O(d)$ on $\C^d$ is irreducible, Schur's lemma gives
$\tilde S_B = s\one$, with $s$ real because $\tilde S_B$ is Hermitian.
\end{proof}
 
\begin{proposition}\label{prop:beta-lp}
For every Brauer channel $\Phi_{p,q}$, with
$\lambda_-,\lambda_+,\lambda_\varnothing$ as in \eqref{eq:lambda-of-JTB},
\begin{equation}\label{eq:lp-upper-bound}
\begin{aligned}
  \beta(\Phi_{p,q}) \;=\; \min\ & d\,s \\
  \text{s.t.}\quad
  & r_{\one} - r_F \ \ge\ |\lambda_-|,
  && r_{\one} + r_F \ \ge\ |\lambda_+|,
  && r_{\one} + r_F + d\,r_\psi \ \ge\ |\lambda_\varnothing|, \\
  & s \ \ge\ |r_{\one} - r_\psi|,
  && s \ \ge\ |r_{\one} + r_\psi|,
  && s \ \ge\ |r_{\one} + r_\psi + d\,r_F| .
\end{aligned}
\end{equation}
\end{proposition}
 
\begin{proof}
By \Cref{prop:beta-twirl} we may restrict \eqref{eq:sdp-restated} to $\tilde R$
and $\tilde S_B = s\one$ without affecting optimality.
 
The first constraint reads $\tilde R \pm J(\Phi_{p,q})^{T_B} \ge 0$.
Both operators lie in $\cB_d$, so they are
simultaneously diagonal in $\Pi_-\oplus\Pi_+\oplus\Pi_\varnothing$ and the
constraint is equivalent to the three scalar conditions
$\lambda_i(\tilde R) \ge \pm\lambda_i$, that is
$\lambda_i(\tilde R) \ge |\lambda_i|$, for $i\in\lbrace -,+,\varnothing\rbrace$.
Evaluating $\lambda_i(\tilde R)$ with \eqref{eq:brauer-spectrum} gives the first
row of constraints.
 
For the second constraint, \Cref{lem:brauer-algebra} gives
$\tilde R^{T_B} = r_{\one}\one + r_\psi F + r_F\psi^+$, whose eigenvalues are
$r_{\one} - r_\psi$, $r_{\one}+r_\psi$ and $r_{\one}+r_\psi+dr_F$.
Since $\one\otimes\tilde S_B = s\one$, the constraint
$s\one \pm \tilde R^{T_B} \ge 0$ is equivalent to
$s \ge |\lambda_i(\tilde R^{T_B})|$ for the same three indices, which is the
second row.
\end{proof}

\end{document}